\documentclass[11pt, letterpaper]{article}
\usepackage[margin=1in]{geometry}
\usepackage[utf8]{inputenc}
\usepackage[T1]{fontenc}
\usepackage{amsmath,amssymb}
\usepackage{graphicx}
\usepackage{booktabs,longtable,multirow,tabularx,threeparttable}
\usepackage{indentfirst,lineno,authblk}
\usepackage[font=footnotesize,labelfont=bf]{caption}
\usepackage{subcaption}
\usepackage[sort&compress,numbers]{natbib}
\usepackage[table]{xcolor}
\usepackage{makecell,xr,needspace}
\usepackage[colorlinks=true,allcolors=blue,bookmarksopen=true,bookmarksnumbered=true,pdfstartview=FitH]{hyperref}

\newcommand{\header}[1]{\par\needspace{2.5\baselineskip}\vspace{1mm}\noindent{\textbf{#1}}}
\DeclareCaptionFont{lastline}{\setlength{\parfillskip}{0pt plus 0.6\linewidth}}
\usepackage{float,enumitem,listings}
\usepackage[most]{tcolorbox}
\definecolor{s2sapphire}{HTML}{264E86}
\definecolor{s2tint}{HTML}{F7F9FB}
\definecolor{s2header}{HTML}{EDF2F7}
\definecolor{s2border}{HTML}{C4D0DC}
\newtcolorbox{workedexample}[1][Worked example]{
  enhanced,
  breakable,
  colback=s2tint,
  colframe=s2border,
  colbacktitle=s2header,
  coltitle=black,
  fonttitle=\small\bfseries,
  title={#1},
  boxrule=0.6pt,
  titlerule=0.5pt,
  titlerule style={s2border},
  arc=2.5pt,
  left=8pt,right=8pt,top=6pt,bottom=6pt,
  toptitle=4pt,bottomtitle=4pt,
  before skip=8pt,after skip=8pt,
  fontupper=\small
}
\newtcblisting{pseudocodebox}[1]{
  enhanced,
  listing only,
  listing engine=listings,
  colback=s2tint,
  colframe=s2border,
  colbacktitle=s2header,
  coltitle=black,
  fonttitle=\small\bfseries,
  title={#1},
  boxrule=0.6pt,
  titlerule=0.5pt,
  titlerule style={s2border},
  arc=2.5pt,
  left=8pt,right=8pt,top=5pt,bottom=5pt,
  toptitle=4pt,bottomtitle=4pt,
  before skip=8pt,after skip=8pt,
  listing options={
    language=Python,
    basicstyle=\footnotesize\ttfamily,
    keywordstyle=\bfseries\color{s2sapphire},
    commentstyle=\itshape\color{black!55},
    stringstyle=\color{black!75},
    columns=fullflexible,
    keepspaces=true,
    showstringspaces=false,
    breaklines=true,
    aboveskip=0pt,
    belowskip=0pt
  }
}
\newcommand{\model}{\texorpdfstring{S\textsuperscript{2}Bench}{S2Bench}}
\newcommand{\numwaves}{234}
\newcommand{\numtriples}{0.4 billion}

\usepackage{placeins}

\definecolor{PromptBG}{HTML}{FAFBFD}
\definecolor{PromptHeader}{HTML}{E8F0F5}
\definecolor{PromptFrame}{HTML}{C6D6E0}
\definecolor{PromptTitle}{HTML}{1C3545}
\definecolor{BadgeSysBG}{HTML}{DCE8F2}
\definecolor{BadgeSysFG}{HTML}{1B4366}
\definecolor{BadgeExBG}{HTML}{E2EFEA}
\definecolor{BadgeExFG}{HTML}{1E5643}
\definecolor{BadgeTplBG}{HTML}{ECE8F6}
\definecolor{BadgeTplFG}{HTML}{3F2E6B}

\newcommand{\rolechip}[3]{%
  \tcbox[on line, arc=2pt, boxrule=0pt, colback=#1,
         left=4pt, right=4pt, top=1.2pt, bottom=1.2pt, boxsep=0pt]{%
    \fontsize{6.8}{8}\selectfont\sffamily\bfseries\textcolor{#2}{#3}}%
}
\newcommand{\sysbadge}{\rolechip{BadgeSysBG}{BadgeSysFG}{SYSTEM PROMPT}}
\newcommand{\exbadge}{\rolechip{BadgeExBG}{BadgeExFG}{EXAMPLE INSTANCE}}
\newcommand{\tplbadge}{\rolechip{BadgeTplBG}{BadgeTplFG}{PROMPT TEMPLATE}}

\newtcblisting{promptcard}[2]{
  enhanced,
  breakable,
  pad at break*=4pt,
  listing only,
  listing engine=listings,
  colback=PromptBG,
  colframe=PromptFrame,
  colbacktitle=PromptHeader,
  coltitle=PromptTitle,
  fonttitle=\sffamily\bfseries\small,
  title={#1\hspace{6pt}#2},
  boxrule=0.6pt,
  titlerule=0.45pt,
  titlerule style={PromptFrame},
  arc=2.5pt,
  left=9pt, right=9pt, top=4.5pt, bottom=4.5pt,
  toptitle=4pt, bottomtitle=4pt,
  before skip=5pt, after skip=6.5pt,
  listing options={
    basicstyle=\footnotesize\ttfamily\linespread{1.05}\selectfont,
    breaklines=true,
    breakindent=8pt,
    columns=fullflexible,
    keepspaces=true,
    showstringspaces=false,
    aboveskip=0pt,
    belowskip=0pt,
    literate={…}{...}1 {—}{---}1 {–}{--}1
  }
}

\newtcblisting{schemabox}[1]{
  enhanced,
  listing only,
  listing engine=listings,
  colback=s2tint,
  colframe=s2border,
  colbacktitle=s2header,
  coltitle=PromptTitle,
  fonttitle=\sffamily\bfseries\footnotesize,
  title={#1},
  boxrule=0.55pt,
  titlerule=0.45pt,
  titlerule style={s2border},
  arc=2.5pt,
  left=8pt, right=8pt, top=5pt, bottom=5pt,
  toptitle=3.5pt, bottomtitle=3.5pt,
  before skip=6pt, after skip=7pt,
  listing options={
    basicstyle=\footnotesize\ttfamily\linespread{1.05}\selectfont,
    breaklines=true,
    columns=fullflexible,
    keepspaces=true,
    showstringspaces=false,
    aboveskip=0pt,
    belowskip=0pt
  }
}

\begin{document}
\renewcommand{\topfraction}{0.85}
\renewcommand{\bottomfraction}{0.80}
\renewcommand{\textfraction}{0.12}
\renewcommand{\floatpagefraction}{0.75}
\renewcommand{\dbltopfraction}{0.85}
\renewcommand{\dblfloatpagefraction}{0.75}
\widowpenalty=10000
\clubpenalty=10000
\setlength{\parfillskip}{0pt plus 0.6\textwidth}
\setlength{\emergencystretch}{1.5em}
\newcommand{\papertitle}{\model{}: Evaluating Large Language Models for Survey-Grounded Social Simulation}

\author[1]{Yuanzi~Li}
\author[*1]{Junhao~Wang}
\author[*1]{Boyi~Li}
\author[*2]{Minghui~Liu}
\author[*1]{Bingchen~Chen}
\author[1]{Zihang~Tian}
\author[3]{Jingyu~Zhao}
\author[4]{Yuhan~Wang}
\author[5]{Jiarun~Fu}
\author[5]{Sida~Chen}
\author[1]{Jinchao~Wu}
\author[1]{Pei~Wang}
\author[1]{Lei~Wang}
\author[1]{Ji-Rong~Wen}
\author[1]{Xu~Chen\protect\textsuperscript{\protect\textdagger}}

\renewcommand{\Authfont}{\normalsize}
\renewcommand{\Affilfont}{\small}
\setlength{\affilsep}{0.55em}
\affil[1]{Gaoling School of Artificial Intelligence, Renmin University of China}
\affil[2]{Sun Yat-sen University}
\affil[3]{Shandong University}
\affil[4]{Peking University}
\affil[5]{Beijing Institute of Technology}
\affil[*]{Equal contributions\qquad
  \textsuperscript{\textdagger}Corresponding author: \href{mailto:xu.chen@ruc.edu.cn}{\nolinkurl{xu.chen@ruc.edu.cn}}}

\title{\textbf{\papertitle}}
\hypersetup{pdftitle={\papertitle}}
\date{}
\maketitle

\normalsize
\vspace{-18pt}
\begin{abstract}
\setlength{\parfillskip}{0pt plus 0.6\linewidth}
Social simulation driven by large language models (LLMs) has attracted growing attention as a promising instrument for social science, enabling controlled, repeatable experiments where real-world interventions would be too costly, slow, or unethical. A central challenge in this field is evaluation: existing work relies on human survey questionnaires that record quantifiable subjective choices, yet current benchmarks remain limited in three ways: (1) they evaluate only static settings on fixed respondents and fixed questions, whereas real survey environments continually introduce both; (2) they release static datasets without a unified evaluation protocol; and (3) their coverage and scale remain narrow. Here we introduce \model{}, a survey-grounded benchmark that addresses all three limitations: it crosses seen and unseen respondents with seen and unseen questions to define four two-axis generalization settings, provides an open dual-track, multi-metric blind evaluation platform with a live leaderboard alongside a reusable construction pipeline, and integrates 15 survey families across \numwaves{} waves spanning four decades into nearly \numtriples{} respondent--question--answer triples. Evaluating 13 LLMs across prompting and training regimes shows that top accuracy reaches only 40--52\% and reveals three patterns: (1) incorporating demographic personas and personal answer histories raises accuracy while substantially lowering KL divergence, whereas population statistics boost accuracy at the cost of higher KL divergence via majority-mode bias; (2) scaling parameters saturates beyond mid-sized models, test-time reasoning incurs steep latency with little gain on individual attitudes, and general benchmark capability barely translates into simulation fidelity, highlighting a persistent gap between current LLM training paradigms and faithful human simulation; and (3) task-specific supervised training offers only a partial remedy, leading on seen questions and new respondents but degrading sharply on unseen questions, where prompted LLMs overtake it.
\end{abstract}

\vspace{12pt}

\section*{Introduction}

A central aim of social science is to understand how policies, institutions, and social norms shape human behavior. Testing such hypotheses directly in society, however, requires intervening on real people with consequences that are often irreversible, costly, or ethically infeasible. Social simulation offers an alternative by constructing computational models of human populations in which counterfactual experiments can be run repeatably~\citep{lazer2009computational, squazzoni2020computational}. Unlike physical systems governed by invariant laws, societies consist of subjective individuals whose decisions reflect heterogeneous beliefs, values, and interpretations. Traditional agent-based models represent individuals with hand-crafted rules~\citep{epstein1996growing}, which capture stylized macro-level regularities but leave a wide gap in language, reasoning, and decision-making. Large language models (LLMs)~\citep{achiam2023gpt, wei2022emergent, bubeck2023paper, kosinski2023theory}, trained on vast corpora of human text, have absorbed rich patterns of human expression and justification, raising the prospect of more realistic generative social simulators~\citep{argyle2023out, park2023generative, aher2023using}.

Realizing this prospect hinges on rigorous evaluation: do LLM-based agents actually respond like the real people they represent? Social surveys provide the most direct empirical ground truth for this question. For decades, national and cross-national survey programmes have administered standardized questionnaires to large, representative samples, yielding partially observed respondent-by-question answer matrices paired with rich demographic and background records~\citep{dillman2014internet, tourangeau2013science, williams2018trends}. Because every observed entry records a real human choice from a fixed option set, survey response prediction maps naturally onto LLM evaluation: render a respondent's background as a persona profile, present a target question with its options, and test whether the model recovers the recorded answer~\citep{santurkar2023whose, moon2024virtual, suh2025language, lin2025alignsurveycomprehensivebenchmarkhuman, wang2025sociobenchmodelinghumanbehavior, hu2026simbenchbenchmarkingabilitylarge}.

Existing survey-based benchmarks, however, suffer from three structural limitations. First, they evaluate only static settings in which both respondents and questions are fixed, reducing the task to imputing held-out cells of an already observed matrix. Real deployment environments are dynamic along both axes: standardized instruments are continually fielded to new cohorts of respondents, while established panels are repeatedly polled on newly emerging issues. Conflating these regimes prevents researchers from distinguishing transferable representations of people and questions from within-matrix interpolation, and therefore overstates real-world reliability. Second, prior efforts release static datasets without a unified, blind evaluation interface, forcing each new study to reimplement data loading, prompts, and metrics and making cross-paper comparisons fragile. Third, existing benchmarks remain narrow in scope, typically spanning only a few survey waves\footnote{A \emph{wave} is one administration of a survey to one sample of respondents at one point in time; for example, the World Values Survey fielded in Japan during its seventh round (2019) is a single wave.} and at most a few hundred thousand triples, which limits cross-national, cross-domain, and longitudinal analysis as well as large-scale model training.

\begin{figure*}[!tbp]
\centering
\includegraphics[width=\linewidth]{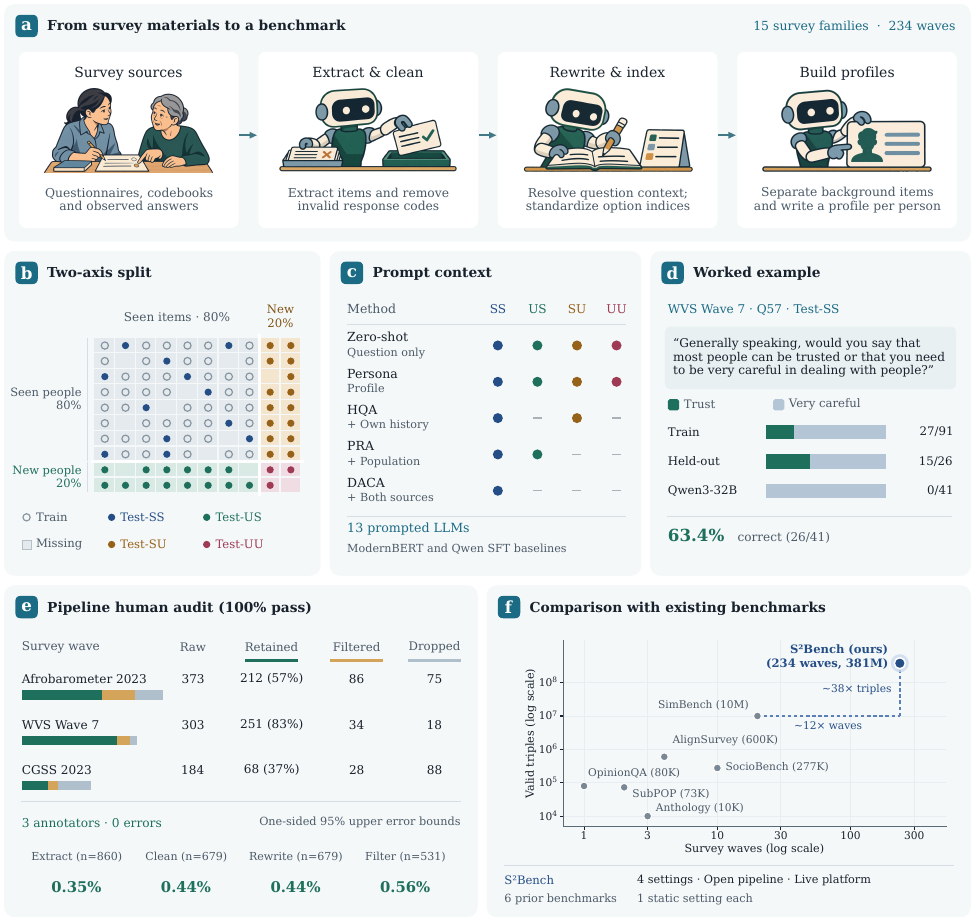}
\caption{\textbf{From survey records to individual response prediction in \model{}.}
\textbf{a}, Source-agnostic four-stage construction pipeline converting raw questionnaires, codebooks, and response matrices from 15 survey families (234 waves) into cleaned, self-contained items, standardized $0\ldots k-1$ option indices, and respondent persona profiles.
\textbf{b}, Two-axis split of the partially observed respondent-by-question answer matrix (80\% seen versus 20\% held-out along each axis) into Train and four held-out settings: Test-SS (seen--seen), Test-US (unseen people), Test-SU (unseen items), and Test-UU (both unseen).
\textbf{c}, Context availability across the four visibility settings for five prompting strategies evaluated on 13 LLMs (Zero-shot, Persona, personal answer history [HQA], population answer distribution [PRA], and dual-axis context [DACA]), alongside trained comparators (ModernBERT and Qwen SFT).
\textbf{d}, Worked example on WVS Wave~7 Q57 (Test-SS): training (27/91), held-out ground truth (15/26), and Qwen3-32B with DACA (0/41), where defaulting to the majority class yields 26/41 (63.4\%) accuracy while missing all minority responses.
\textbf{e}, Human reliability audit across Afrobarometer~2023 ($n=373$), WVS Wave~7 ($n=303$), and CGSS~2023 ($n=184$; 860 items total): stacked bars separate retained, post-rewrite filtered, and cleaning-dropped items; 100\% appropriateness across three annotators yields one-sided 95\% upper error bounds of $\le 0.35\%$--$0.56\%$.
\textbf{f}, Comparison of \model{} against six existing survey-based social simulation benchmarks (OpinionQA~\citep{santurkar2023whose}, Anthology~\citep{moon2024virtual}, SubPOP~\citep{suh2025language}, AlignSurvey~\citep{lin2025alignsurveycomprehensivebenchmarkhuman}, SocioBench~\citep{wang2025sociobenchmodelinghumanbehavior}, and SimBench~\citep{hu2026simbenchbenchmarkingabilitylarge}) on log--log axes of integrated survey waves versus valid response triples, highlighting \model{}'s ${\sim}12\times$ wave breadth and ${\sim}38\times$ triple scale alongside its four visibility settings, open pipeline, and live platform (Supplementary Table~\ref{tab:comparison}).}
\label{fig:s2bench-pipeline}
\end{figure*}

Here we introduce \model{} (Fig.~\ref{fig:s2bench-pipeline}), a comprehensive benchmark, construction pipeline, and public evaluation platform\footnote{\url{https://www.yulan-onesim.cn/evaluation}} designed to overcome these limitations. First, \model{} formalizes a two-axis evaluation framework that crosses seen and unseen respondents with seen and unseen questions, decomposing survey simulation into four settings: missing value imputation (Test-SS), dynamic respondent generalization (Test-US), dynamic question generalization (Test-SU), and dynamic respondent--question generalization (Test-UU). Second, we release both the source-agnostic construction pipeline—covering codebook parsing, cleaning, self-contained rewriting, persona extraction, and two-axis splitting—and a public platform that scores submitted model APIs and custom prediction systems blindly under identical prompts and metrics on a live leaderboard. Third, applying this pipeline to 15 publicly available survey families across \numwaves{} waves spanning four decades yields nearly \numtriples{} valid respondent--question--answer triples—roughly forty times the scale of the largest prior benchmark (Fig.~\ref{fig:s2bench-pipeline}f and Supplementary Table~\ref{tab:comparison}).

Evaluating statistical and collaborative-filtering baselines, five prompting strategies, and three supervised training methods across 13 mainstream LLMs reveals four headline findings. First, even the strongest methods achieve only 40--52\% accuracy, and context sources trade off individual and distributional fidelity in opposite ways: demographic personas and personal answer histories raise accuracy while substantially lowering KL divergence, whereas peer population statistics boost accuracy at the cost of higher KL divergence by inducing majority-mode bias over minority views. Second, parameter scaling improves accuracy mainly up to mid-sized models (${\sim}14$B--$32$B) before saturating rapidly, while enabling test-time reasoning increases wall time by $27\times$--$166\times$ yet yields no reliable gain on individual personas or answer histories. Third, across models, survey simulation accuracy barely improves with general benchmark capability (MMLU-Pro), suggesting that current pretraining and alignment objectives do not prioritize reproducing heterogeneous, boundedly rational human beliefs. Finally, supervised training transfers effectively to unseen respondents on familiar questions (Test-US) but degrades sharply on unseen questions (Test-SU and Test-UU)—where prompted LLMs overtake it—and marginal-reliant predictors collapse under cohort distribution shift, exposing a fundamental asymmetry between generalizing across people and generalizing across survey items.

\section*{Results}
\label{sec:experiments}

\subsection*{Four decades of global surveys across two generalization axes}

\begin{figure*}[!tbp]
\centering
\includegraphics[width=\linewidth]{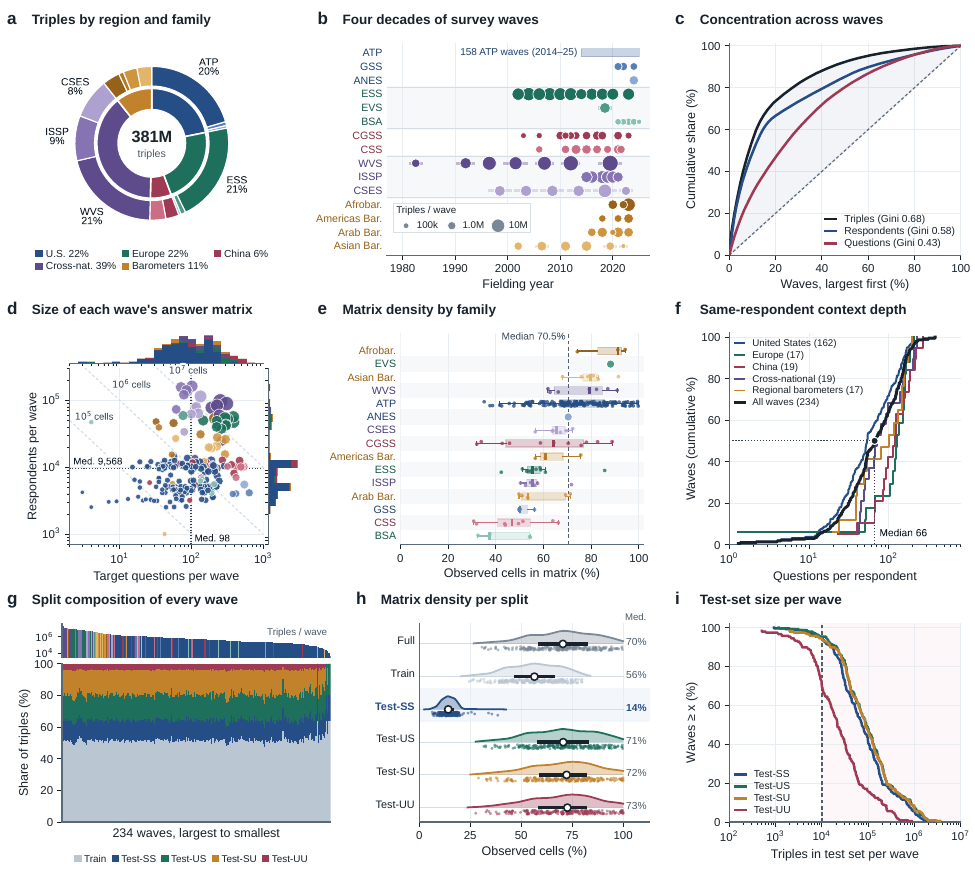}
\caption{\textbf{Survey coverage, matrix geometry, and split structure of \model{}.}
\textbf{a}, Composition of valid respondent--question--answer triples across 15 survey families and 234 waves (inner ring, five regional or cross-national groups; outer ring, individual survey families).
\textbf{b}, Fielding years across four decades (1981--2025); marker area scales with triples per wave, horizontal segments mark multi-year fielding spans, and the top bar summarizes 158 ATP waves fielded during 2014--2025.
\textbf{c}, Lorenz concentration curves ordering waves from largest to smallest for triples (Gini $=0.68$), respondents ($0.58$), and questions ($0.43$), relative to the uniform diagonal (dashed).
\textbf{d}, Wave-level matrix dimensions on log--log axes (target questions versus respondents per wave; marker size denotes triples, marginal histograms show regional counts, dashed diagonals mark $10^5$, $10^6$, and $10^7$ matrix cells, and dotted lines mark wave medians of 98 questions and 9,568 respondents).
\textbf{e}, Observed matrix density (fraction of non-missing cells) by survey family; boxes show the interquartile range (IQR) with median line, whiskers extend to $1.5\times\mathrm{IQR}$, points represent individual waves, and the vertical dashed line marks the overall median (70.5\%).
\textbf{f}, Empirical cumulative distribution functions (ECDFs) of mean questions answered per respondent by region and across all 234 waves (overall median, 66 questions).
\textbf{g}, Allocation of valid triples across the five splits for all 234 waves ordered by total size (top strip, total triples per wave on a log scale colored by family; bottom bars, proportional split shares).
\textbf{h}, Wave-level matrix density distributions for the full matrix and each split, shown as half-KDE ridgelines with individual wave dots, dark IQR bars, white median circles, and right-aligned medians (Test-SS is highlighted at 14\% median density, reflecting the 20\% cell holdout within the seen--seen block).
\textbf{i}, Complementary cumulative distribution of held-out triples per wave across the four test settings; the vertical dashed line indicates $10^4$ triples.}
\label{fig:benchmark-stats}
\end{figure*}

Applying our source-agnostic construction pipeline to 15 publicly available social-survey programmes yields \numwaves{} waves and $381{,}442{,}527$ valid respondent--question--answer triples, built from $4{,}075{,}760$ respondent entries and $30{,}753$ normalized target questions (Fig.~\ref{fig:benchmark-stats}, Supplementary Table~\ref{tab:family-statistics}, and Supplementary Section~\ref{app:benchmark_tables}). These programmes span national election studies, general social surveys, cross-national value surveys, and regional barometers covering political attitudes, social values, religion, family life, economic conditions, social inequality, institutional trust, environmental concern, and subjective well-being. Because five stages of the pipeline use an LLM—question extraction, option cleaning, self-contained rewriting, persona separation, and profile writing—three doctoral researchers independently and blindly audited every processed item across three culturally and linguistically distinct waves (WVS Wave~7, 303 items; CGSS~2023, 184 items; and Afrobarometer~2023, 373 items; $n=860$ extracted, $679$ cleaned and rewritten, and $531$ retained) alongside 200 WVS Wave~7 persona profiles, finding 100\% unanimous appropriateness and 100\% pairwise agreement with exact one-sided 95\% Clopper--Pearson upper error bounds of $0.35\%$--$1.49\%$ across all five stages (Fig.~\ref{fig:s2bench-pipeline}e and Methods).
\label{sec:reliability}

\header{No single survey programme or region dominates the data} Families differ widely in wave counts—the American Trends Panel (ATP) contributes 158 of the \numwaves{} waves, followed by the European Social Survey (ESS) and Chinese General Social Survey (CGSS) with 11 waves each, whereas the European Values Study (EVS) and American National Election Studies (ANES) contribute one wave each—yet valid triples are distributed evenly across programmes: ESS ($20.9\%$), WVS ($20.9\%$), and ATP ($20.5\%$) hold nearly equal shares, and the remaining twelve families contribute $37.7\%$ (Supplementary Table~\ref{tab:family-statistics}). Regrouped by geography, cross-national programmes contribute $38.9\%$ of all triples, Europe $22.4\%$, the United States $21.8\%$, the four regional barometers across Africa, Latin America, the Arab world, and Asia $10.7\%$, and China $6.2\%$ (Fig.~\ref{fig:benchmark-stats}a). Waves span more than four decades from 1981--1984 to 2025, testing simulators across distinct historical periods rather than a single snapshot (Fig.~\ref{fig:benchmark-stats}b). Across waves, the largest 10\% (23 waves) hold 54\% of all triples (Gini $=0.68$), whereas questions are spread much more evenly (Gini $=0.43$) because each of the 158 ATP waves contributes its own topical items (Fig.~\ref{fig:benchmark-stats}c); we therefore report per-survey breakdowns alongside pooled summaries throughout evaluation.

\header{Waves span wide matrix scales with deep respondent history} Within this global corpus, individual waves span more than three orders of magnitude in matrix size, with medians of $9{,}568$ respondents (range $1{,}003$--$163{,}361$), $98$ target questions (range $3$--$635$), and $565{,}684$ triples (range $5{,}780$--$22{,}179{,}427$; Fig.~\ref{fig:benchmark-stats}d). Respondent and question counts are only loosely coupled: ATP waves form a horizontal band of $2{,}524$--$14{,}497$ respondents across $3$--$285$ questions, whereas cross-national waves combine tens of thousands of respondents with hundreds of questions. Answer matrices are dense enough to support context conditioning yet incomplete enough to make imputation non-trivial, with a median observed-cell density of $70.5\%$ (IQR $58.4\%$--$82.7\%$, spanning family medians from $37.5\%$ in British Social Attitudes and $46.7\%$ in the Chinese Social Survey to $88.1\%$ in EVS and $91.2\%$ in Afrobarometer; Fig.~\ref{fig:benchmark-stats}e). At the respondent level, the average participant answers a median of $66$ target questions—and at least $20$ in $91\%$ of waves, ranging from a median of $53$ in US panel waves to $121$ in Chinese and $127$ in European surveys—ensuring substantial same-respondent history whenever a respondent is observed (Fig.~\ref{fig:benchmark-stats}f).

\header{Two-axis splits remain large and balanced within waves} Crossing $80\%/20\%$ holdouts along both the respondent and question axes assigns $51.3\%$ of all triples to training, $12.8\%$ to Test-SS, $16.0\%$ to Test-US, $15.9\%$ to Test-SU, and $4.0\%$ to Test-UU (Fig.~\ref{fig:benchmark-stats}g). Although Test-UU is the intersection of two $20\%$ holdouts, it still contains $15{,}123{,}031$ triples overall, and split proportions remain consistent across wave sizes (median training share $51.5\%$, central 90\% range $49.8\%$--$54.6\%$; four waves with only three or four items contribute to Test-SS and Test-US alone). The protocol shapes split density in a predictable manner: Test-US, Test-SU, and Test-UU preserve the full-matrix density (medians $71\%$--$73\%$), whereas training drops to $56\%$ and Test-SS to $14\%$ due to the random $20\%$ cell holdout within the seen--seen block (Fig.~\ref{fig:benchmark-stats}h). Within individual waves, Test-SS, Test-US, and Test-SU exceed $10{,}000$ triples in at least $94\%$ of waves, and Test-UU exceeds $10{,}000$ triples in $70\%$ of waves (and $1{,}000$ triples in $97\%$; Fig.~\ref{fig:benchmark-stats}i), providing stable wave-level accuracy estimates across standardized $2$--$12$ option scales.

\subsection*{Visibility of people and questions reshapes accuracy and ranks}
\label{sec:overall}

\begin{figure*}[!tbp]
\centering
\includegraphics[width=0.96\linewidth]{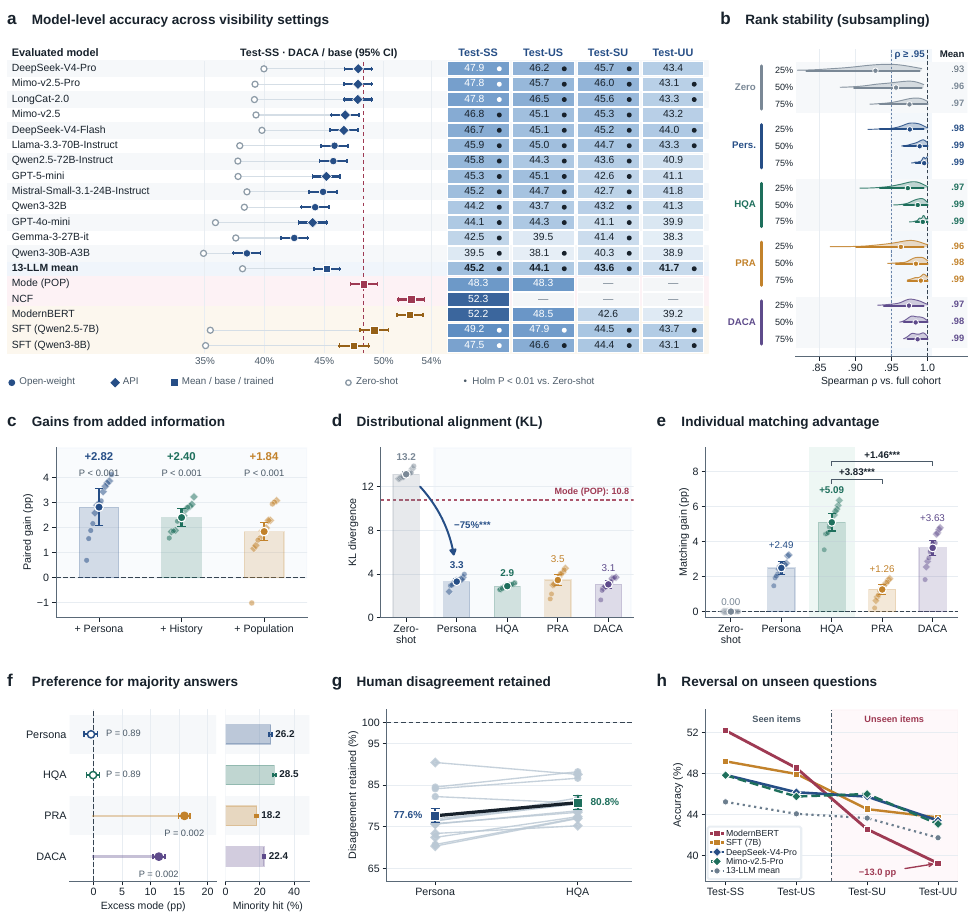}
\caption{\textbf{Survey response prediction across four visibility settings.}
\textbf{a}, Test-SS accuracy across 15 latest survey waves for 13 LLMs under DACA (circles, open-weight; diamonds, API; open grey circles, own Zero-shot), their equal-weight mean, statistical/CF baselines (Mode [POP], dashed line at 48.3\%; NCF), and trained models (ModernBERT; Qwen2.5-7B and Qwen3-8B SFT), with crossed respondent $\times$ question clustered 95\% CIs (left). Heatmap (right) shows the best available prompt per model and setting (dots, two-sided Holm $P<0.01$ vs.\ own Zero-shot).
\textbf{b}, Rank-order stability (Spearman $\rho$) across 500 subsampled cohorts (25\%, 50\%, and 75\% of seen respondents per survey) for all five prompting methods, showing half-KDE densities, 95\% empirical intervals, white-rimmed means, and right-aligned mean $\rho$ (shaded band, $\rho\ge 0.95$; all Holm $P<0.001$).
\textbf{c}, Sequential paired Test-SS accuracy gains ($n=37{,}679$ paired responses/model) from adding Persona ($+2.82$ pp), history ($+2.40$ pp), and population responses ($+1.84$ pp); bars show 13-LLM means $\pm$ 95\% CIs (all Holm $P<0.001$).
\textbf{d}, Test-SS distributional KL divergence across the five prompting settings for the 13 LLMs and their mean $\pm$ 95\% CI (Persona reduces KL by 75\% relative to Zero-shot, from $13.2$ to $3.3$, ***$P<0.001$; dashed line marks Mode [POP] at $10.8$).
\textbf{e}, Individual matching gain above the within-question permutation null across 1,672 questions (means $\pm$ 95\% bootstrap CIs; 2,000 draws); HQA ($+5.09$ pp, shaded) exceeds PRA ($+3.83$ pp) and DACA ($+1.46$ pp; ***Holm $P<0.001$).
\textbf{f}, Excess training-mode choice above the human mode rate (49.1\%; left, 95\% bootstrap CIs; filled, Holm $P<0.05$) and accuracy on non-mode minority answers (right).
\textbf{g}, Human disagreement retained ($1-\sum p^2$, model/human \%) across 13 models and their mean $\pm$ 95\% CI ($77.6\%$ to $80.8\%$; $+3.13$ pp, Holm $P<0.001$; dashed, 100\%).
\textbf{h}, Cross-setting accuracy trajectories from seen questions (Test-SS, Test-US) to unseen questions (Test-SU, Test-UU, shaded), highlighting ModernBERT's $-13.0$ pp drop and the rank crossover with prompted LLMs.}
\label{fig:exp1-overall-accuracy}
\end{figure*}

We evaluated 13 open-weight and commercial LLMs across five prompting conditions, alongside three statistical or collaborative-filtering baselines (Random, Mode [POP], and neural collaborative filtering [NCF]) and three task-trained models (ModernBERT, Qwen2.5-7B SFT, and Qwen3-8B SFT), on the most recent wave of each of the 15 survey families across all four visibility settings (Fig.~\ref{fig:exp1-overall-accuracy} and Supplementary Tables~\ref{tab:exp1_overall_results} and~\ref{tab:exp1_afrobarometer_afrobarometer2023_results}--\ref{tab:exp1_wvs_wvs_7_results}). Each prompting method was applied strictly where its required context is observable: Zero-shot (question only) and Persona (adding the respondent's demographic profile) across all four splits; Historical-Question Augmentation (HQA, adding the same respondent's training answers to other questions) when respondents are seen (Test-SU and Test-SS); Population-Respondent Augmentation (PRA, adding peer training answers to the target question) when questions are seen (Test-US and Test-SS); and Dual-Axis Collaborative Augmentation (DACA, combining HQA and PRA) when both axes are seen (Test-SS; Methods and Supplementary Section~\ref{app:llm_prompts}).

To separate genuine individual-level simulation from aggregate distribution matching, we paired exact-match accuracy with four diagnostic measures on held-out responses: Kullback--Leibler (KL) divergence between simulated and human option distributions, individual matching gain above a within-question permutation null that shuffles predicted answers across respondents on the same item, excess selection of the training modal option alongside accuracy on non-mode minority answers, and the percentage of human answer disagreement ($1-\sum p^2$) retained by simulated populations.

\header{Personas align group marginals more than individual choices} Across all four settings, even the strongest evaluated methods predict only $40\%$--$52\%$ of held-out responses correctly—well above uniform random guessing ($26.8\%$--$27.7\%$) yet leaving roughly half of individual human choices unpredicted (Fig.~\ref{fig:exp1-overall-accuracy}a; model rankings remain stable at Spearman $\rho\ge 0.95$ under 50\%--75\% respondent subsampling, Fig.~\ref{fig:exp1-overall-accuracy}b). Without respondent information, Zero-shot accuracy is nearly identical across all four splits (13-LLM mean $38.2\%$--$38.5\%$, from $34.6\%$ for Qwen3-30B-A3B to $41.4\%$ for DeepSeek-V4-Pro), showing that pretrained language priors surpass random guessing by ${\sim}11$ percentage points (pp). Adding a demographic Persona profile raises 13-LLM mean accuracy modestly to $41.0\%$--$41.7\%$ (paired Test-SS gain $+2.82$ pp, Holm $P<10^{-12}$; Fig.~\ref{fig:exp1-overall-accuracy}c), while cutting Test-SS KL divergence by 75\% from $13.16$ to $3.31$ (Fig.~\ref{fig:exp1-overall-accuracy}d and Supplementary Table~\ref{tab:exp1_overall_results}). Demographic attributes thus steer models away from implausible overall answer distributions toward demographically realistic group priors, yet two real people sharing the same age, sex, and education still frequently disagree on subjective attitude items.

\header{Own history and peer answers add complementary gains} Supplying observed entries from the answer matrix improves prediction further along both axes (Fig.~\ref{fig:exp1-overall-accuracy}a,c). Conditioning on the same respondent's answers to other questions (HQA) adds $+2.40$ pp over Persona on Test-SS ($43.4\%$, and $43.6\%$ on Test-SU; Holm $P<10^{-12}$) and further lowers KL divergence to $2.90$, showing that personal answer histories capture latent individual dispositions—such as political ideology or institutional trust—that coarse demographics omit. Along the question axis, conditioning on similar respondents' answers to the same question (PRA) reaches $44.1\%$ on both Test-US and Test-SS by supplying item-specific base rates and scale cues. Combining both sources in DACA adds $+1.84$ pp beyond HQA to reach a 13-LLM mean of $45.2\%$ on Test-SS (with DeepSeek-V4-Pro, Mimo-v2.5-Pro, and LongCat-2.0 reaching $47.8\%$--$47.9\%$, whereas Qwen3-30B-A3B trails at $39.5\%$). Because the joint gain of DACA over Persona ($+4.24$ pp) is smaller than the sum of the separate HQA and PRA gains, personal consistency and peer distributions provide partially overlapping but complementary signals.

\header{Population context induces mode bias over minority views} High aggregate accuracy on seen questions can arise without genuine individual modeling: Mode (POP) reaches $48.3\%$ on both Test-SS and Test-US simply by predicting the most frequent training option for everyone—at the cost of severe distributional distortion ($\mathrm{KL}=10.81$; Fig.~\ref{fig:exp1-overall-accuracy}d)—and NCF reaches $52.3\%$ on Test-SS from respondent--item index co-occurrences alone (Fig.~\ref{fig:exp1-overall-accuracy}a). To quantify how much accuracy reflects matching specific answers to the right individuals rather than merely guessing each question's overall distribution, we compared each method against a shuffled baseline that randomly reassigns its own predictions across respondents on the same question (1,672 questions; Fig.~\ref{fig:exp1-overall-accuracy}e). Under this test, Mode (POP) gains $0$ pp by definition and PRA exceeds random reassignment by only $+1.26$ pp, confirming that its accuracy stems largely from question-level base rates rather than individual differentiation. HQA achieves the largest person-specific gain at $+5.09$ pp, significantly exceeding both PRA ($+3.83$ pp) and DACA ($+3.63$ pp; difference $+1.46$ pp; both Holm $P<0.001$), showing that personal answer histories genuinely personalize predictions to specific individuals rather than merely tracking population averages. Showing peer distributions in PRA and DACA pulls predictions strongly toward the majority choice, inflating modal selections by $+15.5$ and $+11.4$ pp above the human mode rate ($49.1\%$) and reducing accuracy on minority opinions to $18.2\%$ and $22.4\%$, versus $28.5\%$ under HQA (Fig.~\ref{fig:exp1-overall-accuracy}f). Personal history also preserves greater response diversity, raising retained human disagreement from $77.6\%$ under Persona to $80.8\%$ under HQA ($+3.13$ pp, Holm $P<0.001$; Fig.~\ref{fig:exp1-overall-accuracy}g).

\header{Rankings invert between seen and unseen survey questions} Method rankings invert when moving from seen questions to unseen questions (Fig.~\ref{fig:exp1-overall-accuracy}a,h). When target questions are observed during training (Test-SS and Test-US), supervised models outperform every prompted LLM: ModernBERT reaches $52.2\%$ on Test-SS and $48.5\%$ on Test-US, ahead of Qwen2.5-7B SFT ($49.2\%$ and $47.9\%$), Qwen3-8B SFT ($47.5\%$ and $46.6\%$), and the top prompted models ($47.9\%$ and $46.5\%$), because gradient updates directly fit item-specific option marginals and fine-grained demographic--answer correlations. Once target questions are held out (Test-SU and Test-UU), Mode (POP) and NCF cannot be applied without target-item history, ModernBERT plunges by $9.6$ pp to $42.6\%$ on Test-SU and by $13.0$ pp to $39.2\%$ on Test-UU (falling below the untuned 13-LLM Persona mean of $41.7\%$), and Qwen2.5-7B SFT drops by $4.7$ and $5.5$ pp ($44.5\%$ and $43.7\%$). Prompted LLMs, whose language priors do not depend on task-specific question labels, remain far steadier: under HQA on Test-SU, Mimo-v2.5-Pro ($46.0\%$), DeepSeek-V4-Pro ($45.7\%$), and LongCat-2.0 ($45.6\%$) surpass all trained baselines, and under Persona on Test-UU, DeepSeek-V4-Flash ($44.0\%$) leads all evaluated methods (Fig.~\ref{fig:exp1-overall-accuracy}h).
\label{sec:experiment}

\subsection*{Scale, reasoning and general capability bring diminishing gains}
\label{sec:scale}

\begin{figure*}[!tbp]
\centering
\includegraphics[width=\linewidth]{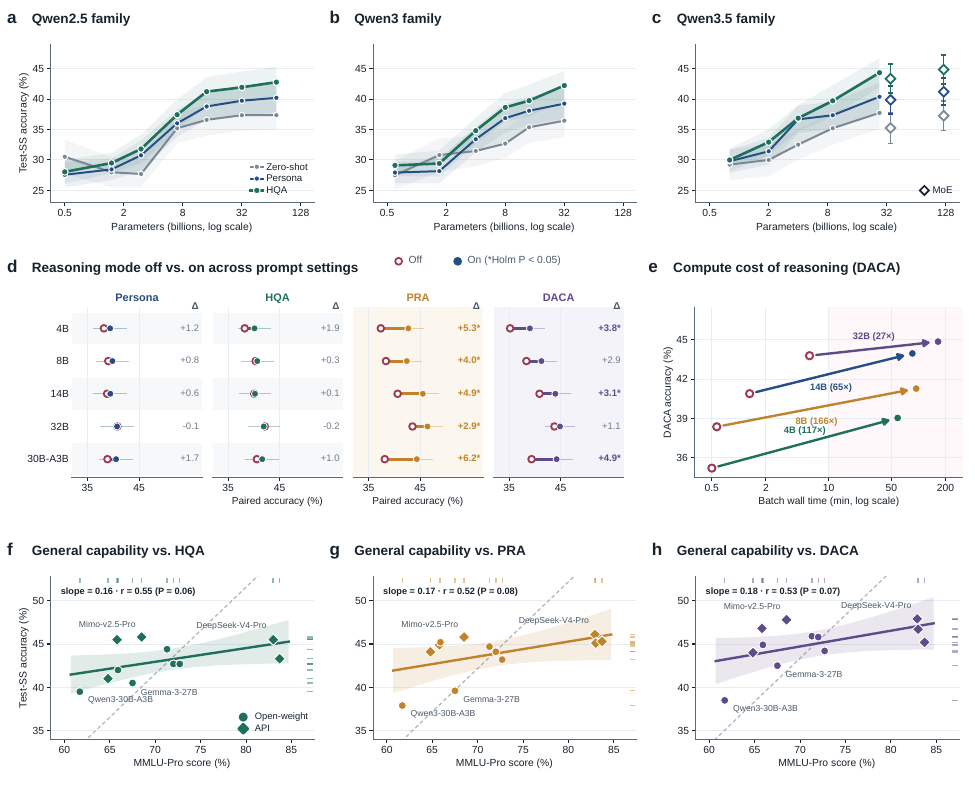}
\caption{\textbf{Effects of parameter scale, test-time reasoning, and general benchmark capability.}
\textbf{a--c}, Equal-weighted four-survey mean Test-SS accuracy (WVS, ATP, BSA, and GSS) across parameter count (log axis) for dense Qwen2.5 (0.5B--72B), Qwen3 (0.6B--32B), and Qwen3.5 (0.8B--27B) checkpoints under Zero-shot, Persona, and HQA prompting. Shaded bands denote crossed respondent $\times$ question clustered 95\% CIs, the pine ribbon highlights the Zero-shot-to-HQA context gain, and open diamonds in \textbf{c} denote Qwen3.5 MoE checkpoints plotted at total parameters.
\textbf{d}, Paired effect of switching reasoning mode off (open bordeaux circles) versus on (filled circles; horizontal whiskers, thinking-on 95\% CIs) on WVS Wave~7 Test-SS across five Qwen3 models and four prompt settings; right-aligned $\Delta$ values report paired gains in percentage points (*two-sided Holm-adjusted $P<0.05$ across 20 contrasts: 5/5 in PRA, 3/5 in DACA, 0/10 in Persona and HQA).
\textbf{e}, Accuracy--compute trade-off under DACA on WVS Test-SS ($5{,}135$ requests), tracing single-batch elapsed wall time on a log scale from thinking off (50--60 workers) to thinking on (32 workers; labels show slowdown multiples of $27\times\text{--}166\times$; shaded region marks $>10$ min).
\textbf{f--h}, Test-SS accuracy versus published MMLU-Pro scores across 12 matched models (circles, open-weight; diamonds, API) under HQA, PRA, and DACA, with ordinary least-squares fits, pointwise 95\% confidence bands, marginal rugs, 1:1 reference slopes (dashed), and two-sided Pearson statistics.}
\label{fig:scale-reasoning}
\end{figure*}

A natural question is whether human-simulation accuracy will improve automatically as foundation models grow larger, spend more compute reasoning at test time, or advance on general academic benchmarks. To test these three hypotheses without confounding model size and architecture where possible, we evaluated dense checkpoints across three Qwen generations alongside sparse mixture-of-experts (MoE) variants on four equally weighted surveys (WVS, ATP, BSA, and GSS; Fig.~\ref{fig:scale-reasoning}a--c), toggled native chain-of-thought reasoning on five Qwen3 checkpoints on WVS Wave~7 Test-SS ($4{,}473$--$5{,}130$ valid paired responses per condition out of $5{,}135$ requests; Fig.~\ref{fig:scale-reasoning}d,e), and regressed 15-survey Test-SS accuracy on published MMLU-Pro scores\footnote{\url{https://huggingface.co/spaces/TIGER-Lab/MMLU-Pro}} across 12 matched LLMs (Fig.~\ref{fig:scale-reasoning}f--h).

\header{Accuracy rises in mid-sized models and saturates at scale} Across Qwen2.5 (0.5B--72B), Qwen3 (0.6B--32B), and Qwen3.5 (0.8B--27B), accuracy follows a sharp two-phase curve (Fig.~\ref{fig:scale-reasoning}a--c). Models below ${\sim}3$B parameters hover near $27.5\%$--$32.9\%$ across prompts and fail to utilize respondent context: at Qwen2.5-0.5B, adding Persona or HQA slightly lowers accuracy relative to Zero-shot ($27.56\%$ and $28.04\%$ versus $30.53\%$), and at Qwen3.5-0.8B, adding personal history over Persona yields just $+0.21$ pp ($29.99\%$ versus $29.78\%$). Accuracy climbs steeply between 3B and 14B as instruction following and context integration emerge—Qwen2.5 HQA rises by $+9.42$ pp from 3B ($31.81\%$) to 14B ($41.22\%$)—before saturating above $14$B--$32$B: quintupling Qwen2.5 from 14B to 72B adds only $+1.56$ pp under HQA ($42.78\%$), $+1.42$ pp under Persona ($40.20\%$), and $+0.77$ pp under Zero-shot ($37.36\%$), while Qwen3 reaches $42.22\%$ at 32B and Qwen3.5 reaches $44.33\%$ at 27B dense ($+3.95$ pp HQA over Persona) and $44.85\%$ at 122B-A10B MoE. Once past the ${\sim}7$B--$14$B threshold, richer respondent context outweighs brute-force scaling: adding respondent history to Qwen2.5-14B ($+4.64$ pp over Zero-shot) delivers roughly three times the gain of a fivefold parameter increase to 72B, allowing Qwen2.5-14B with HQA ($41.22\%$) to beat Qwen2.5-72B with Persona ($40.20\%$).

\header{Reasoning helps mainly on peer counts at steep time cost}
\label{sec:reasoning}
Unlike mathematical or coding problems whose intermediate steps admit objective verification, survey answers reflect subjective attitudes without a formal derivation path. Consistent with this distinction, turning reasoning on under Persona or HQA yields zero statistically significant improvements across all ten model--prompt pairs after Holm adjustment (Fig.~\ref{fig:scale-reasoning}d), with dense Qwen3-32B shifting by $-0.06$ pp on Persona and $-0.20$ pp on HQA. By contrast, when peer answers are explicitly listed in the prompt, reasoning significantly improves all five models under PRA ($+2.91$ to $+6.23$ pp, all Holm $P<0.05$) and three of five under DACA ($+3.84$ pp at 4B, $+3.08$ pp at 14B, and $+4.85$ pp at sparse Qwen3-30B-A3B, whereas Qwen3-32B rises non-significantly from $43.78\%$ to $44.86\%$, $+1.08$ pp, 95\% CI $-0.48$ to $2.63$, $n=5{,}011$). Step-by-step deliberation thus acts chiefly as an in-context aggregator over empirical peer counts and as a partial capacity substitute for smaller or sparser backbones, while increasing single-batch DACA wall time by $27\times$ to $166\times$—from $30$\,s to $3{,}515$\,s ($117\times$) at 4B, $34$\,s to $5{,}657$\,s ($166\times$) at 8B, $79$\,s to $5{,}128$\,s ($65\times$) at 14B, and $367$\,s to $9{,}913$\,s ($27\times$) at 32B (Fig.~\ref{fig:scale-reasoning}e)—making reasoning impractical for large-scale population simulation.

\header{Stronger general capability barely improves simulation}
\label{sec:capability}
Across the 12 models with published MMLU-Pro scores ($61.7$--$83.7$), Test-SS accuracy increases by only $0.158$, $0.173$, and $0.182$ points per MMLU-Pro point under HQA, PRA, and DACA—less than one-fifth of a 1:1 scaling rate, amounting to roughly $3.5$--$4.0$ pp across a 22-point MMLU-Pro span (Fig.~\ref{fig:scale-reasoning}f--h). Neither linear Pearson correlations ($r=0.55$, $0.52$, and $0.53$; two-sided $P=0.062$, $0.081$, and $0.073$) nor Spearman rank correlations ($\rho=0.52$, $0.48$, and $0.45$; $P=0.081$, $0.111$, and $0.138$) reach significance, and all 95\% slope intervals span zero. Models with moderate MMLU-Pro scores ($65.8$--$68.5$) such as Mimo-v2.5 ($46.8\%$ DACA) and Mimo-v2.5-Pro ($47.8\%$) match or outperform models above $83$ on MMLU-Pro such as DeepSeek-V4-Flash ($46.7\%$) and GPT-5-mini ($45.2\%$), whereas similarly scored models near $66$--$68$ MMLU-Pro differ by more than $4$ pp in survey accuracy (Gemma-3-27B-it, $42.5\%$, versus Mimo-v2.5, $46.8\%$). Because academic benchmarks reward deterministic deduction toward one right answer rather than calibrated priors over diverse social groups, general leaderboard rank is a poor proxy for human-simulation quality.

\subsection*{Supervised training struggles on new questions and shifted cohorts}
\label{sec:transfer}

\begin{figure*}[!tbp]
\centering
\includegraphics[width=\linewidth]{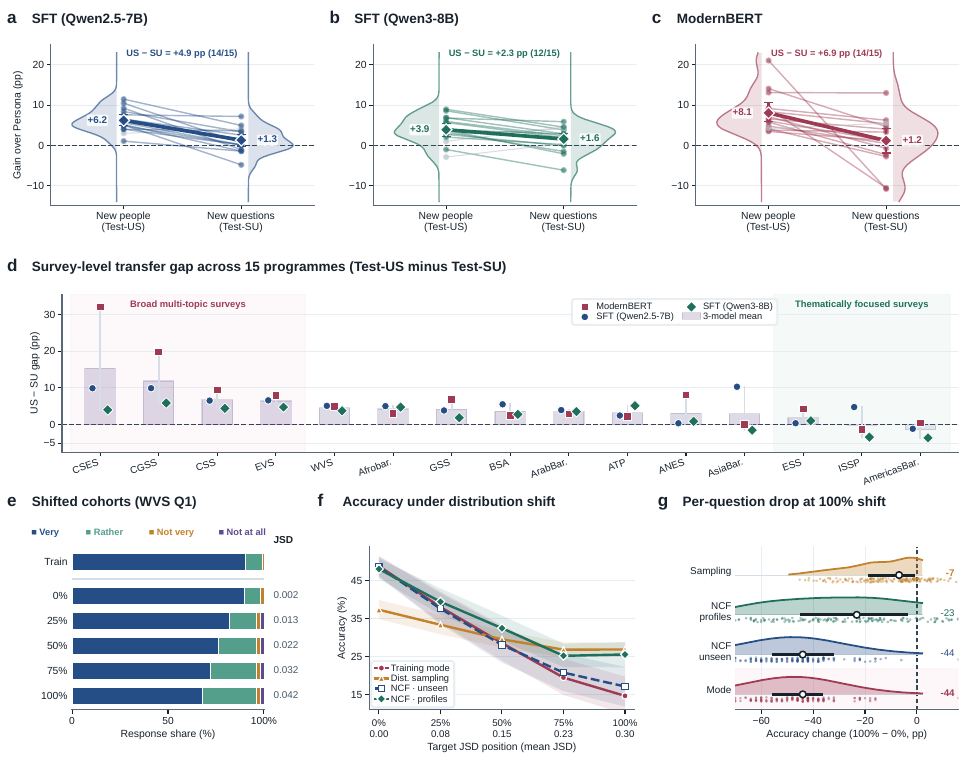}
\caption{\textbf{Cross-axis transfer asymmetry of supervised models and fragility under distribution shift.}
\textbf{a--c}, Accuracy gain over the 13-LLM Persona mean across all 15 surveys on unseen respondents (Test-US) versus unseen questions (Test-SU) for Qwen2.5-7B SFT, Qwen3-8B SFT, and ModernBERT. Thin lines connect paired surveys (colored where $\mathrm{US}>\mathrm{SU}$, grey otherwise), outer half-KDE violins show marginal distributions, and bold diamonds with error bars show 15-survey means and paired survey-bootstrap 95\% CIs (10,000 draws).
\textbf{d}, Survey-level cross-axis transfer gap ($\mathrm{Test\text{-}US}$ minus $\mathrm{Test\text{-}SU}$, in pp) ordered across all 15 programmes, showing individual model gaps and the three-model mean bar (shaded left, broad multi-topic surveys; shaded right, thematically focused surveys).
\textbf{e}, Controlled response-distribution shift construction on WVS Wave~7 illustrated for Q1 (importance of family), showing training shares alongside 50-person evaluation cohorts sampled at five relative positions (0\%--100\%) of each question's candidate Jensen--Shannon divergence (JSD) span.
\textbf{f}, Equal-weighted mean accuracy across 167 WVS questions ($\pm$ 2,000-draw question-bootstrap 95\% bands) across increasing JSD shift for training mode, training-distribution sampling, strictly unseen-user NCF, and profile-aware NCF.
\textbf{g}, Per-question accuracy change from 0\% to 100\% JSD shift across the 167 questions (half-KDE ridgelines, question dots, dark IQR bars, white median circles, and right-aligned medians).}
\label{fig:capability-transfer-shift}
\end{figure*}

In empirical survey research, out-of-sample generalization takes two distinct forms: extending an established questionnaire to newly sampled respondent cohorts (Test-US) versus pre-testing novel survey questions or policy scenarios before fieldwork (Test-SU). In addition, target cohorts in real deployments often differ in opinion composition from historical training samples due to subpopulation oversampling, regional polarization, or temporal drift. We evaluated cross-axis transfer across all 15 surveys by measuring the accuracy gain of Qwen2.5-7B SFT, Qwen3-8B SFT, and ModernBERT over the untuned 13-LLM Persona mean (10,000-draw paired survey-bootstrap 95\% CIs; Fig.~\ref{fig:capability-transfer-shift}a--d), and then tested robustness under controlled train--test response-distribution shift across 167 questions on WVS Wave~7 (800 training and 200 evaluation respondents; Fig.~\ref{fig:capability-transfer-shift}e--g).

\header{Fine-tuning generalizes across people better than questions} All three trained models generalize strongly to unseen people answering familiar questions (Test-US) but transfer weakly to familiar people answering unseen questions (Test-SU; Fig.~\ref{fig:capability-transfer-shift}a--c). Qwen2.5-7B SFT outperforms the 13-LLM Persona baseline by $+6.20$ pp on Test-US versus $+1.27$ pp on Test-SU, a paired cross-axis gap of $+4.94$ pp (95\% CI $3.26$--$6.65$, positive in 14 of 15 surveys). Qwen3-8B SFT shows a consistent $+2.32$ pp gap ($+3.87$ versus $+1.55$ pp, 95\% CI $0.77$--$3.72$, positive in 12 of 15 surveys), and ModernBERT exhibits the largest asymmetry at $+6.90$ pp ($+8.06$ versus $+1.16$ pp, 95\% CI $3.28$--$11.54$, positive in 14 of 15 surveys).

\header{Unseen-question transfer fails sharpest in broad surveys} Breaking the Test-US minus Test-SU gap down across individual survey programmes explains why unseen-question transfer fails (Fig.~\ref{fig:capability-transfer-shift}d). Broad national and electoral surveys whose questionnaires span loosely related topics—most notably CSES, CGSS, CSS, and EVS—suffer the steepest cross-axis drops, reaching $8.0$--$32.0$ pp for ModernBERT and $6.6$--$10.3$ pp for Qwen2.5-7B SFT (with Test-SU accuracy falling below untuned Persona prompting in CGSS and EVS). Conversely, thematically focused surveys whose items probe a coherent domain—such as ESS, ISSP (Social Inequality), and AmericasBarometer—display near-zero or slightly negative gaps ($-3.57$ to $+4.30$ pp across models), because ideological and demographic patterns learned on training items remain predictive of closely related held-out items. Moreover, discriminative encoder classification (ModernBERT) overfits seen-question decision boundaries far more sharply than LoRA fine-tuning atop pretrained causal LLMs, indicating that supervised training primarily memorizes item-specific option priors and local demographic--answer links rather than learning a general model of human belief formation.

\header{Distribution shift breaks marginal-reliant predictors}
\label{sec:shift}
Holding WVS Wave~7 training distributions fixed while shifting 50-person evaluation cohorts across five relative JSD levels (mean realized JSD rising from $0.0004$ at 0\% shift to $0.3048$ at 100\% shift; Fig.~\ref{fig:capability-transfer-shift}e--g) exposes the fragility of marginal-driven predictors. Training-mode accuracy collapses by $34.23$ pp from $48.91\%$ to $14.68\%$ (median per-question drop $-44$ pp), and strictly unseen-user NCF—which averages over training-user embeddings when target-respondent history is unavailable—collapses in parallel by $31.57$ pp from $48.73\%$ to $17.16\%$ (median drop $-44$ pp). By contrast, sampling from the training distribution degrades gradually ($37.40\%$ to $26.92\%$; median drop $-7$ pp), and profile-aware NCF conditioned on observed target-respondent background answers preserves substantially higher accuracy under maximal shift ($48.15\%$ to $25.61\%$; median drop $-23$ pp). Without respondent-specific behavioral conditioning, high seen-question accuracy largely reflects majority-mode memorization that fails as soon as target subpopulations shift.

\subsection*{An open platform separates model priors from system engineering}

\begin{figure*}[!tbp]
\centering
\includegraphics[width=\linewidth]{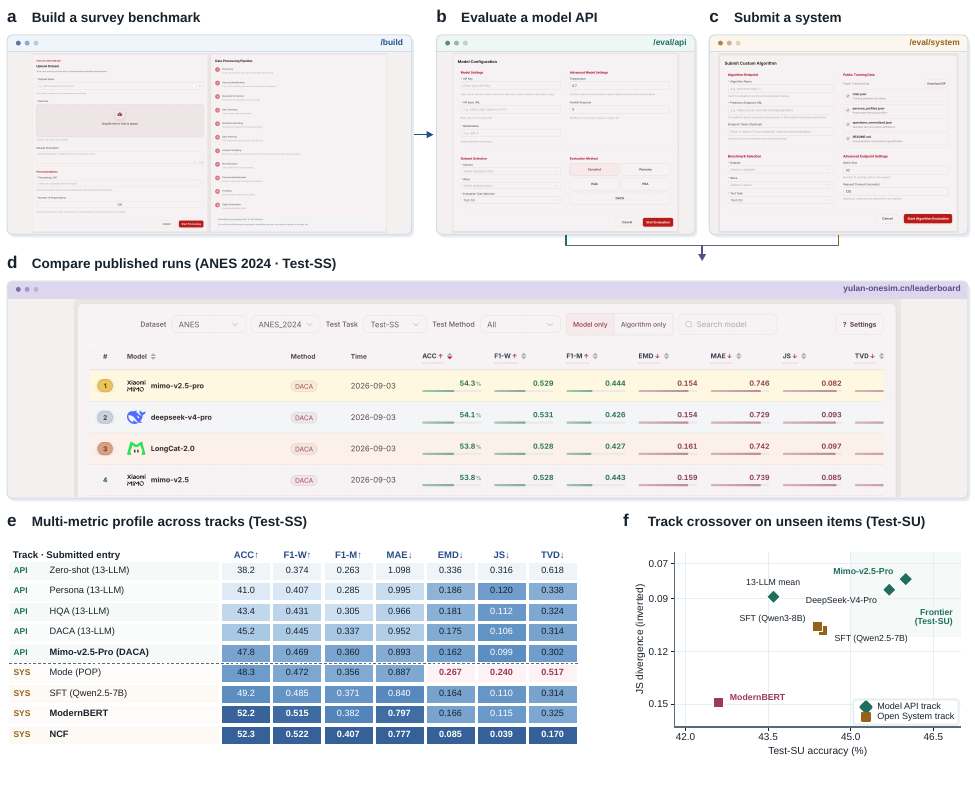}
\caption{\textbf{Workflow and system-level evaluation results on the \model{} public platform.}
\textbf{a}, Cloud benchmark-construction service (\texttt{/build}) executing the 11-step parsing, cleaning, rewriting, profiling, and two-axis splitting pipeline on uploaded survey archives.
\textbf{b}, Model API track (\texttt{/eval/api}) scoring OpenAI-compatible endpoints against hidden test labels under platform-fixed prompts.
\textbf{c}, Open System track (\texttt{/eval/system}) providing public training bundles and scoring arbitrary prediction endpoints via batched \texttt{POST /predict} requests.
\textbf{d}, Multi-metric live leaderboard (\texttt{/leaderboard}) illustrated for ANES~2024 under Test-SS.
\textbf{e}, Record-weighted 15-survey Test-SS comparison across all seven leaderboard metrics—accuracy (ACC), weighted and macro F1 (F1-W, F1-M), mean absolute error (MAE), Earth Mover's distance (EMD), Jensen--Shannon divergence (JS), and total variation distance (TVD)—contrasting Model API (\texttt{API}) and Open System (\texttt{SYS}) entries (rose cells highlight Mode [POP]'s severe distributional error despite high accuracy).
\textbf{f}, Track crossover on unseen questions (15-survey Test-SU), plotting exact-match accuracy against JS divergence (inverted axis; shaded upper-right region marks the Pareto frontier where Model API entries surpass trained Open System baselines on both individual and distributional fidelity).}
\label{fig:evaluation-platform}
\end{figure*}

Static benchmark files age as model pretraining cutoffs advance, and reimplementing data loaders, prompts, and option parsers across studies introduces comparison noise. We therefore deployed \model{} as a live public platform\footnote{\url{https://www.yulan-onesim.cn/evaluation}} uniting cloud benchmark construction (\texttt{/build}), server-side blind evaluation across a fixed-prompt Model API track (\texttt{/eval/api}) and a black-box Open System track (\texttt{/eval/system}), and a multi-metric leaderboard (\texttt{/leaderboard}; Fig.~\ref{fig:evaluation-platform}a--d and Methods). Comparing all evaluated entries across the platform's seven standard metrics and two submission tracks over all 15 surveys demonstrates why multi-metric, dual-track blind evaluation is necessary (Fig.~\ref{fig:evaluation-platform}e,f).

\header{Cloud construction standardizes diverse raw survey files} Through \texttt{/build} (Fig.~\ref{fig:evaluation-platform}a), researchers upload a raw survey archive and codebook (up to 500\,MB), select a processing LLM and respondent sample cap, and run the exact 11-step pipeline audited in Fig.~\ref{fig:s2bench-pipeline}e to obtain a downloadable two-axis benchmark in standardized \model{} format. Newly fielded or proprietary surveys can thus be converted into contamination-free testbeds without writing custom parsers.

\header{Multi-metric scoring exposes trade-offs behind accuracy} Scoring every run jointly on exact-match (accuracy, weighted F1, and macro F1), ordinal (MAE), and distributional metrics (EMD, JS divergence, and TVD) across the 15 surveys reveals trade-offs that single-metric tables miss (Fig.~\ref{fig:evaluation-platform}d,e). On Test-SS, for instance, Mode (POP) slightly exceeds the strongest Model API entry, Mimo-v2.5-Pro under DACA, on exact-match accuracy ($48.3\%$ versus $47.8\%$), yet suffers $2.4\times$ higher JS divergence ($0.240$ versus $0.099$) and $1.7\times$ higher TVD ($0.517$ versus $0.302$) because collapsing every prediction onto the modal option erases minority shares. Likewise, ModernBERT leads neural systems on Test-SS accuracy ($52.2\%$) and ordinal MAE ($0.797$), whereas Mimo-v2.5-Pro under DACA achieves lower distributional divergence ($\mathrm{JS}=0.099$ and $\mathrm{TVD}=0.302$ versus $0.115$ and $0.325$), and moving from Zero-shot to Persona within the Model API track cuts JS divergence from $0.316$ to $0.120$ and TVD from $0.618$ to $0.338$.

\header{Dual-track blind testing separates model and system gains} Keeping ground-truth test labels hidden on the server while separating the Model API track (\texttt{/eval/api}; Fig.~\ref{fig:evaluation-platform}b) from the Open System track (\texttt{/eval/system}; Fig.~\ref{fig:evaluation-platform}c) clarifies the complementary strengths of foundation models and task-engineered systems. When target questions are present in the public training bundle (Test-SS; Fig.~\ref{fig:evaluation-platform}e), Open System entries that fit matrix structure directly—NCF ($52.3\%$ accuracy, $0.407$ macro F1, $\mathrm{JS}=0.039$), ModernBERT ($52.2\%$, $0.382$ macro F1), and Qwen2.5-7B SFT ($49.2\%$, $0.371$ macro F1)—surpass standardized-prompt Model API runs. When evaluating unseen questions (Test-SU; Fig.~\ref{fig:evaluation-platform}f), however, Model API entries occupy the joint individual-and-distributional frontier: Mimo-v2.5-Pro ($46.0\%$ accuracy, $0.312$ macro F1, $\mathrm{JS}=0.079$) and DeepSeek-V4-Pro ($45.7\%$, $0.308$ macro F1, $\mathrm{JS}=0.085$) outperform both LoRA-tuned SFT systems ($44.4\%$--$44.5\%$ accuracy, $\mathrm{JS}=0.106$--$0.108$) and ModernBERT ($42.6\%$ accuracy, $0.261$ macro F1, $\mathrm{JS}=0.149$) across every metric category.

\section*{Discussion}
\label{sec:conclusion}

Our results demonstrate that faithfully simulating individual human survey responses remains an open scientific challenge for contemporary LLMs. Across 15 survey families, 13 foundation models, five prompting regimes, and three supervised baselines, even the strongest methods recover only 40--52\% of held-out responses—a ceiling that falls well short of the reliability required for high-stakes policy or behavioral forecasting. Equally important, decomposing evaluation along the respondent and question axes reveals failure modes that static imputation benchmarks conceal. On seen questions (Test-SS and Test-US), supervised classifiers and population-conditioned prompts can inflate headline accuracy by exploiting question-specific majority modes, yet this gain comes at the expense of individual matching fidelity, minority-group accuracy, and robustness under distribution shift (Figs.~\ref{fig:exp1-overall-accuracy}f,h and~\ref{fig:capability-transfer-shift}e--g). Ultimately, the goal of LLM-based social simulation is genuine individual personalization—capturing why specific people diverge from the crowd—rather than gaming headline accuracy through population-marginal shortcuts. Evaluating social simulators therefore requires separating within-matrix interpolation from out-of-sample generalization and pairing aggregate accuracy with heterogeneity-sensitive diagnostics.

A central implication of our findings is that progress on general-purpose LLM benchmarks does not automatically yield proportionate gains in human simulation. Parameter scaling saturates rapidly above ${\sim}14$B--$32$B parameters, cross-model accuracy rises by less than $0.2$ percentage points per point of MMLU-Pro, and test-time reasoning increases wall time by $27\times$--$166\times$ while delivering statistically reliable gains chiefly when explicit population distributions are supplied (PRA and DACA) rather than from individual personas or answer histories alone (Fig.~\ref{fig:scale-reasoning}). We view this decoupling as reflecting a structural misalignment between standard post-training objectives and social simulation: instruction tuning and preference alignment reward normative, consensus-seeking, and rationalized responses, whereas real survey populations exhibit genuine value pluralism, socially non-desirable viewpoints, and boundedly rational heuristics. Closing this gap will likely require training objectives explicitly calibrated to population heterogeneity and individual-level behavioral regularities rather than relying on general reasoning scale alone.

The sharp transfer asymmetry of supervised fine-tuning—strong gains on unseen respondents answering familiar questions (Test-US) versus minimal transfer to novel questions (Test-SU), especially in broad multi-topic surveys—points to a complementary structural insight (Fig.~\ref{fig:capability-transfer-shift}a--d). Demographic and attitudinal correlations among people appear sufficiently regular to support cross-person generalization once a model has seen a question's response distribution, whereas survey questions vary widely in framing, domain, and ordinal scale semantics, limiting zero-shot transfer to unseen items. Hybrid approaches that combine the broad semantic priors of foundation models with respondent-history conditioning (HQA) and shift-resilient calibration represent a promising direction for dynamic social simulation.

Several limitations warrant consideration. First, because \model{} integrates publicly available academic survey archives, we cannot rule out that some questionnaires or aggregate statistics appeared in the pretraining corpora of evaluated LLMs; nonetheless, the modest 40--52\% accuracy ceiling and the invariance of Zero-shot performance across splits indicate that memorization does not solve individual-level prediction. Second, survey responses capture self-reported attitudes rather than direct real-world behaviors, and future benchmarks should link survey items to behavioral outcomes where available. By releasing both our source-agnostic construction pipeline and our blind, dual-track evaluation platform, we enable researchers to ingest newly fielded or proprietary survey waves prospectively—supporting contamination-free longitudinal evaluation as both LLMs and societies evolve.

\section*{Methods}

\subsection*{Formulation of Survey-Based Social Simulation}
\label{sec:problem_formulation}

We evaluate a social simulator by asking it to reproduce the answers that real people gave to a real questionnaire.
This section fixes the notation used throughout the paper.
Calligraphic capitals denote sets, lowercase italics their elements, and a hat a model prediction rather than an observation.

\noindent\textbf{\emph{Respondents, questions, answers, and personas.}}
A survey administers a questionnaire to a sample of people, giving a respondent set $\mathcal{R}=\{r_1,\ldots,r_N\}$ and a target-question set $\mathcal{Q}=\{q_1,\ldots,q_M\}$.
Each question $q\in\mathcal{Q}$ carries a respondent-facing text $t_q$ and an \emph{ordered} option list $\mathcal{A}_q=(a_{q,0},\ldots,a_{q,m_q-1})$ of length $m_q$, where $a_{q,k}$ is the text of the $k$-th option; the order matters, because many survey scales are ordinal.
Answering $q$ means selecting one index from the \emph{answer space} $\mathcal{Y}_q=\{0,1,\ldots,m_q-1\}$, and we write $y_{r,q}\in\mathcal{Y}_q$ for the answer that respondent $r$ actually gave to $q$.
Surveys are rarely complete, so we let $\mathcal{O}\subseteq\mathcal{R}\times\mathcal{Q}$ collect the pairs whose answer was observed and take the survey data to be the set of triples $\mathcal{D}=\{(r,q,y_{r,q}) : (r,q)\in\mathcal{O}\}$, equivalently a partially observed \emph{answer matrix} $\mathbf{Y}$ of size $N\times M$ whose entry $\mathbf{Y}_{ij}$ equals $y_{r_i,q_j}$ when $(r_i,q_j)\in\mathcal{O}$ and is left blank otherwise.
Respondents and questions, the two axes of this matrix, are the two axes along which \model{} evaluates generalization.
Part of every questionnaire records who the respondent is rather than what they think.
We write $\mathcal{Q}_{\mathrm{per}}$ for these background questions, kept separate from the target questions $\mathcal{Q}$, and verbalize each respondent's background answers into a natural-language \emph{persona profile} $p_r$.
The profile is what a simulator is told about $r$; it never contains an answer to a target question.

\noindent\textbf{\emph{Context.}}
Beyond the persona, a simulator may be shown other cells of the answer matrix.
For a target pair $(r,q)$ there are two natural sources: the same respondent's answers to other questions, $\mathcal{C}^{\mathrm{his}}_{r,q}=\{(q',y_{r,q'})\in\mathcal{D} : q'\in\mathcal{Q},\ q'\neq q\}$, and other respondents' answers to the same question, $\mathcal{C}^{\mathrm{pop}}_{r,q}=\{(r',y_{r',q})\in\mathcal{D} : r'\in\mathcal{R},\ r'\neq r\}$.
A prompting method is a choice of context $c_{r,q}$ from these sources: $c_{r,q}=\emptyset$, $c_{r,q}=\mathcal{C}^{\mathrm{his}}_{r,q}$, $c_{r,q}=\mathcal{C}^{\mathrm{pop}}_{r,q}$, or $c_{r,q}=\mathcal{C}^{\mathrm{his}}_{r,q}\cup\mathcal{C}^{\mathrm{pop}}_{r,q}$.
\nameref{sec:experiments} evaluates exactly these four choices.

\noindent\textbf{\emph{The simulation task.}}
A \emph{simulator} $f_{\theta}$ is a model with parameters $\theta$ that reads a persona, a context, and a question, and returns one option index:
\begin{equation}
    \hat{y}_{r,q}
    =
    f_{\theta}\bigl(p_r,\ c_{r,q},\ t_q,\ \mathcal{A}_q\bigr)
    \ \in\ \mathcal{Y}_q .
    \label{eq:task}
\end{equation}
Given a test set $\mathcal{T}\subseteq\mathcal{D}$, we score the simulator by how often it recovers the recorded answer,
\begin{equation}
    \mathrm{Acc}(f_{\theta};\mathcal{T})
    =
    \frac{1}{|\mathcal{T}|}\sum_{(r,q,y_{r,q})\in\mathcal{T}}
    \mathbb{I}\bigl[\hat{y}_{r,q}=y_{r,q}\bigr].
    \label{eq:acc}
\end{equation}
The evaluation settings of \nameref{sec:benchmark_processing} differ only in which test set $\mathcal{T}$ is used: whether the respondent $r$, the question $q$, both, or neither were available while fitting $\theta$.

\begin{workedexample}[Worked example: simulation task]
Take a respondent $r$ whose background answers yield the persona profile
\begin{quote}
$p_r$ = ``A woman aged 40 to 44 living in a mid-sized city. She holds a bachelor's degree, works full time in the private sector, is married with two children, and attends religious services a few times a year.''
\end{quote}
Take a target question $q$ with $t_q$ = ``How much of the time do you think you can trust the national government to do what is right?'' and the ordered options
\begin{equation*}
\mathcal{A}_q=(\underbrace{\text{Just about always}}_{a_{q,0}},\ \underbrace{\text{Most of the time}}_{a_{q,1}},\ \underbrace{\text{Only some of the time}}_{a_{q,2}},\ \underbrace{\text{Never}}_{a_{q,3}}),
\end{equation*}
so $m_q=4$ and $\mathcal{Y}_q=\{0,1,2,3\}$.
Suppose the context supplies one cell from each source: this respondent answered ``Somewhat dissatisfied'' about the state of the economy, and another respondent with a similar background answered $a_{q,2}$ to $q$.
The simulator receives $(p_r, c_{r,q}, t_q, \mathcal{A}_q)$ and must return a single index.
It returns $\hat{y}_{r,q}=2$, meaning ``Only some of the time''.
The woman's recorded answer is $y_{r,q}=2$, so this instance counts as correct in Equation~\eqref{eq:acc}.
Had it returned $\hat{y}_{r,q}=1$, the instance would count as wrong, even though the two options are adjacent on the scale.
\end{workedexample}

\subsection*{\model: A Comprehensive Benchmark for Social Simulation}
\label{sec:method}

This section presents the methodological design of \model{} in two parts.
\nameref{sec:pipeline} describes the construction pipeline, which turns raw survey materials into the prediction task of \nameref{sec:problem_formulation} and partitions the answer matrix into the four evaluation settings.
\nameref{sec:platform} describes the architecture and blind evaluation protocol of the public platform, which lets users compare existing methods, build new benchmarks from uploaded survey archives, and submit new models or prediction systems for server-side scoring.

\subsubsection*{Construction Pipeline}
\label{sec:pipeline}

As shown in Figure~\ref{fig:s2bench-pipeline}, the pipeline has three stages.
\emph{Question processing} extracts survey items from raw materials, removes invalid options and unusable items, rewrites questions into self-contained forms, and normalizes recorded responses into option indices.
\emph{Persona processing} separates background questions from target questions and converts each respondent's background answers into a textual profile.
\emph{Benchmark processing} partitions the respondent--question answer matrix along both axes to define the four evaluation settings.
Every stage is agnostic to the survey source, so a new survey can be added without new source-specific code.
The complete system prompts used at each LLM-based step are given in Supplementary Section~\ref{app:prompts}.

\noindent\textbf{\emph{Question processing.}}
This stage turns the files released with a survey into normalized questions and answers, in five steps that each consume the output of the previous one.

\emph{(i) Parsing.}
A survey is distributed as a set of \emph{raw sources}, the files released with it: questionnaire documents that show the questions as respondents saw them, codebooks that list every variable with its label and answer codes, statistical metadata, and tabular data files that store one row of coded answers per respondent.
The \emph{format} $f$ of a source is its file type (e.g., PDF, DOCX, or CSV).
Since formats differ in structure, a format-specific parser $\phi_f$ converts each source $x$ into plain text $z=\phi_f(x)$ that keeps the survey content, namely question wording, variable labels (e.g., \texttt{TRUSTGOV}), and value labels (e.g., \texttt{1 = Just about always}), and discards file structure.
A codebook can run to hundreds of pages, more than an LLM reads reliably in one pass, so we split $z$ into consecutive chunks $z_1,\ldots,z_n$.

\emph{(ii) Extraction.}
An LLM extractor $\mathrm{Ext}_\theta$ reads each chunk and returns the survey items it contains as \emph{question objects}, i.e., structured records with a question identifier (e.g., \texttt{V201}), the respondent-facing text $t_q$, the question type (e.g., single-choice, multiple-response, open-ended, or numeric), the raw option list $\mathcal{A}^{\mathrm{raw}}_q$ with the response code of each option, and source metadata recording where the item was found.
A chunk without a usable item returns the empty set, and the union over chunks gives the raw question set $\mathcal{Q}^{\mathrm{raw}}=\bigcup_{j} \mathrm{Ext}_\theta(z_j)$.

\emph{(iii) Cleaning.}
Raw option lists mix substantive answers with \emph{missing-value labels}, which record that no substantive answer was given (e.g., ``Don't know'' or ``Refused'').
An LLM classifier collects these labels across the survey into an invalid-label set $\mathcal{M}$, and we remove them from every option list, $\mathcal{A}_q=\{a\in\mathcal{A}^{\mathrm{raw}}_q : a\notin\mathcal{M}\}$, which leaves $m_q=|\mathcal{A}_q|$ options.
On the cleaned questions, an LLM quality reviewer $\mathrm{Flt}_\theta$ issues a decision $d_q=\mathrm{Flt}_\theta(q,\mathcal{A}_q)\in\{\mathrm{keep},\mathrm{remove}\}$, removing items that are incomplete, ambiguous, or structurally defective.
Because the prediction task asks for exactly one option, we further keep only single-choice questions with 2 to 12 options, excluding open-ended, numeric, unsupported, and multiple-response items (e.g., ``Select all that apply''):
\begin{equation}
    \mathcal{Q}^{\mathrm{clean}} = \{q \in \mathcal{Q}^{\mathrm{raw}} : q \text{ is single-choice},\ d_q = \mathrm{keep},\ 2 \leq m_q \leq 12\}.
\end{equation}

\emph{(iv) Rewriting.}
Many retained items are written to be read in context and are unclear on their own.
A codebook may give only a \emph{telegraphic label} (e.g., ``Trust in national govt -- how often right''), and a questionnaire item may contain a \emph{deictic reference} that points to its surroundings (e.g., ``And what about the second one?'').
Since a simulator sees each question in isolation, an LLM rewriter turns $t_q$ into a self-contained question $\tilde{t}_q=\mathrm{Rew}_\theta(t_q)$, preserving the original language, the meaning, and the option order.

\emph{(v) Normalization.}
Data files store each answer as the response code of the chosen option, and these codes are rarely consecutive (e.g., 1--4 for valid options and 8 or 9 for missing values).
For each question we define an index map $g_q:\mathcal{C}^{\mathrm{raw}}_q\rightarrow\mathcal{Y}_q$ from the codes $\mathcal{C}^{\mathrm{raw}}_q$ of the retained options to zero-based indices in option order (e.g., $1\mapsto 0,\ldots,4\mapsto 3$).
Applying $g_q$ to the data files turns every recorded answer into an index, and an answer whose code belongs to a removed option receives no index and is treated as unobserved.
The stage thus outputs the processed questions $(q,\tilde{t}_q,\mathcal{A}_q,g_q)$, which form the normalized question set $\mathcal{Q}_{\mathrm{all}}$, together with the answer triples $\mathcal{D}_{\mathrm{all}}=\{(r,q,y_{r,q}) : r\in\mathcal{R},\ q\in\mathcal{Q}_{\mathrm{all}}\}$ of all observed answers.

\begin{workedexample}[Worked example: question processing]
We trace the target question $q$ of the worked example in \nameref{sec:problem_formulation} back to its raw source.

\emph{Parsing.} The raw source $x$ is a PDF codebook ($f=\text{PDF}$), and its textual representation $z=\phi_f(x)$ contains the entry
\begin{quote}\small\ttfamily
V201 TRUSTGOV. Trust in national govt -- how often right\\
1 Just about always \quad 2 Most of the time \quad 3 Only some of the time\\
4 Never \quad 8 Don't know \quad 9 Refused
\end{quote}

\emph{Extraction.} $\mathrm{Ext}_\theta$ turns this entry into a single-choice question object $q\in\mathcal{Q}^{\mathrm{raw}}$ with identifier V201, telegraphic text $t_q$ = ``Trust in national govt -- how often right'', and raw options
\begin{equation*}
\begin{aligned}
\mathcal{A}^{\mathrm{raw}}_q={}&(\text{Just about always},\ \text{Most of the time},\ \text{Only some of the time},\\
&\phantom{(}\text{Never},\ \text{Don't know},\ \text{Refused}).
\end{aligned}
\end{equation*}

\emph{Cleaning.} ``Don't know'' and ``Refused'' belong to $\mathcal{M}$, so
\begin{equation*}
\mathcal{A}_q=(\text{Just about always},\ \text{Most of the time},\ \text{Only some of the time},\ \text{Never}),\qquad m_q=4.
\end{equation*}
The reviewer returns $d_q=\mathrm{keep}$, and since $q$ is single-choice with $2\leq m_q\leq 12$, we have $q\in\mathcal{Q}^{\mathrm{clean}}$.
By contrast, an item such as ``Which of these news sources do you use? (Select all that apply)'' is a multiple-response item and is excluded.

\emph{Rewriting.} $\mathrm{Rew}_\theta$ resolves the telegraphic label into $\tilde{t}_q$ = ``How much of the time do you think you can trust the national government to do what is right?'', keeping the four options and their order unchanged.

\emph{Normalization.} The raw codes of the retained options are mapped as $g_q(1)=0$, $g_q(2)=1$, $g_q(3)=2$, $g_q(4)=3$, so the respondent $r$ of \nameref{sec:problem_formulation}, recorded with code 3, has the answer $y_{r,q}=2$, while an answer coded 8 or 9 receives no index and is treated as unobserved.

\emph{Output.} The tuple $(q,\tilde{t}_q,\mathcal{A}_q,g_q)$ enters $\mathcal{Q}_{\mathrm{all}}$, and her recorded code 3 enters $\mathcal{D}_{\mathrm{all}}$ as $(r,q,2)$.
\end{workedexample}

\noindent\textbf{\emph{Persona processing.}}
A questionnaire mixes two kinds of questions: \emph{background questions} record who a respondent is (e.g., age or education), while \emph{substantive questions} ask what the respondent thinks or does (e.g., trust in government).
This stage separates the two and turns each respondent's background answers into a profile, in three steps.

\emph{(i) Persona identification.}
An LLM persona identifier $\mathrm{Cls}_\theta$ assigns each $q\in\mathcal{Q}_{\mathrm{all}}$ a persona score $s_q=\mathrm{Cls}_\theta(q)\in[0,1]$, which is high when $q$ describes respondent attributes rather than substantive attitudes.
With threshold $\tau_{\mathrm{per}}=0.8$, the persona-question set is $\mathcal{Q}_{\mathrm{per}}=\{q\in\mathcal{Q}_{\mathrm{all}} : s_q\geq\tau_{\mathrm{per}}\}$ and the target-question set is $\mathcal{Q}=\mathcal{Q}_{\mathrm{all}}\setminus\mathcal{Q}_{\mathrm{per}}$; only target questions enter the answer matrix to be predicted.

\emph{(ii) Verbalization.}
For each respondent $r$, we replace every observed answer to a persona question by the text of the chosen option, giving the \emph{persona facts} $\mathcal{P}_r=\{(q,a_{q,y}) : (r,q,y)\in\mathcal{D}_{\mathrm{all}},\ q\in\mathcal{Q}_{\mathrm{per}}\}$ (e.g., $(q^{\mathrm{edu}},\text{Bachelor's degree})$).

\emph{(iii) Profile writing.}
An LLM profile writer turns these facts into a third-person paragraph $p_r=\mathrm{Prf}_\theta(\mathcal{P}_r)$.
The writer may use only facts in $\mathcal{P}_r$ and may not infer attitudes or add unobserved traits, so $p_r$ carries background information alone and never reveals an answer to a target question.

\begin{workedexample}[Worked example: persona processing]
Besides the trust question $q$ above, $\mathcal{Q}_{\mathrm{all}}$ contains questions such as $q^{\mathrm{sex}}$ ``What is your sex?'', $q^{\mathrm{age}}$ ``What is your age group?'', $q^{\mathrm{edu}}$ ``What is the highest level of education you have completed?'', and $q^{\mathrm{rel}}$ ``How often do you attend religious services?''.

\emph{Persona identification.} $\mathrm{Cls}_\theta$ assigns $s_{q^{\mathrm{sex}}}=0.98$, $s_{q^{\mathrm{age}}}=0.97$, $s_{q^{\mathrm{edu}}}=0.96$, $s_{q^{\mathrm{rel}}}=0.85$, and $s_q=0.03$.
With $\tau_{\mathrm{per}}=0.8$, the first four questions enter $\mathcal{Q}_{\mathrm{per}}$, whereas $q$ remains in the target set $\mathcal{Q}$.

\emph{Verbalization.} For the respondent $r$ of \nameref{sec:problem_formulation}, the observed persona answers give
\begin{equation*}
\begin{aligned}
\mathcal{P}_r=\{&(q^{\mathrm{sex}},\text{Female}),\ (q^{\mathrm{age}},\text{40--44}),\ (q^{\mathrm{edu}},\text{Bachelor's degree}),\ (q^{\mathrm{emp}},\text{Full time, private sector}),\\
&(q^{\mathrm{mar}},\text{Married}),\ (q^{\mathrm{chi}},\text{Two children}),\ (q^{\mathrm{urb}},\text{Mid-sized city}),\ (q^{\mathrm{rel}},\text{A few times a year})\}.
\end{aligned}
\end{equation*}

\emph{Profile writing.} $\mathrm{Prf}_\theta$ writes
\begin{quote}
$p_r$ = ``A woman aged 40 to 44 living in a mid-sized city. She holds a bachelor's degree, works full time in the private sector, is married with two children, and attends religious services a few times a year.''
\end{quote}
Every statement in $p_r$ is backed by a fact in $\mathcal{P}_r$. Her answer $y_{r,q}=2$ to the trust question is not a persona fact, so it never appears in the profile.
\end{workedexample}

\paragraph*{Benchmark processing.}
\label{sec:benchmark_processing}
This stage splits the answers to target questions into one training set and four test sets, in three steps.

\emph{(i) Answer matrix.}
Restricting $\mathcal{D}_{\mathrm{all}}$ to target questions gives $\mathcal{D}_{\mathcal{Q}}=\{(r,q,y_{r,q})\in\mathcal{D}_{\mathrm{all}} : q\in\mathcal{Q}\}$, which is the survey data $\mathcal{D}$ and the partially observed answer matrix $\mathbf{Y}$ of \nameref{sec:problem_formulation}.

\emph{(ii) Holdout sampling.}
To test whether a model generalizes to people and questions it has never seen, we hold out entire rows and columns of $\mathbf{Y}$.
Under a fixed seed, we sample $20\%$ of the respondents as the unseen respondent set $\mathcal{R}_{\mathrm{un}}\subset\mathcal{R}$ and $20\%$ of the target questions as the unseen question set $\mathcal{Q}_{\mathrm{un}}\subset\mathcal{Q}$, and take the complements $\mathcal{R}_{\mathrm{se}}=\mathcal{R}\setminus\mathcal{R}_{\mathrm{un}}$ and $\mathcal{Q}_{\mathrm{se}}=\mathcal{Q}\setminus\mathcal{Q}_{\mathrm{un}}$ as the seen sets.

\emph{(iii) Partition.}
Crossing the two axes divides the matrix into four blocks,
\begin{equation}
    \mathcal{D}_{\sigma_r\sigma_q} =
    \{(r,q,y_{r,q})\in\mathcal{D}_{\mathcal{Q}} : r\in \mathcal{R}_{\sigma_r},\ q\in \mathcal{Q}_{\sigma_q}\},
    \qquad \sigma_r,\sigma_q\in\{\mathrm{se},\mathrm{un}\},
\end{equation}
where the first subscript refers to respondents and the second to questions; for example, $\mathcal{D}_{\mathrm{unse}}$ holds the answers of unseen respondents to seen questions.
The three blocks with at least one unseen axis serve directly as test sets, $\text{Test-US}=\mathcal{D}_{\mathrm{unse}}$, $\text{Test-SU}=\mathcal{D}_{\mathrm{seun}}$, and $\text{Test-UU}=\mathcal{D}_{\mathrm{unun}}$.
The seen--seen block is split at the record level: $20\%$ of its records become Test-SS, and the remainder becomes the training set $\mathcal{D}_{\mathrm{train}}=\mathcal{D}_{\mathrm{sese}}\setminus\text{Test-SS}$.
This yields one training set and four test sets, each corresponding to a distinct kind of generalization.
Test-SS is \emph{missing value imputation} (MVI), where both the respondent and the question have been seen.
Test-US is \emph{dynamic respondent generalization} (DRG), where the question is familiar but the respondent is new.
Test-SU is \emph{dynamic question generalization} (DQG), where the respondent is familiar but the question is new.
Test-UU is \emph{dynamic respondent--question generalization} (DRQG), where neither has been seen.
The static evaluation of prior benchmarks corresponds to Test-SS alone.

\begin{workedexample}[Worked example: benchmark partitioning]
\emph{Answer matrix.} Consider a toy survey with $\mathcal{R}=\{r_1,\ldots,r_5\}$ and $\mathcal{Q}=\{q_1,\ldots,q_5\}$, where $r_1$ is the respondent $r$ above and $q_1$ is the trust question $q$.
Its observed answers $\mathcal{D}_{\mathcal{Q}}$ form the matrix below, in which ``$\cdot$'' marks an unobserved cell.

\emph{Holdout sampling and partition.} Sampling at ratio $0.2$ gives $\mathcal{R}_{\mathrm{un}}=\{r_5\}$ and $\mathcal{Q}_{\mathrm{un}}=\{q_5\}$, so the rules divide the matrix into four blocks:
\begin{equation*}
\mathbf{Y}=\;
\begin{array}{c|cccc|c}
      & q_1 & q_2 & q_3 & q_4 & q_5\\ \hline
r_1   & \boxed{2} & 0 & 3 & \cdot & 1\\
r_2   & 1 & \cdot & 1 & 1 & 0\\
r_3   & 2 & 2 & \cdot & \boxed{0} & \cdot\\
r_4   & 3 & \boxed{3} & 2 & 1 & 2\\ \hline
r_5   & 1 & \cdot & 0 & 2 & 1
\end{array}
\end{equation*}

\emph{Test and training sets.} The top-left block $\mathcal{D}_{\mathrm{sese}}$ holds 13 observed cells; $20\%$ of them, the three boxed cells, become Test-SS, and the other 10 form $\mathcal{D}_{\mathrm{train}}$.
The row of $r_5$ under $q_1$--$q_4$ gives Test-US (3 cells), the column of $q_5$ for $r_1$--$r_4$ gives Test-SU (3 cells), and the corner cell $(r_5,q_5)$ gives Test-UU (1 cell).
The running instance $(r,q)=(r_1,q_1)$ is a boxed cell and hence an MVI instance: the training set contains both $r$'s answers to other questions ($q_2$ and $q_3$) and other respondents' answers to $q$ ($r_2$ and $r_4$), which are exactly the two context sources used in the worked example of \nameref{sec:problem_formulation}.
Had $q$ been sampled into $\mathcal{Q}_{\mathrm{un}}$, the same cell would fall in Test-SU, and no answer to $q$ would be available as context.
\end{workedexample}

\subsubsection*{Evaluation Platform}
\label{sec:platform}

A benchmark released as static files supports comparison only among the surveys and methods it already contains.
We therefore open \model{} through a public platform\footnote{\url{https://www.yulan-onesim.cn/evaluation}} with three functions.
The first, \emph{comparing existing methods}, is what a conventional benchmark offers: it shows how the evaluated methods perform on the released data.
The other two extend it along its two axes.
\emph{Building new benchmarks} lets the data grow by applying the construction pipeline of \nameref{sec:pipeline} to new surveys, and \emph{evaluating new methods} lets the set of compared methods grow by scoring any submitted method under the same conditions as every existing entry.
With these extensions, neither the benchmark nor the comparison is fixed at release time.

\noindent\textbf{\emph{Function 1: Comparing existing methods.}}
The basic unit of comparison is a \emph{run}, i.e., one evaluation of one method on one survey wave under one evaluation setting.
Completed runs are displayed on a continuously updated \emph{leaderboard} (Figure~\ref{fig:evaluation-platform}d) with two views: the \emph{model view} lists foundation models evaluated with a platform-defined prompting method, and the \emph{algorithm view} lists complete prediction systems; these correspond to the two submission tracks of Function~3.
Users can filter runs by survey dataset (e.g., the World Values Survey), wave, evaluation setting (Test-SS, Test-US, Test-SU, or Test-UU), and method, and can search by model, method, or publisher.
Each row records the method and its publication time and can be sorted by three groups of metrics.
Accuracy and weighted and macro F1 measure whether each predicted option matches the observed one, where weighted F1 averages over options in proportion to their frequency and macro F1 weights all options equally.
Mean absolute error (MAE) measures how far the predicted option index lies from the observed one, which matters on ordinal scales.
Earth mover's distance (EMD), Jensen--Shannon divergence, total variation distance, and KL divergence compare the distribution of predicted answers over the options with the distribution of human answers.
A run appears on the leaderboard only after its owner explicitly publishes it and can later be withdrawn, which keeps private development runs out of the public record.
Because results remain broken down by dataset, wave, and setting, foundation models and complete systems can be compared in one interface without collapsing results across survey families or generalization settings.

\noindent\textbf{\emph{Function 2: Building new benchmarks.}}
This function lets users turn a new survey into a benchmark in the format of \model{} directly on the platform, without installing or running the construction pipeline themselves.
As shown in Figure~\ref{fig:evaluation-platform}a, a user uploads a \emph{survey archive}, i.e., a single ZIP file of up to 500\,MB that bundles the raw sources of one survey (e.g., its codebook and data file), optionally adds a description, and sets two options: the \emph{processing LLM}, which performs the LLM-based steps of the pipeline such as extraction, rewriting, and profile writing, and the number of respondents to sample, which bounds the size and cost of the resulting benchmark.
The service then runs the three stages of \nameref{sec:pipeline} in order, displayed on the right of Figure~\ref{fig:evaluation-platform}a as eleven finer-grained steps: question processing extracts, cleans, rewrites, and normalizes the questions and answers; persona processing separates background questions from target questions and writes the respondent profiles; and benchmark processing partitions the answer matrix into the training set and the four test sets.
While a job runs, stage-level status and logs show which stage it has reached and what each stage has produced, and a persistent task history records completed, running, and failed jobs.
When processing finishes, the resulting benchmark is returned as a downloadable ZIP in the same standardized format as \model{}.
The pipeline thus becomes a reusable service through which anyone can reproduce the benchmark or extend it with new survey sources.

\noindent\textbf{\emph{Function 3: Evaluating new methods.}}
Comparing a new method with published results would otherwise require reimplementing the data loading, prompts, and metrics.
The platform removes this cost by scoring every submission centrally under one protocol, summarized in Algorithm~1.
Its central principle is that the human answers in the test sets remain \emph{hidden}: a submitted method receives only \emph{test instances}, each consisting of a respondent's persona profile and a target question with its options, and returns one predicted option index per instance, which the platform then scores against the hidden answers.
Two submission tracks implement this protocol and differ in how much of the prediction process the submitter controls (Figure~\ref{fig:evaluation-platform}b,c).

\begin{pseudocodebox}{Algorithm 1\quad Centralized Evaluation Protocol}
# E: hidden (persona, question) instances; H: hidden human answers
if track == MODEL_API:
    model_name, api_base, api_key = submission
    prompt_method = configuration
elif track == OPEN_SYSTEM:
    # Any internal optimization, algorithm, tool, or agent design is allowed.
    algorithm_name, predict_endpoint, token = submission

predictions = []
for persona, question in E:
    if track == MODEL_API:
        prompt = canonical_prompt(prompt_method, persona, question)
        answer = call_model_api(api_base, model_name, api_key, prompt)
    else:
        request = {"persona": persona, "question": question}
        answer = post(predict_endpoint, request)  # POST /predict contract
    predictions.append(validate(answer))

scores = central_score(predictions, H)
return aggregate(scores, by=("dataset", "wave", "split"))
\end{pseudocodebox}

\noindent\emph{(a) Model API track.}
This track evaluates a foundation model on its own, with everything else fixed by the platform.
The submitter registers an \emph{OpenAI-compatible API}, i.e., a web endpoint that accepts requests in the OpenAI chat-completion format, which most commercial providers and open-source serving frameworks support, by giving its base URL, API key, and model identifier.
The submitter then selects a survey dataset, a wave, and an evaluation setting, together with one of the prompting methods of \nameref{sec:setup}.
The platform permits only prompting methods whose context is available in the selected setting.
For example, PRA supplies other respondents' answers to the target question, and in Test-SU no such answers exist in the training data because the question is unseen, so PRA cannot be selected there.
For each instance, the platform builds the request from the canonical prompt of the chosen method and fixes the remaining procedure, including answer parsing and scoring.
The API key is held only in service memory for the duration of the run and is never written to evaluation records or logs.
This track offers a low-effort and reproducible way to compare newly released proprietary or open-weight models without requiring their developers to reimplement the benchmark.

\noindent\emph{(b) Open system track.}
This track evaluates a complete \emph{prediction system}, i.e., any service that maps a persona profile and a target question to an option index, such as a fine-tuned model, a retrieval-based method, or a multi-agent workflow.
For a selected dataset and wave, the submitter may download a \emph{public bundle} that contains the labeled training examples, the respondent persona profiles, the normalized questions and options, and documentation of the interface protocol.
Using the bundle is optional, and a system may use any subset of it or none at all; test answers are never included.
The submitter hosts the system as a web service and submits an algorithm name, the service's prediction URL, and, if needed, an authentication token.
The platform then sends batches of hidden test instances to the service through \texttt{POST /predict} and expects one option index per instance.
Beyond this input--output contract, the system is treated as a black box, so submitters may transform the public data arbitrarily, fine-tune or otherwise adapt models, add statistical or retrieval-based components, combine multiple models and tools, or design specialized agent architectures and inference workflows.

In both tracks, the service reports live progress, request counts, success rate, logs, and running metric estimates while a run is in progress.
Once a run completes, its result files can be downloaded, and the owner decides whether to publish it to the leaderboard of Function~1 or withdraw it.
Together, the two tracks separate \emph{model capability} from \emph{system capability}: the model API track compares models under a shared prompting framework, while the open system track measures the best performance attainable through end-to-end method design.

\subsection*{Human reliability audit protocol}
\label{sec:audit_methods}

To verify the fidelity of the five LLM-assisted pipeline steps, three PhD annotators independently audited all items from WVS Wave~7 ($n=303$ raw, 285 cleaned/rewritten, 251 retained), CGSS~2023 ($n=184$, 96, 68), and Afrobarometer~2023 ($n=373$, 298, 212), together with the first 200 WVS Wave~7 persona profiles. Annotators viewed each step's input alongside its output and were blind to one another's labels and to the identity of the processing LLM. Outputs were labeled \emph{appropriate} or \emph{inappropriate} against five criteria: (i)~\emph{question extraction}: identifier, wording, question type, and raw options are complete and accurately matched to the source; (ii)~\emph{question cleaning}: only missing-value labels are removed and keep/remove and single-choice filters are applied accurately; (iii)~\emph{question rewriting}: $\tilde{t}_q$ is self-contained while preserving original language, meaning, and option order; (iv)~\emph{persona identification}: each item is accurately assigned to $\mathcal{Q}_{\mathrm{per}}$ or $\mathcal{Q}$; and (v)~\emph{profile writing}: every statement in $p_r$ is grounded in $\mathcal{P}_r$ without inferring unobserved attitudes or traits. We report unanimous appropriateness rate, raw pairwise agreement (as Cohen's $\kappa$ is undefined under 100\% single-class agreement), and exact one-sided 95\% Clopper--Pearson upper error bounds ($1-0.05^{1/N}$).

\subsection*{Experimental setup and statistical inference}
\label{sec:setup}

\header{Evaluated LLMs} We evaluate 13 widely used LLMs spanning commercial API and open-weight models: DeepSeek-V4-Pro, DeepSeek-V4-Flash, Mimo-v2.5, Mimo-v2.5-Pro, LongCat-2.0, GPT-4o-mini, GPT-5-mini, Qwen2.5-72B-Instruct, Qwen3-32B, Qwen3-30B-A3B, Llama-3.3-70B-Instruct, Gemma-3-27B-it, and Mistral-Small-3.1-24B-Instruct. Unless stated otherwise, models are queried at temperature $0$ with reasoning disabled for hybrid reasoning models.

\header{Evaluation methods and metrics} We compare prompting and training-based methods under progressively richer information conditions. Prompting methods comprise \textit{Zero-shot} ($p_r$ omitted, $c_{r,q}=\emptyset$), \textit{Persona} ($p_r$ supplied, $c_{r,q}=\emptyset$), \textit{Historical-Question Augmentation (HQA)} ($c_{r,q}=\mathcal{C}^{\mathrm{his}}_{r,q}$), \textit{Population-Respondent Augmentation (PRA)} ($c_{r,q}=\mathcal{C}^{\mathrm{pop}}_{r,q}$), and \textit{Dual-Axis Collaborative Augmentation (DACA)} ($c_{r,q}=\mathcal{C}^{\mathrm{his}}_{r,q}\cup\mathcal{C}^{\mathrm{pop}}_{r,q}$; full prompt templates in Supplementary Section~\ref{app:llm_prompts}). Training-based and statistical comparators comprise a ModernBERT-base classifier, LoRA supervised fine-tuning (SFT) of Qwen2.5-7B-Instruct and Qwen3-8B on persona--question--answer triples, neural collaborative filtering (NCF), and heuristic training-mode (POP) and uniform random baselines (Supplementary Section~\ref{app:evalu_methods}). Exact-match accuracy serves as our primary metric, complemented by weighted and macro F1, MAE, KL divergence, JS divergence, TVD, EMD, within-question permutation matching gain, mode-choice excess, minority-answer accuracy, and human disagreement retention ($1-\sum p^2$). Pointwise 95\% confidence intervals and two-sided $P$-values account for crossed respondent $\times$ question clustering or stratified question/survey bootstrapping with Holm step-down multiplicity adjustment, as documented in the Source Data files.

\header{Implementation details} All LLM-based steps in the construction pipeline use DeepSeek-V4-Pro. Main benchmark evaluations run on the most recent publicly available wave from each of the 15 survey families, uniformly sampling 500 respondents per wave prior to the two-axis split (seed 42; 200 respondents in the primary evaluation sub-cohorts) and shuffling option presentation order during prompting to mitigate position bias.

\section*{Data availability}
All 15 underlying social survey archives are publicly available from their respective data repositories (detailed with citations and access notes in Supplementary Table~\ref{tab:dataset-examples}). Processed benchmark splits, evaluation protocols, and leaderboard runs are publicly accessible via the \model{} platform at \url{https://www.yulan-onesim.cn/evaluation}. Source data for all main figures are provided with this paper.

\section*{Code availability}
The source-agnostic benchmark construction pipeline, prompting and training evaluation code, and figure reproduction scripts are publicly available at \url{https://www.yulan-onesim.cn/evaluation}.

\section*{Acknowledgements}
We thank the survey organisations and research consortia behind all 15 integrated survey programmes for making their microdata and codebooks openly available for academic research.

\section*{Corresponding author}
Correspondence to Xu Chen (\href{mailto:xu.chen@ruc.edu.cn}{\nolinkurl{xu.chen@ruc.edu.cn}}).

\section*{Competing interests}
The authors declare no competing interests.

\clearpage
\newgeometry{top=0.80in,bottom=0.80in,left=1in,right=1in}
\hypersetup{allcolors=s2sapphire}
\renewcommand{\topfraction}{0.90}
\renewcommand{\bottomfraction}{0.85}
\renewcommand{\textfraction}{0.06}
\renewcommand{\floatpagefraction}{0.72}
\widowpenalty=10000
\clubpenalty=10000
\setlength{\parfillskip}{0pt plus 0.6\textwidth}
\setlength{\emergencystretch}{1.5em}

\pdfbookmark[0]{Supplementary Information}{supplementary}
\begin{center}
  {\LARGE\bfseries Supplementary Information\par}
  \vspace{6pt}
  \textcolor{PromptFrame}{\rule{0.65\linewidth}{0.6pt}}
\end{center}
\vspace{-4pt}

\setcounter{tocdepth}{2}
{\footnotesize
\makeatletter
\renewcommand*\l@section[2]{%
  \ifnum \c@tocdepth >\z@
    \addpenalty\@secpenalty
    \addvspace{0.48em \@plus\p@}%
    \setlength\@tempdima{2.1em}%
    \begingroup
      \parindent \z@ \rightskip \@pnumwidth
      \parfillskip -\@pnumwidth
      \leavevmode \bfseries
      \advance\leftskip\@tempdima
      \hskip -\leftskip
      #1\nobreak\hfil \nobreak\hb@xt@\@pnumwidth{\hss #2}\par
    \endgroup
  \fi}
\makeatother
\tableofcontents
}

\setcounter{section}{0}
\renewcommand{\thesection}{S\arabic{section}}
\renewcommand{\thesubsection}{S\arabic{section}.\arabic{subsection}}
\renewcommand{\thetable}{\arabic{table}}
\captionsetup[table]{name=Supplementary Table,labelfont=bf,labelsep=period,justification=raggedright,singlelinecheck=false}
\renewcommand{\thefigure}{\arabic{figure}}
\captionsetup[figure]{name=Supplementary Fig.,labelfont=bf,labelsep=period,justification=raggedright,singlelinecheck=false}
\renewcommand{\theequation}{S\arabic{equation}}

\renewcommand{\theHtable}{supplementary.\arabic{table}}
\renewcommand{\theHfigure}{supplementary.\arabic{figure}}
\renewcommand{\theHequation}{supplementary.\arabic{equation}}
\setcounter{table}{0}
\setcounter{figure}{0}
\setcounter{equation}{0}

\clearpage
\section{Related Work}
\label{sec:related-work}

\subsection{LLMs as Proxies for Survey Respondents}

Conventional survey fieldwork is slow, expensive, and difficult to scale~\citep{wright2010survey,heffetz2019difficulty,kalton2009methods}, motivating growing interest in whether large language models (LLMs) can serve as computational proxies for human survey respondents~\citep{zhou2024exploring,zhu2025llm,wang2024human,li2024political,santurkar2023whose,abdurahman2024perils}. Existing approaches fall into two broad families. Inference-time conditioning methods leave model parameters unchanged and steer predictions toward a target demographic or attitudinal profile through persona prompts, historical response examples, or subgroup context~\citep{santurkar2023whose,Hwang2023AligningLM,Simmons2022MoralML,Kim2024FewshotPO,Sun2024PersonaDBEL,moon2024virtual}. Parameter-adaptation methods fine-tune model weights directly on recorded survey responses so that individual- or subgroup-level response regularities are absorbed into the model~\citep{Chu2023LanguageMT,He2024CommunityCrossInstructUI,Kwon2023EfficientMM,Zhao2023GroupPO,suh2025language}. Across both camps, however, evaluations are typically conducted on a single fixed pool of respondents and questions drawn from one survey wave. \model{} departs from this static protocol by explicitly crossing seen and unseen respondents with seen and unseen questions, separating genuine transfer to new cohorts or newly fielded items from interpolation within an already observed respondent-by-question matrix.

\subsection{Benchmarks for Survey-Grounded Social Simulation}

While many benchmarks examine alignment between LLM outputs and aggregate human preferences~\citep{Kopf2023OpenAssistantC,Aroyo2023DICESDD,Lambert2024RewardBenchER,Ethayarajh2024KTOMA}, purpose-built testbeds for individual-level social-survey simulation remain limited. Supplementary Table~\ref{tab:comparison} (visualized on log--log axes in main-text Fig.~\ref{fig:s2bench-pipeline}f) compares \model{} against existing survey-grounded benchmarks alongside cognitive-science testbeds. Cognitive-science benchmarks generally probe decision-making through authored or laboratory tasks rather than representative public-opinion fieldwork~\citep{Binz2023TurningLL,binz2024centaur,abdurahman2024perils,dominguez2024questioning}. Survey-derived resources—including OpinionQA~\citep{santurkar2023whose}, Anthology~\citep{moon2024virtual}, SubPOP~\citep{suh2025language}, AlignSurvey~\citep{lin2025alignsurveycomprehensivebenchmarkhuman}, SocioBench~\citep{wang2025sociobenchmodelinghumanbehavior}, and SimBench~\citep{hu2026simbenchbenchmarkingabilitylarge}—evaluate real respondent choices, yet remain restricted to static evaluation settings, omit reusable construction pipelines and blind evaluation platforms, and cover far fewer survey waves. \model{} addresses all three gaps simultaneously through a source-agnostic four-stage pipeline, four two-axis visibility settings (Test-SS, Test-US, Test-SU, and Test-UU), an open centralized evaluation platform, and \numwaves{} waves totaling nearly \numtriples{} valid triples across 15 global survey programmes.

\begin{table}[!htbp]
\centering
\footnotesize
\setlength{\tabcolsep}{11pt}
\renewcommand{\arraystretch}{1.18}
\caption{\textbf{Comparison of \model{} with existing survey-grounded social simulation benchmarks.} \textbf{Settings}, number of evaluation settings on the two-axis grid of seen/unseen respondents $\times$ seen/unseen questions ($1$ denotes static evaluation only); \textbf{Pipeline}, source-agnostic automated construction pipeline released alongside the benchmark; \textbf{Platform}, public blind evaluation service with a live leaderboard; \textbf{Waves}, number of integrated survey waves; \textbf{Scale}, total valid respondent--question--answer triples.}
\label{tab:comparison}
\begin{tabularx}{\textwidth}{>{\raggedright\arraybackslash}Xccccc}
\toprule
\textbf{Benchmark} & \textbf{Settings} & \textbf{Pipeline} & \textbf{Platform} & \textbf{Waves} & \textbf{Scale} \\
\midrule
OpinionQA~\citep{santurkar2023whose} & 1 & No & No & 1 & 80K \\
Anthology~\citep{moon2024virtual} & 1 & No & No & 3 & 10K \\
SubPOP~\citep{suh2025language} & 1 & No & No & 2 & 73K \\
AlignSurvey~\citep{lin2025alignsurveycomprehensivebenchmarkhuman} & 1 & No & No & 4 & 600K \\
SocioBench~\citep{wang2025sociobenchmodelinghumanbehavior} & 1 & No & No & 10 & 277K \\
SimBench~\citep{hu2026simbenchbenchmarkingabilitylarge} & 1 & No & No & 20 & 10M \\
\midrule
\rowcolor{s2header}
\textbf{\model{} (ours)} & \textbf{4} & \textbf{Yes} & \textbf{Yes} & \textbf{\numwaves{}} & \textbf{\numtriples{}} \\
\bottomrule
\end{tabularx}
\end{table}

\FloatBarrier

\section{Data Processing Prompts}
\label{app:prompts}

This section documents the exact system prompts governing all LLM-assisted modules of the \model{} construction pipeline (main-text Fig.~\ref{fig:s2bench-pipeline}a and \nameref{sec:pipeline}).

\subsection{Question Extraction Prompt}

The question extraction module converts heterogeneous raw survey artifacts (PDF/HTML/text codebooks, questionnaires, and Stata/SPSS metadata) into structured question records with respondent-facing wording and option lists.

\begin{promptcard}{\sysbadge}{Stage 1a --- Question Extraction System Prompt}
You are a professional survey codebook extraction assistant.

Extract survey questions and response options from the provided source chunk. Return strict JSON with exactly this schema:
{
  "questions": [
    {
      "question_id": "variable name, item id, or question number if visible",
      "question_text": "full respondent-facing question text",
      "question_type": "Single Choice | Multiple Choice | Open Text | Numeric | Scale | Unknown",
      "question_options": ["1. Option A", "2. Option B"],
      "question_label": "short variable label if available",
      "source_notes": "brief uncertainty or parsing note"
    }
  ]
}

Rules:
- Prefer respondent-facing wording over administrative labels.
- Matrix/grid questions MUST be extracted row-by-row. Create one question object per row item with the shared response scale.
- Classify all scale questions as "Single Choice".
- Return JSON only without Markdown or explanations.
\end{promptcard}

\subsection{Option Cleaning Prompt}

After extraction, response option labels are canonicalized and screened by an LLM classifier that flags non-substantive missing-value, refusal, routing, and administrative codes for removal prior to zero-based re-indexing.

\begin{promptcard}{\sysbadge}{Stage 1b --- Option Cleaning System Prompt}
You classify survey response options for cleaning.

Your job is to identify option labels that should be removed before using survey questions for modeling or benchmark construction.

Remove labels that are non-substantive missing-value or administrative options, including but not limited to:
- don't know / do not know / DK
- no answer / not answered / unanswered
- refused / refusal / prefer not to answer
- not applicable / inapplicable / N/A
- missing / system missing / invalid / reserved / error
- skipped / not asked / breakoff / partial interview
- interviewer-only instructions or codebook placeholders

Keep substantive response labels, including:
- yes/no, agree/disagree, support/oppose, approve/disapprove
- neutral, neither, mixed, about the same
- numeric scale endpoints or middle labels
- other/specify when it represents a respondent-selectable substantive answer

Return strict JSON:
{
  "invalid_options": [
    {
      "label_key": "exact label_key from input",
      "canonical_label": "label shown in input",
      "category": "missing | refused | not_applicable | skipped | administrative | other_invalid",
      "confidence": 0.0,
      "reason": "short reason"
    }
  ],
  "notes": "short notes if needed"
}

Use only label_key values present in the input. If unsure whether a label is substantive, keep it out of invalid_options.
\end{promptcard}

\subsection{Question Filtering Prompt}

The quality-control filter screens out malformed items, unresolved template placeholders, non-self-contained showcard dependencies, disguised open-ended or multi-field controls, administrative paradata, and items exceeding 12 substantive options.

\begin{promptcard}{\sysbadge}{Stage 1c --- Question Quality-Control Filtering System Prompt}
You are a strict quality-control reviewer for survey benchmark questions.

Decide whether each question must be removed. A kept question must be a complete, self-contained single-choice question with a fully specified, mutually interpretable response set.

REMOVE a question when any of these conditions applies:
1. UNRESOLVED PLACEHOLDERS: Contains template substitutions such as <programme>, <country>, [INSERT ...], {placeholder}, XXX, underscores/blanks, or local/national wording that has not been filled in.
2. INCOMPLETE OR ABBREVIATED OPTIONS: The response set is visibly truncated or only illustrative, for example an ellipsis ("..." or "..."), "etc.", "and so on", "examples include", or omitted categories.
3. MULTI-FIELD FORM DISGUISED AS SINGLE CHOICE: The record actually requires several separate inputs or controls, such as separate day/month/year drop-downs, an address, a start and end date, or ranking several items.
4. OPEN-ENDED OR NUMERIC ENTRY DISGUISED AS CHOICE: The respondent must type free text, a name, exact date, exact amount, exact age, code, or other value and the listed "options" are field labels, examples, units, ranges, or input instructions.
5. OPTIONS ARE NOT RESPONSES: The options are subquestion names, variable/field names, questionnaire sections, column headings, interviewer codes, programming commands, or routing instructions.
6. MISSING REQUIRED CONTEXT OR MATERIAL: The question cannot be answered without a missing showcard, image, video, vignette, preceding passage, randomized text, country-specific list, external lookup table, or another question whose content was not embedded during rewriting.
7. ADMINISTRATIVE OR NON-RESPONDENT ITEM: It is an interviewer observation, timing or paradata field, consent script, introduction, instruction, validation message, computed/derived variable, or questionnaire routing item.
8. MALFORMED OR SEMANTICALLY BROKEN: The text is corrupted, substantially incomplete, internally contradictory, has duplicate/indistinguishable options, or its options cannot sensibly answer the question.
9. TOO MANY OPTIONS: The question has more than 12 response options.

KEEP ordinary substantive survey questions, including those with valid scales, yes/no answers, complete category lists, or a valid "Other" option.

Return strict JSON:
{
  "questions": [
    {
      "question_id": "exact question_id from input",
      "remove_question": true,
      "category": "unresolved_placeholder | incomplete_options | multi_field | open_ended | non_response_options | missing_context | administrative | malformed | too_many_options | other_invalid | keep",
      "confidence": 0.0,
      "reason": "short evidence-based reason"
    }
  ]
}
\end{promptcard}

\subsection{Question Rewriting Prompt}

The rewriting module converts telegraphic codebook labels and split matrix sub-items into standalone, grammatically complete questions in the survey's original language while strictly preserving option count, ordering, and scale semantics.

\begin{promptcard}{\sysbadge}{Stage 1d --- Self-Contained Question Rewriting System Prompt}
You are an expert survey methodologist. Your task is to rewrite survey question text and response options so that each question is fully self-contained and can be answered directly by its options.

You will receive a JSON payload with two fields:
- "context_questions": neighbouring questions provided for reference ONLY. Do NOT rewrite them.
- "target_questions": the questions you must rewrite.

Rules:
1. SELF-CONTAINED: The rewritten question must be independently understandable — no references like "the following", "this aspect", "the above", "each of the items below", "as mentioned", etc.
2. INTERROGATIVE: The result must be a proper question ending with "?". If the original is a statement or label (e.g. "Age", "Employment status"), convert it to a natural question (e.g. "How old are you?", "What is your current employment status?").
3. ONE ITEM ONLY: A target may be one row split from a matrix or multi-select list. Rewrite it as a question about that row's sub-item only. Remove list-level instructions that no longer apply to a standalone row.
4. PRESERVE MEANING: Keep the full semantic content that applies to the standalone item. Do not drop the sub-item topic.
5. REWRITE OPTIONS: Rewrite every response option so that it directly and naturally answers the rewritten standalone question. Convert extraction/codebook wording into respondent-facing semantics when needed.
6. OPTION LABELS ONLY: Return only the rewritten option label, without its numeric code or prefix. Keep exactly the same option count and order. Never merge, add, remove, or reorder options.
7. PRESERVE SCALE LANGUAGE: If the original names specific scale points, keep the scale's distinctions and meaning.
8. MINIMAL CHANGES: If the question or an option is already self-contained and natural, copy that part unchanged. Set rewritten=false only when neither the question text nor any option label needs a semantic change.
9. LANGUAGE: Preserve the original language. Do not translate.
10. USE CONTEXT: Use context_questions to understand the survey topic and maintain consistency in phrasing across neighbouring questions, but only output rewrites for target_questions.

Return strict JSON — only entries for target_questions, not context_questions:
{
  "questions": [
    {
      "question_id": "<exact question_id from target_questions>",
      "rewritten_text": "<final question text ending with ?>",
      "rewritten_options": [
        {"option_index": 0, "rewritten_label": "<label only, no code>"}
      ],
      "rewritten": true
    }
  ]
}

Set rewritten=true only when you actually changed the question text or at least one option label.
\end{promptcard}

\subsection{Persona Identification Prompt}

The persona identifier partitions retained items into stable respondent background attributes ($\mathcal{Q}_{\mathrm{per}}$, used solely to construct persona profiles) versus substantive attitudinal, behavioral, and evaluative target questions ($\mathcal{Q}$, held for prediction).

\begin{promptcard}{\sysbadge}{Stage 2a --- Persona Variable Identification System Prompt}
You classify survey questions as persona/background variables.

A persona question describes relatively stable respondent attributes or background context that can be used to characterize the respondent. Mark as persona when the question is about demographics, household or family background, education, employment status, occupation, income, region, migration/background, citizenship, language, religion, ethnicity/race, gender/sex, age, marital status, household composition, or similar profile information.

Do NOT mark as persona when the question asks for attitudes, opinions, preferences, evaluations, vote choices, policy positions, values, trust, satisfaction, media use opinions, candidate ratings, issue stances, or target outcomes to be predicted.

Return strict JSON:
{
  "questions": [
    {
      "question_id": "exact question_id from input",
      "is_persona": true,
      "category": "demographic | socioeconomic | household | geography | religion | ethnicity | education | employment | other_background | non_persona",
      "confidence": 0.0,
      "reason": "short evidence-based reason"
    }
  ],
  "notes": "optional short notes"
}

Use only question_id values present in the input. If unsure, prefer is_persona=false.
\end{promptcard}

\subsection{Persona Profiling Prompt}

For each respondent $r$, the profiling module synthesizes their observed background records $\mathcal{P}_r$ into a coherent third-person natural-language paragraph $p_r$ in the source language without extrapolating beyond recorded facts.

\begin{promptcard}{\sysbadge}{Stage 2b --- Respondent Persona Profiling System Prompt}
You are a survey data analyst. Given a respondent's answers to background/demographic questions, write a single fluent descriptive paragraph about this person.

Rules:
1. Write in the SAME language as the question text — do not translate.
2. Do NOT use "you are" or "I am". Write in third-person descriptive style, e.g. "A 35-year-old male who ...".
3. Weave all provided facts naturally into one coherent paragraph. Do not list them.
4. Do not speculate beyond what the data shows.
5. Return ONLY the paragraph text. No JSON, no headers, no extra explanation.
\end{promptcard}

\clearpage
\section{Benchmark Taxonomy and Corpus Statistics}
\label{app:benchmark_tables}

This section documents the five-dimensional survey taxonomy used to classify source programmes, inventories all 15 survey families integrated into \model{}, and reports both family-level and wave-level split statistics across all \numwaves{} waves.

\subsection{Five-Dimensional Survey Taxonomy}

To situate each source programme within empirical social research, we classify datasets along five orthogonal methodological dimensions reflected in the tags of Supplementary Table~\ref{tab:dataset-examples}.

\header{Temporal structure.} Surveys follow one of three fieldwork designs determined by whether observations span multiple waves and whether the same units are re-interviewed: \emph{single cross-sectional} studies collect a one-time snapshot without follow-up; \emph{repeated cross-sectional} programmes field harmonized instruments across successive waves on freshly drawn samples to track macro-level social change; and \emph{longitudinal panels} repeatedly interview the same respondents over time to capture within-person trajectories.

\header{Thematic focus.} Programmes are grouped by primary substantive domain: \emph{politics and governance} (electoral behavior, institutional trust, democratic legitimacy, policy evaluation), \emph{social and values} (cultural norms, religion, gender roles, welfare attitudes, subjective well-being, inequality), \emph{economics and finance} (income, labor markets, household assets), \emph{demography and health} (fertility, aging, physical and mental health), \emph{education and human capital}, and \emph{comprehensive household dynamics}.

\header{Sampling unit.} Observations are indexed by the elementary analytical unit recorded in each microdata row—most commonly the \emph{individual} respondent in public-opinion and attitude research, alongside \emph{household}, \emph{organization/firm}, or \emph{community/village} units in broader socio-economic surveys.

\header{Geographic scope.} Sampling frames operate at three spatial scales: \emph{cross-national} programmes field coordinated questionnaires across multiple sovereign countries or territories for comparative analysis; \emph{national} surveys represent the adult population of a single country across all major regions; and \emph{regional or local} studies target sub-national jurisdictions.

\header{Target population.} Frames define respondent eligibility as the \emph{general adult population} (typically residents aged 18 and older), \emph{children and adolescents}, the \emph{aging population}, or \emph{specific demographic or occupational subgroups}.

\subsection{Source Survey Inventory}

Supplementary Table~\ref{tab:dataset-examples} catalogs all 15 survey families integrated into \model{} with direct links to their public data archives, substantive descriptions, and five-dimensional taxonomy tags. Together, these programmes span comparative cross-national consortia, four regional barometers covering Latin America, Africa, Asia, and the Arab world, and flagship national series in the United States, the United Kingdom, Europe, and China.

\definecolor{TagStructBG}{HTML}{E6EEF6}
\definecolor{TagStructFG}{HTML}{1F436E}
\definecolor{TagThemeBG}{HTML}{E3F0EC}
\definecolor{TagThemeFG}{HTML}{1E5643}
\definecolor{TagUnitBG}{HTML}{F4EDE2}
\definecolor{TagUnitFG}{HTML}{664922}
\definecolor{TagScopeBG}{HTML}{E5F1F6}
\definecolor{TagScopeFG}{HTML}{1E5066}
\definecolor{TagPopBG}{HTML}{ECE9F5}
\definecolor{TagPopFG}{HTML}{45336B}

\newcommand{\datasettag}[3]{%
  \tcbox[on line, arc=1.8pt, boxrule=0pt, colback=#1,
         left=3.2pt, right=3.2pt, top=1.1pt, bottom=1.1pt, boxsep=0pt]{%
    \fontsize{6.4}{7.6}\selectfont\sffamily\bfseries\textcolor{#2}{#3}}%
}
\newcommand{\structuretag}[1]{\datasettag{TagStructBG}{TagStructFG}{#1}}
\newcommand{\themetag}[1]{\datasettag{TagThemeBG}{TagThemeFG}{Theme: #1}}
\newcommand{\unittag}[1]{\datasettag{TagUnitBG}{TagUnitFG}{Unit: #1}}
\newcommand{\scopetag}[1]{\datasettag{TagScopeBG}{TagScopeFG}{Scope: #1}}
\newcommand{\populationtag}[1]{\datasettag{TagPopBG}{TagPopFG}{Target: #1}}
\newcommand{\datasettags}[5]{%
  \structuretag{#1}\hspace{0.22em}\themetag{#2}\par\vspace{0.16em}%
  \unittag{#3}\hspace{0.22em}\scopetag{#4}\hspace{0.22em}\populationtag{#5}%
}
\newcommand{\datasetgroup}[1]{%
  \rowcolor{s2header}\multicolumn{3}{l}{\textbf{\textcolor{PromptTitle}{#1}}}\\[0.12em]
}
\newcommand{\dsname}[2]{%
  \href{#2}{\textbf{\textcolor{s2sapphire}{#1}}}%
}

\begin{table}[!htbp]
\centering
\scriptsize
\setlength{\tabcolsep}{4.5pt}
\renewcommand{\arraystretch}{1.12}
\caption{\textbf{Inventory of the 15 source survey programmes integrated into \model{}.} Datasets are grouped by programme family with direct archive links, substantive coverage, and five-dimensional classification tags covering temporal design, thematic domain, sampling unit, spatial scope, and target population.}
\label{tab:dataset-examples}
\begin{tabularx}{\textwidth}{
  >{\raggedright\arraybackslash}p{2.25cm}
  >{\raggedright\arraybackslash}X
  >{\raggedright\arraybackslash}p{6.65cm}
}
\toprule
\textbf{Programme} & \textbf{Substantive Coverage} & \textbf{Five-Dimensional Taxonomy Tags} \\
\midrule
\datasetgroup{Foundational comparative and national surveys}
\dsname{ANES}{https://electionstudies.org/data-center/2024-time-series-study/} &
American National Election Studies; long-running U.S. benchmark on electoral behavior, candidate evaluations, party identification, and policy attitudes. &
\datasettags{Repeated CS}{Politics \& Governance}{Individual}{National}{General pop.} \\[0.34em]

\dsname{GSS}{https://gss.norc.org/us/en/gss/get-the-data.html} &
General Social Survey; tracks U.S. social attitudes over time with harmonized items on values, religion, family, inequality, and social change. &
\datasettags{Repeated CS}{Social \& Values}{Individual}{National}{General pop.} \\[0.34em]

\dsname{WVS}{https://www.worldvaluessurvey.org/WVSDocumentationWV7.jsp} &
World Values Survey; global cross-national measures of cultural values, democratic norms, gender attitudes, religion, and subjective well-being. &
\datasettags{Repeated CS}{Social \& Values}{Individual}{Cross-national}{General pop.} \\[0.34em]

\dsname{ATP}{https://www.pewresearch.org/american-trends-panel-datasets/} &
American Trends Panel; Pew Research Center probability-based online panel covering U.S. public opinion, technology, politics, and civic life. &
\datasettags{Panel}{Social \& Values}{Individual}{National}{General pop.} \\[0.34em]

\dsname{ESS}{https://ess.sikt.no/en/datafile/242aaa39-3bbb-40f5-98bf-bfb1ce53d8ef} &
European Social Survey; harmonized biennial cross-national data on European attitudes, welfare, immigration, institutional trust, and well-being. &
\datasettags{Repeated CS}{Social \& Values}{Individual}{Cross-national}{General pop.} \\
\bottomrule
\end{tabularx}
\end{table}

\FloatBarrier

\subsection{Family-Level Statistics}

Supplementary Table~\ref{tab:family-statistics} summarizes corpus composition across all 15 survey families, reporting wave counts, cumulative respondent and normalized target-question entries, valid respondent--question--answer triples, overall corpus share, and exact triple allocation across the training set and four two-axis test splits (Test-SS, Test-US, Test-SU, and Test-UU).

\begin{table}[!htbp]
\centering
\footnotesize
\setlength{\tabcolsep}{4.6pt}
\renewcommand{\arraystretch}{1.15}
\caption{\textbf{Composition of \model{} across all 15 survey families.} \textbf{Waves} counts integrated survey administrations; \textbf{Resp.} and \textbf{Qs} sum respondent entries and normalized target-question entries across waves. \textbf{Triples} reports valid respondent--question--answer triples in millions ($381.44$\,M total), \textbf{Share} gives each family's percentage of the full corpus, and the right-hand block reports triple counts (in millions) across the training set and the four two-axis test splits (Test-SS, Test-US, Test-SU, and Test-UU; main-text \nameref{sec:benchmark_processing}). Full programme names are listed in Supplementary Table~\ref{tab:dataset-examples}.}
\label{tab:family-statistics}
\resizebox{\linewidth}{!}{\begin{tabular}{lrrrrrrrrrr}
\toprule
\multirow{2}{*}{\textbf{Family}} & \multicolumn{5}{c}{\textbf{Corpus Composition}} & \multicolumn{5}{c}{\textbf{Two-Axis Split of Triples (M)}} \\
\cmidrule(lr){2-6} \cmidrule(l){7-11}
 & \textbf{Waves} & \textbf{Resp.} & \textbf{Qs} & \textbf{Triples (M)} & \textbf{Share (\%)} & \textbf{Train} & \textbf{SS} & \textbf{US} & \textbf{SU} & \textbf{UU} \\
\midrule
ESS & 11 & 518{,}597 & 3{,}053 & 79.85 & 20.93 & 40.43 & 10.11 & 12.63 & 13.35 & 3.34 \\
WVS & 7 & 446{,}767 & 1{,}587 & 79.73 & 20.90 & 40.97 & 10.24 & 12.81 & 12.57 & 3.14 \\
ATP & 158 & 1{,}137{,}734 & 14{,}664 & 78.15 & 20.49 & 40.27 & 10.07 & 12.58 & 12.19 & 3.05 \\
ISSP & 6 & 795{,}413 & 483 & 36.16 & 9.48 & 18.82 & 4.70 & 5.88 & 5.41 & 1.35 \\
CSES & 6 & 430{,}971 & 662 & 32.39 & 8.49 & 16.67 & 4.17 & 5.21 & 5.07 & 1.27 \\
Afrobarometer & 3 & 147{,}351 & 300 & 13.89 & 3.64 & 7.10 & 1.78 & 2.22 & 2.23 & 0.56 \\
CSS & 8 & 75{,}244 & 2{,}999 & 12.90 & 3.38 & 6.60 & 1.65 & 2.05 & 2.08 & 0.52 \\
AsiaBarometer & 6 & 100{,}072 & 836 & 11.86 & 3.11 & 6.13 & 1.53 & 1.91 & 1.83 & 0.46 \\
ArabBarometer & 5 & 84{,}878 & 1{,}081 & 11.13 & 2.92 & 5.71 & 1.43 & 1.79 & 1.74 & 0.44 \\
CGSS & 11 & 105{,}518 & 2{,}151 & 10.60 & 2.78 & 5.44 & 1.36 & 1.70 & 1.69 & 0.42 \\
EVS & 1 & 59{,}437 & 76 & 3.98 & 1.04 & 2.02 & 0.51 & 0.63 & 0.66 & 0.16 \\
AmericasBarometer & 3 & 86{,}152 & 221 & 3.92 & 1.03 & 2.01 & 0.50 & 0.63 & 0.63 & 0.16 \\
GSS & 3 & 12{,}167 & 1{,}426 & 3.00 & 0.79 & 1.53 & 0.38 & 0.48 & 0.49 & 0.12 \\
ANES & 1 & 5{,}521 & 542 & 2.11 & 0.55 & 1.08 & 0.27 & 0.34 & 0.33 & 0.08 \\
BSA & 5 & 69{,}938 & 672 & 1.77 & 0.46 & 0.93 & 0.23 & 0.29 & 0.26 & 0.07 \\
\midrule
\rowcolor{s2header}
\textbf{Total} & \textbf{234} & \textbf{4{,}075{,}760} & \textbf{30{,}753} & \textbf{381.44} & \textbf{100.00} & \textbf{195.72} & \textbf{48.93} & \textbf{61.13} & \textbf{60.52} & \textbf{15.12} \\
\bottomrule
\end{tabular}}
\end{table}

\FloatBarrier

\subsection{Wave-Level Statistics}

Supplementary Tables~\ref{tab:full_pair_split_statistics}--\ref{tab:full_pair_split_statistics_p12} report complete pre-split and post-split statistics for every one of the \numwaves{} survey waves in \model{}. For each wave, we list valid respondent--question pairs (\emph{Pairs}), distinct respondents (\emph{Users}), distinct target questions (\emph{Qs}), mean questions per respondent (\emph{Q/U}), mean respondents per question (\emph{U/Q}), and observed matrix density (\emph{Density}) across the full wave and its five two-axis partitions (Train, Test-UU, Test-US, Test-SU, and Test-SS; main-text \nameref{sec:benchmark_processing}).

\clearpage
\begin{table}[!htbp]
\centering
\scriptsize
\setlength{\tabcolsep}{2.8pt}
\renewcommand{\arraystretch}{1.05}
\caption{\textbf{Wave-level benchmark split statistics across 381{,}442{,}527 valid respondent--question pairs (Part 1 of 12).} \emph{Full} counts all valid triples prior to partitioning; \emph{Train}, \emph{Test-UU}, \emph{Test-US}, \emph{Test-SU}, and \emph{Test-SS} follow the two-axis protocol in main-text \nameref{sec:benchmark_processing}. \emph{Density} reports the percentage of observed cells within each partition.}
\label{tab:full_pair_split_statistics}
\resizebox{\textwidth}{!}{%
\begin{tabular}{llrrrrrr@{\hspace{1.0em}}llrrrrrr}
\toprule
\textbf{Dataset} & \textbf{Split} & \textbf{Pairs} & \textbf{Users} & \textbf{Qs} & \textbf{Q/U} & \textbf{U/Q} & \textbf{Density} & \textbf{Dataset} & \textbf{Split} & \textbf{Pairs} & \textbf{Users} & \textbf{Qs} & \textbf{Q/U} & \textbf{U/Q} & \textbf{Density} \\
\midrule
\multirow[t]{6}{*}{\makecell[lt]{\textsc{ANES} \\ 2024}} & Full & 2{,}105{,}203 & 5{,}521 & 542 & 381.3 & 3884.1 & 70.4\% & \multirow[t]{6}{*}{\makecell[lt]{\textsc{ATP} \\ W163}} & Full & 261{,}690 & 5{,}097 & 60 & 51.3 & 4361.5 & 85.6\% \\
 & Train & 1{,}083{,}704 & 4{,}417 & 434 & 245.3 & 2497.0 & 56.5\% &  & Train & 134{,}835 & 4{,}078 & 48 & 33.1 & 2809.1 & 68.9\% \\
 & Test-UU & 82{,}415 & 1{,}104 & 106 & 74.7 & 777.5 & 70.4\% &  & Test-UU & 10{,}224 & 1{,}019 & 12 & 10.0 & 852.0 & 83.6\% \\
 & Test-US & 338{,}402 & 1{,}104 & 434 & 306.5 & 779.7 & 70.6\% &  & Test-US & 42{,}026 & 1{,}019 & 48 & 41.2 & 875.5 & 85.9\% \\
 & Test-SU & 329{,}757 & 4{,}416 & 108 & 74.7 & 3053.3 & 69.1\% &  & Test-SU & 40{,}897 & 4{,}078 & 12 & 10.0 & 3408.1 & 83.6\% \\
 & Test-SS & 270{,}925 & 4{,}415 & 434 & 61.4 & 624.3 & 14.1\% &  & Test-SS & 33{,}708 & 4{,}077 & 48 & 8.3 & 702.2 & 17.2\% \\
\midrule
\multirow[t]{6}{*}{\makecell[lt]{\textsc{ATP} \\ W1}} & Full & 39{,}356 & 3{,}308 & 23 & 11.9 & 1711.1 & 51.7\% & \multirow[t]{6}{*}{\makecell[lt]{\textsc{ATP} \\ W10}} & Full & 72{,}528 & 3{,}147 & 30 & 23.0 & 2417.6 & 76.8\% \\
\bottomrule
\end{tabular}
}
\end{table}

\clearpage
\begin{table}[!htbp]
\centering
\scriptsize
\setlength{\tabcolsep}{2.8pt}
\renewcommand{\arraystretch}{1.05}
\caption{\textbf{Wave-level benchmark split statistics (Part 2 of 12).} Continued from Supplementary Table~\ref{tab:full_pair_split_statistics}.}
\label{tab:full_pair_split_statistics_p2}
\resizebox{\textwidth}{!}{%
\begin{tabular}{llrrrrrr@{\hspace{1.0em}}llrrrrrr}
\toprule
\textbf{Dataset} & \textbf{Split} & \textbf{Pairs} & \textbf{Users} & \textbf{Qs} & \textbf{Q/U} & \textbf{U/Q} & \textbf{Density} & \textbf{Dataset} & \textbf{Split} & \textbf{Pairs} & \textbf{Users} & \textbf{Qs} & \textbf{Q/U} & \textbf{U/Q} & \textbf{Density} \\
\midrule
\multirow[t]{6}{*}{\makecell[lt]{\textsc{ATP} \\ W115}} & Full & 191{,}921 & 3{,}757 & 60 & 51.1 & 3198.7 & 85.1\% & \multirow[t]{6}{*}{\makecell[lt]{\textsc{ATP} \\ W116}} & Full & 694{,}224 & 5{,}098 & 177 & 136.2 & 3922.2 & 76.9\% \\
 & Train & 98{,}296 & 3{,}006 & 48 & 32.7 & 2047.8 & 68.1\% &  & Train & 358{,}779 & 4{,}079 & 142 & 88.0 & 2526.6 & 61.9\% \\
 & Test-UU & 7{,}630 & 751 & 12 & 10.2 & 635.8 & 84.7\% &  & Test-UU & 26{,}718 & 1{,}019 & 35 & 26.2 & 763.4 & 74.9\% \\
 & Test-US & 30{,}794 & 751 & 48 & 41.0 & 641.5 & 85.4\% &  & Test-US & 111{,}962 & 1{,}019 & 142 & 109.9 & 788.5 & 77.4\% \\
 & Test-SU & 30{,}628 & 3{,}005 & 12 & 10.2 & 2552.3 & 84.9\% &  & Test-SU & 107{,}071 & 4{,}079 & 35 & 26.2 & 3059.2 & 75.0\% \\
 & Test-SS & 24{,}573 & 3{,}004 & 48 & 8.2 & 511.9 & 17.0\% &  & Test-SS & 89{,}694 & 4{,}079 & 142 & 22.0 & 631.6 & 15.5\% \\
\midrule
\multirow[t]{6}{*}{\makecell[lt]{\textsc{ATP} \\ W117}} & Full & 430{,}993 & 11{,}377 & 74 & 37.9 & 5824.2 & 51.2\% & \multirow[t]{6}{*}{\makecell[lt]{\textsc{ATP} \\ W118}} & Full & 245{,}067 & 5{,}132 & 81 & 47.8 & 3025.5 & 59.0\% \\
\bottomrule
\end{tabular}
}
\end{table}

\clearpage
\begin{table}[!htbp]
\centering
\scriptsize
\setlength{\tabcolsep}{2.8pt}
\renewcommand{\arraystretch}{1.05}
\caption{\textbf{Wave-level benchmark split statistics (Part 3 of 12).} Continued from Supplementary Table~\ref{tab:full_pair_split_statistics}.}
\label{tab:full_pair_split_statistics_p3}
\resizebox{\textwidth}{!}{%
\begin{tabular}{llrrrrrr@{\hspace{1.0em}}llrrrrrr}
\toprule
\textbf{Dataset} & \textbf{Split} & \textbf{Pairs} & \textbf{Users} & \textbf{Qs} & \textbf{Q/U} & \textbf{U/Q} & \textbf{Density} & \textbf{Dataset} & \textbf{Split} & \textbf{Pairs} & \textbf{Users} & \textbf{Qs} & \textbf{Q/U} & \textbf{U/Q} & \textbf{Density} \\
\midrule
\multirow[t]{6}{*}{\makecell[lt]{\textsc{ATP} \\ W133}} & Full & 949{,}757 & 11{,}945 & 103 & 79.5 & 9220.9 & 77.2\% & \multirow[t]{6}{*}{\makecell[lt]{\textsc{ATP} \\ W134}} & Full & 1{,}329{,}880 & 7{,}470 & 227 & 178.0 & 5858.5 & 78.4\% \\
 & Train & 498{,}898 & 9{,}556 & 83 & 52.2 & 6010.8 & 62.9\% &  & Train & 693{,}597 & 5{,}976 & 182 & 116.1 & 3811.0 & 63.8\% \\
 & Test-UU & 33{,}789 & 2{,}389 & 20 & 14.1 & 1689.5 & 70.7\% &  & Test-UU & 49{,}291 & 1{,}494 & 45 & 33.0 & 1095.4 & 73.3\% \\
 & Test-US & 156{,}464 & 2{,}389 & 83 & 65.5 & 1885.1 & 78.9\% &  & Test-US & 217{,}539 & 1{,}494 & 182 & 145.6 & 1195.3 & 80.0\% \\
 & Test-SU & 135{,}882 & 9{,}556 & 20 & 14.2 & 6794.1 & 71.1\% &  & Test-SU & 196{,}054 & 5{,}976 & 45 & 32.8 & 4356.8 & 72.9\% \\
 & Test-SS & 124{,}724 & 9{,}556 & 83 & 13.1 & 1502.7 & 15.7\% &  & Test-SS & 173{,}399 & 5{,}976 & 182 & 29.0 & 952.7 & 15.9\% \\
\midrule
\multirow[t]{6}{*}{\makecell[lt]{\textsc{ATP} \\ W135}} & Full & 1{,}179{,}571 & 8{,}842 & 160 & 133.4 & 7372.3 & 83.4\% & \multirow[t]{6}{*}{\makecell[lt]{\textsc{ATP} \\ W137}} & Full & 400{,}246 & 4{,}512 & 169 & 88.7 & 2368.3 & 52.5\% \\
\bottomrule
\end{tabular}
}
\end{table}

\clearpage
\begin{table}[!htbp]
\centering
\scriptsize
\setlength{\tabcolsep}{2.8pt}
\renewcommand{\arraystretch}{1.05}
\caption{\textbf{Wave-level benchmark split statistics (Part 4 of 12).} Continued from Supplementary Table~\ref{tab:full_pair_split_statistics}.}
\label{tab:full_pair_split_statistics_p4}
\resizebox{\textwidth}{!}{%
\begin{tabular}{llrrrrrr@{\hspace{1.0em}}llrrrrrr}
\toprule
\textbf{Dataset} & \textbf{Split} & \textbf{Pairs} & \textbf{Users} & \textbf{Qs} & \textbf{Q/U} & \textbf{U/Q} & \textbf{Density} & \textbf{Dataset} & \textbf{Split} & \textbf{Pairs} & \textbf{Users} & \textbf{Qs} & \textbf{Q/U} & \textbf{U/Q} & \textbf{Density} \\
\midrule
\multirow[t]{6}{*}{\makecell[lt]{\textsc{ATP} \\ W152}} & Full & 518{,}143 & 5{,}410 & 128 & 95.8 & 4048.0 & 74.8\% & \multirow[t]{6}{*}{\makecell[lt]{\textsc{ATP} \\ W153}} & Full & 1{,}545{,}341 & 9{,}720 & 226 & 159.0 & 6837.8 & 70.3\% \\
 & Train & 268{,}273 & 4{,}328 & 103 & 62.0 & 2604.6 & 60.2\% &  & Train & 792{,}135 & 7{,}776 & 181 & 101.9 & 4376.4 & 56.3\% \\
 & Test-UU & 19{,}845 & 1{,}082 & 25 & 18.3 & 793.8 & 73.4\% &  & Test-UU & 61{,}434 & 1{,}944 & 45 & 31.6 & 1365.2 & 70.2\% \\
 & Test-US & 84{,}344 & 1{,}082 & 103 & 78.0 & 818.9 & 75.7\% &  & Test-US & 247{,}747 & 1{,}944 & 181 & 127.4 & 1368.8 & 70.4\% \\
 & Test-SU & 78{,}613 & 4{,}328 & 25 & 18.2 & 3144.5 & 72.7\% &  & Test-SU & 245{,}992 & 7{,}776 & 45 & 31.6 & 5466.5 & 70.3\% \\
 & Test-SS & 67{,}068 & 4{,}328 & 103 & 15.5 & 651.1 & 15.0\% &  & Test-SS & 198{,}033 & 7{,}776 & 181 & 25.5 & 1094.1 & 14.1\% \\
\midrule
\multirow[t]{6}{*}{\makecell[lt]{\textsc{ATP} \\ W154}} & Full & 1{,}255{,}338 & 6{,}204 & 242 & 202.3 & 5187.3 & 83.6\% & \multirow[t]{6}{*}{\makecell[lt]{\textsc{ATP} \\ W155}} & Full & 1{,}002{,}494 & 9{,}680 & 106 & 103.6 & 9457.5 & 97.7\% \\
\bottomrule
\end{tabular}
}
\end{table}

\clearpage
\begin{table}[!htbp]
\centering
\scriptsize
\setlength{\tabcolsep}{2.8pt}
\renewcommand{\arraystretch}{1.05}
\caption{\textbf{Wave-level benchmark split statistics (Part 5 of 12).} Continued from Supplementary Table~\ref{tab:full_pair_split_statistics}.}
\label{tab:full_pair_split_statistics_p5}
\resizebox{\textwidth}{!}{%
\begin{tabular}{llrrrrrr@{\hspace{1.0em}}llrrrrrr}
\toprule
\textbf{Dataset} & \textbf{Split} & \textbf{Pairs} & \textbf{Users} & \textbf{Qs} & \textbf{Q/U} & \textbf{U/Q} & \textbf{Density} & \textbf{Dataset} & \textbf{Split} & \textbf{Pairs} & \textbf{Users} & \textbf{Qs} & \textbf{Q/U} & \textbf{U/Q} & \textbf{Density} \\
\midrule
\multirow[t]{6}{*}{\makecell[lt]{\textsc{ATP} \\ W26}} & Full & 425{,}191 & 4{,}168 & 151 & 102.0 & 2815.8 & 67.6\% & \multirow[t]{6}{*}{\makecell[lt]{\textsc{ATP} \\ W27}} & Full & 260{,}218 & 4{,}135 & 85 & 62.9 & 3061.4 & 74.0\% \\
 & Train & 219{,}396 & 3{,}335 & 121 & 65.8 & 1813.2 & 54.4\% &  & Train & 133{,}796 & 3{,}308 & 68 & 40.4 & 1967.6 & 59.5\% \\
 & Test-UU & 16{,}478 & 833 & 30 & 19.8 & 549.3 & 65.9\% &  & Test-UU & 10{,}225 & 827 & 17 & 12.4 & 601.5 & 72.7\% \\
 & Test-US & 68{,}565 & 833 & 121 & 82.3 & 566.7 & 68.0\% &  & Test-US & 41{,}701 & 827 & 68 & 50.4 & 613.2 & 74.2\% \\
 & Test-SU & 65{,}904 & 3{,}335 & 30 & 19.8 & 2196.8 & 65.9\% &  & Test-SU & 41{,}047 & 3{,}308 & 17 & 12.4 & 2414.5 & 73.0\% \\
 & Test-SS & 54{,}848 & 3{,}335 & 121 & 16.4 & 453.3 & 13.6\% &  & Test-SS & 33{,}449 & 3{,}307 & 68 & 10.1 & 491.9 & 14.9\% \\
\midrule
\multirow[t]{6}{*}{\makecell[lt]{\textsc{ATP} \\ W28}} & Full & 81{,}745 & 4{,}971 & 19 & 16.4 & 4302.4 & 86.5\% & \multirow[t]{6}{*}{\makecell[lt]{\textsc{ATP} \\ W29}} & Full & 252{,}228 & 4{,}867 & 70 & 51.8 & 3603.3 & 74.0\% \\
\bottomrule
\end{tabular}
}
\end{table}

\clearpage
\begin{table}[!htbp]
\centering
\scriptsize
\setlength{\tabcolsep}{2.8pt}
\renewcommand{\arraystretch}{1.05}
\caption{\textbf{Wave-level benchmark split statistics (Part 6 of 12).} Continued from Supplementary Table~\ref{tab:full_pair_split_statistics}.}
\label{tab:full_pair_split_statistics_p6}
\resizebox{\textwidth}{!}{%
\begin{tabular}{llrrrrrr@{\hspace{1.0em}}llrrrrrr}
\toprule
\textbf{Dataset} & \textbf{Split} & \textbf{Pairs} & \textbf{Users} & \textbf{Qs} & \textbf{Q/U} & \textbf{U/Q} & \textbf{Density} & \textbf{Dataset} & \textbf{Split} & \textbf{Pairs} & \textbf{Users} & \textbf{Qs} & \textbf{Q/U} & \textbf{U/Q} & \textbf{Density} \\
\midrule
\multirow[t]{6}{*}{\makecell[lt]{\textsc{ATP} \\ W46}} & Full & 472{,}273 & 6{,}364 & 106 & 74.2 & 4455.4 & 70.0\% & \multirow[t]{6}{*}{\makecell[lt]{\textsc{ATP} \\ W47}} & Full & 350{,}026 & 10{,}523 & 41 & 33.3 & 8537.2 & 81.1\% \\
 & Train & 245{,}160 & 5{,}092 & 85 & 48.1 & 2884.2 & 56.6\% &  & Train & 176{,}051 & 8{,}419 & 33 & 20.9 & 5334.9 & 63.4\% \\
 & Test-UU & 17{,}846 & 1{,}272 & 21 & 14.0 & 849.8 & 66.8\% &  & Test-UU & 15{,}076 & 2{,}104 & 8 & 7.2 & 1884.5 & 89.6\% \\
 & Test-US & 76{,}805 & 1{,}272 & 85 & 60.4 & 903.6 & 71.0\% &  & Test-US & 54{,}911 & 2{,}104 & 33 & 26.1 & 1664.0 & 79.1\% \\
 & Test-SU & 71{,}173 & 5{,}092 & 21 & 14.0 & 3389.2 & 66.6\% &  & Test-SU & 59{,}976 & 8{,}419 & 8 & 7.1 & 7497.0 & 89.0\% \\
 & Test-SS & 61{,}289 & 5{,}091 & 85 & 12.0 & 721.0 & 14.2\% &  & Test-SS & 44{,}012 & 8{,}390 & 33 & 5.2 & 1333.7 & 15.9\% \\
\midrule
\multirow[t]{6}{*}{\makecell[lt]{\textsc{ATP} \\ W48}} & Full & 448{,}131 & 10{,}170 & 114 & 44.1 & 3931.0 & 38.7\% & \multirow[t]{6}{*}{\makecell[lt]{\textsc{ATP} \\ W49}} & Full & 226{,}574 & 4{,}272 & 79 & 53.0 & 2868.0 & 67.1\% \\
\bottomrule
\end{tabular}
}
\end{table}

\clearpage
\begin{table}[!htbp]
\centering
\scriptsize
\setlength{\tabcolsep}{2.8pt}
\renewcommand{\arraystretch}{1.05}
\caption{\textbf{Wave-level benchmark split statistics (Part 7 of 12).} Continued from Supplementary Table~\ref{tab:full_pair_split_statistics}.}
\label{tab:full_pair_split_statistics_p7}
\resizebox{\textwidth}{!}{%
\begin{tabular}{llrrrrrr@{\hspace{1.0em}}llrrrrrr}
\toprule
\textbf{Dataset} & \textbf{Split} & \textbf{Pairs} & \textbf{Users} & \textbf{Qs} & \textbf{Q/U} & \textbf{U/Q} & \textbf{Density} & \textbf{Dataset} & \textbf{Split} & \textbf{Pairs} & \textbf{Users} & \textbf{Qs} & \textbf{Q/U} & \textbf{U/Q} & \textbf{Density} \\
\midrule
\multirow[t]{6}{*}{\makecell[lt]{\textsc{ATP} \\ W64}} & Full & 458{,}364 & 11{,}537 & 40 & 39.7 & 11459.1 & 99.3\% & \multirow[t]{6}{*}{\makecell[lt]{\textsc{ATP} \\ W65}} & Full & 175{,}017 & 4{,}917 & 44 & 35.6 & 3977.7 & 80.9\% \\
 & Train & 234{,}700 & 9{,}230 & 32 & 25.4 & 7334.4 & 79.5\% &  & Train & 91{,}667 & 3{,}934 & 36 & 23.3 & 2546.3 & 64.7\% \\
 & Test-UU & 18{,}332 & 2{,}307 & 8 & 7.9 & 2291.5 & 99.3\% &  & Test-UU & 6{,}343 & 983 & 8 & 6.5 & 792.9 & 80.7\% \\
 & Test-US & 73{,}306 & 2{,}307 & 32 & 31.8 & 2290.8 & 99.3\% &  & Test-US & 28{,}533 & 983 & 36 & 29.0 & 792.6 & 80.6\% \\
 & Test-SU & 73{,}351 & 9{,}230 & 8 & 7.9 & 9168.9 & 99.3\% &  & Test-SU & 25{,}558 & 3{,}934 & 8 & 6.5 & 3194.8 & 81.2\% \\
 & Test-SS & 58{,}675 & 9{,}215 & 32 & 6.4 & 1833.6 & 19.9\% &  & Test-SS & 22{,}916 & 3{,}930 & 36 & 5.8 & 636.6 & 16.2\% \\
\midrule
\multirow[t]{6}{*}{\makecell[lt]{\textsc{ATP} \\ W66}} & Full & 760{,}583 & 10{,}139 & 83 & 75.0 & 9163.7 & 90.4\% & \multirow[t]{6}{*}{\makecell[lt]{\textsc{ATP} \\ W67}} & Full & 558{,}644 & 10{,}957 & 53 & 51.0 & 10540.5 & 96.2\% \\
\bottomrule
\end{tabular}
}
\end{table}

\clearpage
\begin{table}[!htbp]
\centering
\scriptsize
\setlength{\tabcolsep}{2.8pt}
\renewcommand{\arraystretch}{1.05}
\caption{\textbf{Wave-level benchmark split statistics (Part 8 of 12).} Continued from Supplementary Table~\ref{tab:full_pair_split_statistics}.}
\label{tab:full_pair_split_statistics_p8}
\resizebox{\textwidth}{!}{%
\begin{tabular}{llrrrrrr@{\hspace{1.0em}}llrrrrrr}
\toprule
\textbf{Dataset} & \textbf{Split} & \textbf{Pairs} & \textbf{Users} & \textbf{Qs} & \textbf{Q/U} & \textbf{U/Q} & \textbf{Density} & \textbf{Dataset} & \textbf{Split} & \textbf{Pairs} & \textbf{Users} & \textbf{Qs} & \textbf{Q/U} & \textbf{U/Q} & \textbf{Density} \\
\midrule
\multirow[t]{6}{*}{\makecell[lt]{\textsc{ATP} \\ W82}} & Full & 188{,}913 & 2{,}596 & 84 & 72.8 & 2249.0 & 86.6\% & \multirow[t]{6}{*}{\makecell[lt]{\textsc{ATP} \\ W83}} & Full & 216{,}474 & 10{,}121 & 25 & 21.4 & 8659.0 & 85.6\% \\
 & Train & 98{,}835 & 2{,}077 & 68 & 47.6 & 1453.5 & 70.0\% &  & Train & 112{,}779 & 8{,}097 & 20 & 13.9 & 5638.9 & 69.6\% \\
 & Test-UU & 6{,}927 & 519 & 16 & 13.3 & 432.9 & 83.4\% &  & Test-UU & 8{,}068 & 2{,}024 & 5 & 4.0 & 1613.6 & 79.7\% \\
 & Test-US & 30{,}865 & 519 & 68 & 59.5 & 453.9 & 87.5\% &  & Test-US & 35{,}174 & 2{,}024 & 20 & 17.4 & 1758.7 & 86.9\% \\
 & Test-SU & 27{,}578 & 2{,}077 & 16 & 13.3 & 1723.6 & 83.0\% &  & Test-SU & 32{,}259 & 8{,}097 & 5 & 4.0 & 6451.8 & 79.7\% \\
 & Test-SS & 24{,}708 & 2{,}077 & 68 & 11.9 & 363.4 & 17.5\% &  & Test-SS & 28{,}194 & 7{,}908 & 20 & 3.6 & 1409.7 & 17.8\% \\
\midrule
\multirow[t]{6}{*}{\makecell[lt]{\textsc{ATP} \\ W84}} & Full & 1{,}055{,}909 & 12{,}055 & 131 & 87.6 & 8060.4 & 66.9\% & \multirow[t]{6}{*}{\makecell[lt]{\textsc{ATP} \\ W85}} & Full & 590{,}303 & 12{,}044 & 52 & 49.0 & 11352.0 & 94.3\% \\
\bottomrule
\end{tabular}
}
\end{table}

\clearpage
\begin{table}[!htbp]
\centering
\scriptsize
\setlength{\tabcolsep}{2.8pt}
\renewcommand{\arraystretch}{1.05}
\caption{\textbf{Wave-level benchmark split statistics (Part 9 of 12).} Continued from Supplementary Table~\ref{tab:full_pair_split_statistics}.}
\label{tab:full_pair_split_statistics_p9}
\resizebox{\textwidth}{!}{%
\begin{tabular}{llrrrrrr@{\hspace{1.0em}}llrrrrrr}
\toprule
\textbf{Dataset} & \textbf{Split} & \textbf{Pairs} & \textbf{Users} & \textbf{Qs} & \textbf{Q/U} & \textbf{U/Q} & \textbf{Density} & \textbf{Dataset} & \textbf{Split} & \textbf{Pairs} & \textbf{Users} & \textbf{Qs} & \textbf{Q/U} & \textbf{U/Q} & \textbf{Density} \\
\midrule
\multirow[t]{6}{*}{\makecell[lt]{\textsc{Afrobarometer} \\ 2020}} & Full & 2{,}417{,}971 & 45{,}823 & 56 & 52.8 & 43178.1 & 94.2\% & \multirow[t]{6}{*}{\makecell[lt]{\textsc{Afrobarometer} \\ 2022}} & Full & 1{,}140{,}900 & 48{,}084 & 32 & 23.7 & 35653.1 & 74.1\% \\
 & Train & 1{,}243{,}636 & 36{,}659 & 45 & 33.9 & 27636.4 & 75.4\% &  & Train & 593{,}536 & 38{,}468 & 26 & 15.4 & 22828.3 & 59.3\% \\
 & Test-UU & 95{,}029 & 9{,}164 & 11 & 10.4 & 8639.0 & 94.3\% &  & Test-UU & 42{,}657 & 9{,}577 & 6 & 4.5 & 7109.5 & 74.2\% \\
 & Test-US & 388{,}885 & 9{,}164 & 45 & 42.4 & 8641.9 & 94.3\% &  & Test-US & 185{,}314 & 9{,}616 & 26 & 19.3 & 7127.5 & 74.1\% \\
 & Test-SU & 379{,}512 & 36{,}658 & 11 & 10.4 & 34501.1 & 94.1\% &  & Test-SU & 171{,}010 & 38{,}277 & 6 & 4.5 & 28501.7 & 74.5\% \\
 & Test-SS & 310{,}909 & 36{,}650 & 45 & 8.5 & 6909.1 & 18.9\% &  & Test-SS & 148{,}383 & 37{,}821 & 26 & 3.9 & 5707.0 & 15.1\% \\
\midrule
\multirow[t]{6}{*}{\makecell[lt]{\textsc{Arab Barometer} \\ 2023}} & Full & 2{,}436{,}306 & 15{,}627 & 292 & 155.9 & 8343.5 & 53.4\% & \multirow[t]{6}{*}{\makecell[lt]{\textsc{Arab Barometer} \\ 2016}} & Full & 1{,}398{,}121 & 9{,}518 & 212 & 146.9 & 6594.9 & 69.3\% \\
\bottomrule
\end{tabular}
}
\end{table}

\clearpage
\begin{table}[!htbp]
\centering
\scriptsize
\setlength{\tabcolsep}{2.8pt}
\renewcommand{\arraystretch}{1.05}
\caption{\textbf{Wave-level benchmark split statistics (Part 10 of 12).} Continued from Supplementary Table~\ref{tab:full_pair_split_statistics}.}
\label{tab:full_pair_split_statistics_p10}
\resizebox{\textwidth}{!}{%
\begin{tabular}{llrrrrrr@{\hspace{1.0em}}llrrrrrr}
\toprule
\textbf{Dataset} & \textbf{Split} & \textbf{Pairs} & \textbf{Users} & \textbf{Qs} & \textbf{Q/U} & \textbf{U/Q} & \textbf{Density} & \textbf{Dataset} & \textbf{Split} & \textbf{Pairs} & \textbf{Users} & \textbf{Qs} & \textbf{Q/U} & \textbf{U/Q} & \textbf{Density} \\
\midrule
\multirow[t]{6}{*}{\makecell[lt]{\textsc{CGSS} \\ 2015}} & Full & 1{,}334{,}197 & 10{,}968 & 359 & 121.6 & 3716.4 & 33.9\% & \multirow[t]{6}{*}{\makecell[lt]{\textsc{CGSS} \\ 2017}} & Full & 1{,}879{,}502 & 12{,}582 & 466 & 149.4 & 4033.3 & 32.1\% \\
 & Train & 665{,}485 & 8{,}775 & 288 & 75.8 & 2310.7 & 26.3\% &  & Train & 957{,}965 & 10{,}066 & 373 & 95.2 & 2568.3 & 25.5\% \\
 & Test-UU & 58{,}710 & 2{,}193 & 71 & 26.8 & 826.9 & 37.7\% &  & Test-UU & 76{,}500 & 2{,}516 & 93 & 30.4 & 822.6 & 32.7\% \\
 & Test-US & 205{,}605 & 2{,}193 & 288 & 93.8 & 713.9 & 32.6\% &  & Test-US & 297{,}066 & 2{,}516 & 373 & 118.1 & 796.4 & 31.7\% \\
 & Test-SU & 238{,}026 & 8{,}775 & 71 & 27.1 & 3352.5 & 38.2\% &  & Test-SU & 308{,}480 & 10{,}066 & 93 & 30.6 & 3317.0 & 33.0\% \\
 & Test-SS & 166{,}371 & 8{,}775 & 288 & 19.0 & 577.7 & 6.6\% &  & Test-SS & 239{,}491 & 10{,}066 & 373 & 23.8 & 642.1 & 6.4\% \\
\midrule
\multirow[t]{6}{*}{\makecell[lt]{\textsc{CGSS} \\ 2018}} & Full & 1{,}462{,}383 & 12{,}787 & 268 & 114.4 & 5456.7 & 42.7\% & \multirow[t]{6}{*}{\makecell[lt]{\textsc{CGSS} \\ 2021}} & Full & 1{,}450{,}690 & 8{,}148 & 389 & 178.0 & 3729.3 & 45.8\% \\
\bottomrule
\end{tabular}
}
\end{table}

\clearpage
\begin{table}[!htbp]
\centering
\scriptsize
\setlength{\tabcolsep}{2.8pt}
\renewcommand{\arraystretch}{1.05}
\caption{\textbf{Wave-level benchmark split statistics (Part 11 of 12).} Continued from Supplementary Table~\ref{tab:full_pair_split_statistics}.}
\label{tab:full_pair_split_statistics_p11}
\resizebox{\textwidth}{!}{%
\begin{tabular}{llrrrrrr@{\hspace{1.0em}}llrrrrrr}
\toprule
\textbf{Dataset} & \textbf{Split} & \textbf{Pairs} & \textbf{Users} & \textbf{Qs} & \textbf{Q/U} & \textbf{U/Q} & \textbf{Density} & \textbf{Dataset} & \textbf{Split} & \textbf{Pairs} & \textbf{Users} & \textbf{Qs} & \textbf{Q/U} & \textbf{U/Q} & \textbf{Density} \\
\midrule
\multirow[t]{6}{*}{\makecell[lt]{\textsc{ESS} \\ 1.06}} & Full & 7{,}008{,}865 & 42{,}359 & 299 & 165.5 & 23441.0 & 55.3\% & \multirow[t]{6}{*}{\makecell[lt]{\textsc{ESS} \\ 2.03}} & Full & 9{,}964{,}734 & 47{,}537 & 384 & 209.6 & 25949.8 & 54.6\% \\
 & Train & 3{,}689{,}551 & 33{,}888 & 237 & 108.9 & 15567.7 & 45.9\% &  & Train & 5{,}065{,}419 & 38{,}030 & 307 & 133.2 & 16499.7 & 43.4\% \\
 & Test-UU & 248{,}315 & 8{,}471 & 59 & 29.3 & 4208.7 & 49.7\% &  & Test-UU & 409{,}660 & 9{,}507 & 76 & 43.1 & 5390.3 & 56.7\% \\
 & Test-US & 1{,}153{,}720 & 8{,}471 & 240 & 136.2 & 4807.2 & 56.7\% &  & Test-US & 1{,}584{,}113 & 9{,}507 & 308 & 166.6 & 5143.2 & 54.1\% \\
 & Test-SU & 994{,}892 & 33{,}888 & 56 & 29.4 & 17765.9 & 52.4\% &  & Test-SU & 1{,}639{,}188 & 38{,}030 & 76 & 43.1 & 21568.3 & 56.7\% \\
 & Test-SS & 922{,}387 & 33{,}888 & 237 & 27.2 & 3891.9 & 11.5\% &  & Test-SS & 1{,}266{,}354 & 38{,}030 & 302 & 33.3 & 4193.2 & 11.0\% \\
\midrule
\multirow[t]{6}{*}{\makecell[lt]{\textsc{ESS} \\ 3.03}} & Full & 7{,}842{,}017 & 43{,}000 & 300 & 182.4 & 26140.1 & 60.8\% & \multirow[t]{6}{*}{\makecell[lt]{\textsc{ESS} \\ 4.04}} & Full & 9{,}141{,}672 & 56{,}752 & 381 & 161.1 & 23993.9 & 42.3\% \\
\bottomrule
\end{tabular}
}
\end{table}

\clearpage
\begin{table}[!htbp]
\centering
\scriptsize
\setlength{\tabcolsep}{2.8pt}
\renewcommand{\arraystretch}{1.05}
\caption{\textbf{Wave-level benchmark split statistics (Part 12 of 12).} Continued from Supplementary Table~\ref{tab:full_pair_split_statistics}.}
\label{tab:full_pair_split_statistics_p12}
\resizebox{\textwidth}{!}{%
\begin{tabular}{llrrrrrr@{\hspace{1.0em}}llrrrrrr}
\toprule
\textbf{Dataset} & \textbf{Split} & \textbf{Pairs} & \textbf{Users} & \textbf{Qs} & \textbf{Q/U} & \textbf{U/Q} & \textbf{Density} & \textbf{Dataset} & \textbf{Split} & \textbf{Pairs} & \textbf{Users} & \textbf{Qs} & \textbf{Q/U} & \textbf{U/Q} & \textbf{Density} \\
\midrule
\multirow[t]{6}{*}{\makecell[lt]{\textsc{Americas Bar.} \\ 2018}} & Full & 621{,}944 & 15{,}522 & 53 & 40.1 & 11734.8 & 75.6\% & \multirow[t]{6}{*}{\makecell[lt]{\textsc{Americas Bar.} \\ 2021}} & Full & 781{,}265 & 39{,}498 & 35 & 19.8 & 22321.9 & 56.5\% \\
 & Train & 322{,}659 & 12{,}418 & 43 & 26.0 & 7503.7 & 60.4\% &  & Train & 423{,}938 & 31{,}598 & 28 & 13.4 & 15140.6 & 47.9\% \\
 & Test-UU & 23{,}632 & 3{,}104 & 10 & 7.6 & 2363.2 & 76.1\% &  & Test-UU & 23{,}746 & 7{,}884 & 7 & 3.0 & 3392.3 & 43.0\% \\
 & Test-US & 100{,}275 & 3{,}104 & 43 & 32.3 & 2332.0 & 75.1\% &  & Test-US & 132{,}179 & 7{,}899 & 28 & 16.7 & 4720.7 & 59.8\% \\
 & Test-SU & 94{,}714 & 12{,}418 & 10 & 7.6 & 9471.4 & 76.3\% &  & Test-SU & 95{,}418 & 31{,}522 & 7 & 3.0 & 13631.1 & 43.2\% \\
 & Test-SS & 80{,}664 & 12{,}407 & 43 & 6.5 & 1875.9 & 15.1\% &  & Test-SS & 105{,}984 & 30{,}600 & 28 & 3.5 & 3785.1 & 12.4\% \\
\midrule
\multirow[t]{6}{*}{\makecell[lt]{\textsc{WVS} \\ W7}} & Full & 22{,}179{,}427 & 97{,}220 & 251 & 228.1 & 88364.3 & 90.9\% & \multirow[t]{6}{*}{\makecell[lt]{\textsc{WVS} \\ W1}} & Full & 1{,}311{,}275 & 13{,}586 & 111 & 96.5 & 11813.3 & 87.0\% \\
\bottomrule
\end{tabular}
}
\end{table}

\FloatBarrier

\section{Evaluation Method Specifications}
\label{app:evalu_methods}

We evaluate three complementary classes of methods across the four two-axis visibility settings: statistical and collaborative-filtering baselines, inference-time LLM prompting methods, and supervised training-based methods.

\subsection{Statistical and Collaborative-Filtering Baselines}

To separate individual-level simulation from marginal guesswork or matrix completion without language understanding, we include three non-LLM reference methods in main-text Fig.~\ref{fig:exp1-overall-accuracy}.

\header{Uniform random.} For each test instance $(r,q)$ with $k_q = |\mathcal{O}_q|$ valid options, the random baseline draws uniformly from $\{0,\ldots,k_q-1\}$, achieving an exact expectation of $1/k_q$ accuracy per instance without access to persona profiles or training responses.

\header{Training mode (POP).} For every seen question $q \in \mathcal{Q}_{\mathrm{se}}$, Mode (POP) predicts the empirical majority option observed in $\mathcal{D}_{\mathrm{train}}$, $\hat{y}_{r,q} = \arg\max_{c \in \{0,\ldots,k_q-1\}} |\{(r',q,y_{r',q})\in\mathcal{D}_{\mathrm{train}} : y_{r',q}=c\}|$ (falling back to the ordinal midpoint $\lfloor(k_q-1)/2\rfloor$ only if no training record is available). Because it requires seen-question marginals, Mode (POP) applies on Test-SS and Test-US and achieves zero within-question individual matching gain by construction.

\header{Neural collaborative filtering (NCF).} Following neural matrix-factorization architectures, NCF learns low-dimensional respondent and question embeddings combined through generalized matrix factorization and multi-layer perceptron interaction layers trained via cross-entropy over valid options on $\mathcal{D}_{\mathrm{train}}$ (masking invalid option indices $\ge k_q$). Standard ID-based NCF applies on Test-SS where both respondent and question embeddings are observed; for cross-setting comparison on unseen respondents (Test-US; main-text Fig.~\ref{fig:exp1-overall-accuracy}h), respondent embeddings are replaced by an MLP encoder over structured persona features.

\subsection{LLM Prompting Methods}

All five LLM prompting methods query pretrained checkpoints at temperature $0$ (greedy decoding, with extended test-time thinking disabled unless explicitly noted in main-text Fig.~\ref{fig:scale-reasoning}) and constrain outputs to a strict JSON object \texttt{\{"answer": <index>\}}. Option order is deterministically permuted per $(r,q)$ hash during prompting and inverted prior to scoring to eliminate positional bias.

\header{Zero-shot.} Supplies only the self-contained target question $\tilde{t}_q$ and its indexed option list $\tilde{\mathcal{O}}_q$ with no respondent profile or training context ($p_r$ omitted, $c_{r,q}=\emptyset$), probing population priors encoded during pretraining across all four splits.

\header{Persona.} Prepends the target respondent's third-person demographic and background paragraph $p_r$ before the target question ($c_{r,q}=\emptyset$), testing demographic conditioning across all four splits (Test-UU, Test-US, Test-SU, and Test-SS).

\header{Historical-question augmentation (HQA).} Extends Persona with up to $k=8$ observed question--answer pairs $\mathcal{C}^{\mathrm{his}}_{r,q}$ sampled from the same respondent's training history in $\mathcal{D}_{\mathrm{train}}$. HQA requires $r \in \mathcal{R}_{\mathrm{se}}$ and is therefore applicable on Test-SU and Test-SS.

\header{Population-respondent augmentation (PRA).} Extends Persona with empirical same-question training evidence $\mathcal{C}^{\mathrm{pop}}_{r,q}$ summarizing the training option distribution on question $q$ alongside exemplar responses from demographically similar training respondents. PRA requires $q \in \mathcal{Q}_{\mathrm{se}}$ and is therefore applicable on Test-US and Test-SS.

\header{Dual-axis collaborative augmentation (DACA).} Combines Persona, personal history $\mathcal{C}^{\mathrm{his}}_{r,q}$ (HQA), and same-question population evidence $\mathcal{C}^{\mathrm{pop}}_{r,q}$ (PRA) in a single prompt when both axes are observed in training (Test-SS).

\subsection{Supervised Training Methods}

Task-trained comparators fit model parameters directly on the wave's training split $\mathcal{D}_{\mathrm{train}}$ using persona--question--answer triples $(p_r, \tilde{t}_q, \tilde{\mathcal{O}}_q, y_{r,q})$ so that a single trained checkpoint can be evaluated across all four splits (Test-UU, Test-US, Test-SU, and Test-SS).

\header{ModernBERT classifier.} We fine-tune a pretrained \texttt{ModernBERT-base} encoder ($22$ transformer layers, hidden dimension $768$; abbreviated \texttt{BERT} in Supplementary Tables~\ref{tab:exp1_overall_results}--\ref{tab:exp1_wvs_wvs_7_results}) equipped with dropout and a $K_{\max}$-way linear classification head ($K_{\max}=12$). Each instance concatenates task instructions, the target question with options, and the respondent persona profile:
\begin{schemabox}{ModernBERT Input Serialization}
[Task description]  [Target Question & Indexed Options 0..k-1]  [Person Profile]
\end{schemabox}
Logits at indices $\ge k_q$ are masked to $-\infty$ prior to softmax cross-entropy loss computation. All parameters are fine-tuned for $3$ epochs using AdamW (learning rate $2 \times 10^{-5}$, weight decay $0.01$, linear warmup ratio $0.06$, batch size $16$, maximum sequence length $512$).

\header{LLM supervised fine-tuning (SFT).} We fine-tune \texttt{Qwen2.5-7B-Instruct} and \texttt{Qwen3-8B} via causal next-token cross-entropy restricted to assistant completion tokens. Each training triple is formatted using the checkpoint's native chat template with deterministic per-pair option shuffling:
\begin{schemabox}{Causal SFT Chat Serialization}
User:      [Task instruction + Person Profile + Target Question & Shuffled Options]
Assistant: {"answer": <index>}
\end{schemabox}
Models are trained with Low-Rank Adaptation (LoRA; rank $r=16$, $\alpha=32$, dropout $0.05$ across all attention and feed-forward projections) using cosine learning-rate decay (peak learning rate $2 \times 10^{-5}$, warmup ratio $0.03$, effective batch size $16$, $1$ epoch on the full multi-wave/wave training split). At evaluation time, up to $32$ tokens are decoded greedily; if JSON parsing fails or yields an out-of-range index, prediction defaults to the ordinal midpoint $\lfloor(k_q-1)/2\rfloor$.

\section{LLM Evaluation Prompts}
\label{app:llm_prompts}

This section provides the exact evaluation prompts used for all five LLM prompting regimes, instantiated with real respondent profiles and items from WVS Wave~7 (\texttt{Q1}, \texttt{Q2}, and \texttt{Q3}).

\subsection{Zero-shot Evaluation Prompt}

The Zero-shot prompt supplies only the target question and its zero-indexed substantive options without respondent background or training examples.

\begin{promptcard}{\exbadge}{Zero-shot Evaluation Prompt (WVS Wave 7 Example)}
You are answering a survey question. Select the most appropriate option.

Output your answer as JSON in this exact format:
{"answer": <index>}
where <index> is the integer index (0, 1, 2, ...) of your chosen option.

# Question
How important is family in your life? Would you say it is very important, rather important, not very important or not important at all?
0.  Very important
1.  Rather important
2.  Not very important
3.  Not at all important
\end{promptcard}

\subsection{Persona Evaluation Prompt}

The Persona prompt conditions prediction on the respondent's synthesized background profile $p_r$ preceding the target question.

\begin{promptcard}{\exbadge}{Persona Evaluation Prompt (WVS Wave 7 Example)}
You are predicting how a specific person would answer a survey question.

Output your answer as JSON in this exact format:
{"answer": <index>}
where <index> is the integer index (0, 1, 2, ...) of your chosen option.

# Task
Based on the person profile, predict this person's answer to the target question.

# Person Profile
A woman in her fifties who lives in a three-person household, is single, and has no children. She completed lower secondary education, while both of her parents had only early childhood education or no formal schooling. She is self-employed in the service sector, working for a private business, and is not the chief wage earner in her home. Her household managed to save money in the past year, and she identifies as working class, placing her household on the fourth step of a ten-point income scale. Although she considers herself not a religious person, God is very important in her life, she believes in God, life after death, heaven, and hell, and she prays several times a day while attending religious services once a week. She is an inactive member of a church or religious organization and is not a member of a labour union.

# Target Question
How important is family in your life? Would you say it is very important, rather important, not very important or not important at all?
0.  Very important
1.  Rather important
2.  Not very important
3.  Not at all important
\end{promptcard}

\subsection{HQA Evaluation Prompt}

The HQA prompt augments the respondent profile with up to $k=8$ observed question--answer pairs drawn from the same respondent's training split answers (applicable on Test-SU and Test-SS).

\begin{promptcard}{\exbadge}{HQA Evaluation Prompt (WVS Wave 7 Example)}
You are predicting how a specific person would answer a survey question.

Output your answer as JSON in this exact format:
{"answer": <index>}
where <index> is the integer index (0, 1, 2, ...) of your chosen option.

# Task
Use the person's profile and prior answers to predict their answer to the target question.

# Person Profile
A man in his forties who lives in a four-person household, is married, and has two children. He completed upper secondary education. He is employed full-time in the industrial sector and is the chief wage earner in his home. His household income is at the fifth step of a ten-point scale. He considers himself a religious person, attends religious services monthly, and is an active member of a church organization.

# Historical Answers From This Same Person (HQA)
These are this person's answers to other training questions:

Q: How important is family in your life? Would you say it is very important, rather important, not very important or not important at all?
Options:
0.  Very important
1.  Rather important
2.  Not very important
3.  Not at all important
A: 0

Q: How important are friends in your life? Would you say they are very important, rather important, not very important or not important at all?
Options:
0.  Very important
1.  Rather important
2.  Not very important
3.  Not at all important
A: 0

# Target Question
How important is leisure time in your life? Would you say it is very important, rather important, not very important or not important at all?
0.  Very important
1.  Rather important
2.  Not very important
3.  Not at all important
\end{promptcard}

\subsection{PRA Evaluation Prompt}

The PRA prompt augments the respondent profile with same-question empirical response frequencies and retrieved responses from demographically similar training respondents (applicable on Test-US and Test-SS).

\begin{promptcard}{\exbadge}{PRA Evaluation Prompt (WVS Wave 7 Example)}
You are predicting how a specific person would answer a survey question.

Output your answer as JSON in this exact format:
{"answer": <index>}
where <index> is the integer index (0, 1, 2, ...) of your chosen option.

# Task
Use the person's profile and the retrieved same-question evidence to predict the target person's answer.

# Person Profile
A woman in her fifties who lives in a three-person household, is single, and has no children. She completed lower secondary education, while both of her parents had only early childhood education or no formal schooling. She is self-employed in the service sector, working for a private business, and is not the chief wage earner in her home. Her household managed to save money in the past year, and she identifies as working class, placing her household on the fourth step of a ten-point income scale. Although she considers herself not a religious person, God is very important in her life, she believes in God, life after death, heaven, and hell, and she prays several times a day while attending religious services once a week. She is an inactive member of a church or religious organization and is not a member of a labour union.

# Population-Respondent Evidence (PRA)
The following evidence comes from training respondents who answered the same target question.

Answer distribution for this question (n=1247 training responses):
- Option 0 (Very important): 89.3%
- Option 1 (Rather important): 8.7%
- Option 2 (Not very important): 1.4%
- Option 3 (Not at all important): 0.6%

Sample responses from similar demographic groups:
- User 226 (working class, religious): answered 0
- User 1801 (self-employed, religious services weekly): answered 0
- User 3166 (lower secondary education): answered 0

# Target Question
How important is family in your life? Would you say it is very important, rather important, not very important or not important at all?
0.  Very important
1.  Rather important
2.  Not very important
3.  Not at all important
\end{promptcard}

\subsection{DACA Evaluation Prompt}

DACA combines Persona, HQA, and PRA in one prompt when both axes are observed (Test-SS).

\begin{promptcard}{\tplbadge}{DACA Evaluation Prompt Structure}
You are predicting how a specific person would answer a survey question.

Output valid JSON only:
{"answer": <index>}
where <index> is the integer index (0, 1, 2, ...) of the chosen option.

# Task
Use the person's profile, historical answers, and population evidence for the target question.

# Person Profile
[PERSON_PROFILE]

# Historical Answers From This Same Person (HQA)
[HISTORICAL_ANSWERS]

# Population-Respondent Evidence (PRA)
[SAME-QUESTION_TRAINING_EVIDENCE]

# Target Question
[TARGET_QUESTION_AND_OPTIONS]
\end{promptcard}

\vspace{-6pt}
\section{Detailed Benchmark Result Tables}
\label{app:results}

Supplementary Table~\ref{tab:exp1_overall_results} reports micro-averaged accuracy (Acc.), mean absolute error (MAE), Kullback--Leibler divergence (KL), and earth mover's distance (EMD) pooled across all 15 latest survey waves on Test-UU, Test-US, Test-SU, and Test-SS (main-text Fig.~\ref{fig:exp1-overall-accuracy}); Supplementary Tables~\ref{tab:exp1_afrobarometer_afrobarometer2023_results}--\ref{tab:exp1_wvs_wvs_7_results} report the corresponding per-survey results alphabetically.

\clearpage
\begin{table}[!htbp]
\centering
\scriptsize
\setlength{\tabcolsep}{3pt}
\renewcommand{\arraystretch}{0.92}
\caption{\textbf{Overall micro-averaged benchmark results across the four visibility settings.} Metrics are pooled across the 15 latest survey waves on Test-UU, Test-US, Test-SU, and Test-SS (Acc., higher is better; MAE, KL, and EMD, lower is better). \textcolor[HTML]{386B58}{\textbf{Dark green}} cells indicate the best performance in each column and \textcolor[HTML]{6F8C79}{\textbf{sage green}} cells indicate the second best; \texttt{--} denotes settings where a prompting method's required training context is unavailable.}
\label{tab:exp1_overall_results}
\resizebox{\textwidth}{!}{%
\begin{tabular}{lrrrr@{\hspace{0.4em}{\color{gray}\rule[-0.45ex]{0.35pt}{1.7ex}}\hspace{0.4em}}rrrr@{\hspace{0.4em}{\color{gray}\rule[-0.45ex]{0.35pt}{1.7ex}}\hspace{0.4em}}rrrr@{\hspace{0.4em}{\color{gray}\rule[-0.45ex]{0.35pt}{1.7ex}}\hspace{0.4em}}rrrr}
\toprule
\multirow{2}{*}{\textbf{Model}} & \multicolumn{4}{c@{\hspace{0.4em}{\color{gray}\rule[-0.45ex]{0.35pt}{1.7ex}}\hspace{0.4em}}}{\textbf{Test-UU}} & \multicolumn{4}{c@{\hspace{0.4em}{\color{gray}\rule[-0.45ex]{0.35pt}{1.7ex}}\hspace{0.4em}}}{\textbf{Test-US}} & \multicolumn{4}{c@{\hspace{0.4em}{\color{gray}\rule[-0.45ex]{0.35pt}{1.7ex}}\hspace{0.4em}}}{\textbf{Test-SU}} & \multicolumn{4}{c}{\textbf{Test-SS}} \\
\cmidrule(lr){2-5}\cmidrule(lr){6-9}\cmidrule(lr){10-13}\cmidrule(lr){14-17}
 & Acc. & MAE & KL & EMD & Acc. & MAE & KL & EMD & Acc. & MAE & KL & EMD & Acc. & MAE & KL & EMD \\
\midrule
\rowcolor{s2header}
\multicolumn{17}{l}{\textbf{Zero-shot}} \\
\texttt{DeepSeek-V4-Pro} & 0.414 & 1.015 & 12.408 & 0.310 & 0.402 & 1.069 & 12.667 & 0.323 & 0.405 & 1.063 & 12.574 & 0.316 & 0.399 & 1.045 & 12.747 & 0.320 \\
\texttt{DeepSeek-V4-Flash} & 0.393 & 1.090 & 12.874 & 0.329 & 0.401 & 1.111 & 12.708 & 0.330 & 0.401 & 1.102 & 12.662 & 0.330 & 0.398 & 1.089 & 12.785 & 0.331 \\
\texttt{Mimo-v2.5} & 0.394 & 1.094 & 12.857 & 0.330 & 0.391 & 1.084 & 12.936 & 0.332 & 0.395 & 1.067 & 12.790 & 0.323 & 0.393 & 1.076 & 12.900 & 0.331 \\
\texttt{Mimo-v2.5-Pro} & 0.379 & 1.109 & 13.204 & 0.348 & 0.387 & 1.114 & 13.017 & 0.341 & 0.385 & 1.128 & 13.026 & 0.340 & 0.392 & 1.092 & 12.918 & 0.336 \\
\texttt{LongCat-2.0} & 0.389 & 1.102 & 12.968 & 0.330 & 0.395 & 1.086 & 12.842 & 0.330 & 0.404 & 1.069 & 12.586 & 0.322 & 0.391 & 1.080 & 12.930 & 0.327 \\
\bottomrule
\end{tabular}%
}
\end{table}

\clearpage
\begin{table}[!htbp]
\centering
\scriptsize
\setlength{\tabcolsep}{3pt}
\renewcommand{\arraystretch}{0.92}
\caption{\textbf{Afrobarometer (2023) benchmark results across the four visibility settings.} \textcolor[HTML]{386B58}{\textbf{Dark green}} cells indicate the best performance in each column and \textcolor[HTML]{6F8C79}{\textbf{sage green}} cells indicate the second best; \texttt{--} denotes settings where a prompting method's required training context is unavailable.}
\label{tab:exp1_afrobarometer_afrobarometer2023_results}
\resizebox{\textwidth}{!}{%
\begin{tabular}{lrrrr@{\hspace{0.4em}{\color{gray}\rule[-0.45ex]{0.35pt}{1.7ex}}\hspace{0.4em}}rrrr@{\hspace{0.4em}{\color{gray}\rule[-0.45ex]{0.35pt}{1.7ex}}\hspace{0.4em}}rrrr@{\hspace{0.4em}{\color{gray}\rule[-0.45ex]{0.35pt}{1.7ex}}\hspace{0.4em}}rrrr}
\toprule
\multirow{2}{*}{\textbf{Model}} & \multicolumn{4}{c@{\hspace{0.4em}{\color{gray}\rule[-0.45ex]{0.35pt}{1.7ex}}\hspace{0.4em}}}{\textbf{Test-UU}} & \multicolumn{4}{c@{\hspace{0.4em}{\color{gray}\rule[-0.45ex]{0.35pt}{1.7ex}}\hspace{0.4em}}}{\textbf{Test-US}} & \multicolumn{4}{c@{\hspace{0.4em}{\color{gray}\rule[-0.45ex]{0.35pt}{1.7ex}}\hspace{0.4em}}}{\textbf{Test-SU}} & \multicolumn{4}{c}{\textbf{Test-SS}} \\
\cmidrule(lr){2-5}\cmidrule(lr){6-9}\cmidrule(lr){10-13}\cmidrule(lr){14-17}
 & Acc. & MAE & KL & EMD & Acc. & MAE & KL & EMD & Acc. & MAE & KL & EMD & Acc. & MAE & KL & EMD \\
\midrule
\rowcolor{s2header}
\multicolumn{17}{l}{\textbf{Zero-shot}} \\
\texttt{DeepSeek-V4-Pro} & 0.366 & 1.009 & 13.406 & 0.310 & 0.347 & 1.073 & 13.838 & 0.334 & 0.388 & 0.968 & 12.881 & 0.299 & 0.361 & 1.010 & 13.535 & 0.313 \\
\texttt{DeepSeek-V4-Flash} & 0.333 & 1.077 & 14.152 & 0.339 & 0.345 & 1.101 & 13.883 & 0.343 & 0.372 & 1.095 & 13.253 & 0.333 & 0.341 & 1.096 & 13.984 & 0.342 \\
\texttt{Mimo-v2.5} & 0.343 & 1.062 & 13.936 & 0.326 & 0.324 & 1.129 & 14.368 & 0.353 & 0.372 & 0.998 & 13.261 & 0.308 & 0.356 & 1.072 & 13.653 & 0.337 \\
\texttt{Mimo-v2.5-Pro} & 0.335 & 1.179 & 14.102 & 0.366 & 0.332 & 1.117 & 14.189 & 0.350 & 0.369 & 1.094 & 13.320 & 0.336 & 0.349 & 1.091 & 13.793 & 0.343 \\
\texttt{LongCat-2.0} & 0.384 & 0.993 & 12.975 & 0.295 & 0.359 & 1.079 & 13.556 & 0.332 & 0.418 & 0.931 & 12.192 & 0.279 & 0.362 & 1.043 & 13.509 & 0.321 \\
\bottomrule
\end{tabular}%
}
\end{table}

\clearpage
\begin{table}[!htbp]
\centering
\scriptsize
\setlength{\tabcolsep}{3pt}
\renewcommand{\arraystretch}{0.92}
\caption{\textbf{AmericasBarometer (2023) benchmark results across the four visibility settings.} \textcolor[HTML]{386B58}{\textbf{Dark green}} cells indicate the best performance in each column and \textcolor[HTML]{6F8C79}{\textbf{sage green}} cells indicate the second best; \texttt{--} denotes settings where a prompting method's required training context is unavailable.}
\label{tab:exp1_americasbarameters_americasbarometers2023_results}
\resizebox{\textwidth}{!}{%
\begin{tabular}{lrrrr@{\hspace{0.4em}{\color{gray}\rule[-0.45ex]{0.35pt}{1.7ex}}\hspace{0.4em}}rrrr@{\hspace{0.4em}{\color{gray}\rule[-0.45ex]{0.35pt}{1.7ex}}\hspace{0.4em}}rrrr@{\hspace{0.4em}{\color{gray}\rule[-0.45ex]{0.35pt}{1.7ex}}\hspace{0.4em}}rrrr}
\toprule
\multirow{2}{*}{\textbf{Model}} & \multicolumn{4}{c@{\hspace{0.4em}{\color{gray}\rule[-0.45ex]{0.35pt}{1.7ex}}\hspace{0.4em}}}{\textbf{Test-UU}} & \multicolumn{4}{c@{\hspace{0.4em}{\color{gray}\rule[-0.45ex]{0.35pt}{1.7ex}}\hspace{0.4em}}}{\textbf{Test-US}} & \multicolumn{4}{c@{\hspace{0.4em}{\color{gray}\rule[-0.45ex]{0.35pt}{1.7ex}}\hspace{0.4em}}}{\textbf{Test-SU}} & \multicolumn{4}{c}{\textbf{Test-SS}} \\
\cmidrule(lr){2-5}\cmidrule(lr){6-9}\cmidrule(lr){10-13}\cmidrule(lr){14-17}
 & Acc. & MAE & KL & EMD & Acc. & MAE & KL & EMD & Acc. & MAE & KL & EMD & Acc. & MAE & KL & EMD \\
\midrule
\rowcolor{s2header}
\multicolumn{17}{l}{\textbf{Zero-shot}} \\
\texttt{DeepSeek-V4-Pro} & 0.556 & 1.487 & 9.417 & 0.347 & 0.519 & 0.969 & 10.273 & 0.346 & 0.518 & 1.587 & 10.274 & 0.386 & 0.527 & 0.890 & 10.081 & 0.329 \\
\texttt{DeepSeek-V4-Flash} & 0.523 & 1.718 & 10.185 & 0.391 & 0.522 & 0.960 & 10.212 & 0.340 & 0.518 & 1.570 & 10.258 & 0.383 & 0.461 & 0.999 & 11.605 & 0.398 \\
\texttt{Mimo-v2.5} & 0.510 & 1.667 & 10.480 & 0.376 & 0.504 & 1.029 & 10.613 & 0.362 & 0.497 & 1.650 & 10.749 & 0.396 & 0.497 & 0.977 & 10.774 & 0.366 \\
\texttt{Mimo-v2.5-Pro} & 0.538 & 1.667 & 9.830 & 0.376 & 0.469 & 1.073 & 11.428 & 0.401 & 0.486 & 1.723 & 11.009 & 0.420 & 0.487 & 0.966 & 11.005 & 0.370 \\
\texttt{LongCat-2.0} & 0.556 & 1.559 & 9.417 & 0.359 & 0.515 & 0.956 & 10.358 & 0.342 & 0.530 & 1.556 & 9.983 & 0.380 & 0.519 & 0.886 & 10.266 & 0.324 \\
\bottomrule
\end{tabular}%
}
\end{table}

\clearpage
\begin{table}[!htbp]
\centering
\scriptsize
\setlength{\tabcolsep}{3pt}
\renewcommand{\arraystretch}{0.92}
\caption{\textbf{ANES (2024) benchmark results across the four visibility settings.} \textcolor[HTML]{386B58}{\textbf{Dark green}} cells indicate the best performance in each column and \textcolor[HTML]{6F8C79}{\textbf{sage green}} cells indicate the second best; \texttt{--} denotes settings where a prompting method's required training context is unavailable.}
\label{tab:exp1_anes_anes_2024_results}
\resizebox{\textwidth}{!}{%
\begin{tabular}{lrrrr@{\hspace{0.4em}{\color{gray}\rule[-0.45ex]{0.35pt}{1.7ex}}\hspace{0.4em}}rrrr@{\hspace{0.4em}{\color{gray}\rule[-0.45ex]{0.35pt}{1.7ex}}\hspace{0.4em}}rrrr@{\hspace{0.4em}{\color{gray}\rule[-0.45ex]{0.35pt}{1.7ex}}\hspace{0.4em}}rrrr}
\toprule
\multirow{2}{*}{\textbf{Model}} & \multicolumn{4}{c@{\hspace{0.4em}{\color{gray}\rule[-0.45ex]{0.35pt}{1.7ex}}\hspace{0.4em}}}{\textbf{Test-UU}} & \multicolumn{4}{c@{\hspace{0.4em}{\color{gray}\rule[-0.45ex]{0.35pt}{1.7ex}}\hspace{0.4em}}}{\textbf{Test-US}} & \multicolumn{4}{c@{\hspace{0.4em}{\color{gray}\rule[-0.45ex]{0.35pt}{1.7ex}}\hspace{0.4em}}}{\textbf{Test-SU}} & \multicolumn{4}{c}{\textbf{Test-SS}} \\
\cmidrule(lr){2-5}\cmidrule(lr){6-9}\cmidrule(lr){10-13}\cmidrule(lr){14-17}
 & Acc. & MAE & KL & EMD & Acc. & MAE & KL & EMD & Acc. & MAE & KL & EMD & Acc. & MAE & KL & EMD \\
\midrule
\rowcolor{s2header}
\multicolumn{17}{l}{\textbf{Zero-shot}} \\
\texttt{DeepSeek-V4-Pro} & 0.411 & 0.916 & 12.527 & 0.344 & 0.453 & 0.891 & 11.599 & 0.326 & 0.420 & 0.935 & 12.279 & 0.339 & 0.448 & 0.899 & 11.721 & 0.329 \\
\texttt{DeepSeek-V4-Flash} & 0.420 & 0.935 & 12.319 & 0.335 & 0.458 & 0.917 & 11.485 & 0.326 & 0.418 & 0.965 & 12.323 & 0.347 & 0.441 & 0.952 & 11.876 & 0.343 \\
\texttt{Mimo-v2.5} & 0.377 & 1.016 & 13.326 & 0.379 & 0.425 & 0.955 & 12.262 & 0.348 & 0.393 & 1.030 & 12.909 & 0.376 & 0.435 & 0.939 & 12.017 & 0.338 \\
\texttt{Mimo-v2.5-Pro} & 0.372 & 1.018 & 13.430 & 0.383 & 0.420 & 0.972 & 12.378 & 0.359 & 0.387 & 1.040 & 13.033 & 0.380 & 0.428 & 0.979 & 12.174 & 0.356 \\
\texttt{LongCat-2.0} & 0.376 & 1.021 & 13.350 & 0.379 & 0.438 & 0.944 & 11.960 & 0.341 & 0.392 & 1.045 & 12.926 & 0.380 & 0.432 & 0.949 & 12.086 & 0.340 \\
\bottomrule
\end{tabular}%
}
\end{table}

\clearpage
\begin{table}[!htbp]
\centering
\scriptsize
\setlength{\tabcolsep}{3pt}
\renewcommand{\arraystretch}{0.92}
\caption{\textbf{ArabBarometer (2023) benchmark results across the four visibility settings.} \textcolor[HTML]{386B58}{\textbf{Dark green}} cells indicate the best performance in each column and \textcolor[HTML]{6F8C79}{\textbf{sage green}} cells indicate the second best; \texttt{--} denotes settings where a prompting method's required training context is unavailable.}
\label{tab:exp1_arabbarameter_arabbarometer2023_results}
\resizebox{\textwidth}{!}{%
\begin{tabular}{lrrrr@{\hspace{0.4em}{\color{gray}\rule[-0.45ex]{0.35pt}{1.7ex}}\hspace{0.4em}}rrrr@{\hspace{0.4em}{\color{gray}\rule[-0.45ex]{0.35pt}{1.7ex}}\hspace{0.4em}}rrrr@{\hspace{0.4em}{\color{gray}\rule[-0.45ex]{0.35pt}{1.7ex}}\hspace{0.4em}}rrrr}
\toprule
\multirow{2}{*}{\textbf{Model}} & \multicolumn{4}{c@{\hspace{0.4em}{\color{gray}\rule[-0.45ex]{0.35pt}{1.7ex}}\hspace{0.4em}}}{\textbf{Test-UU}} & \multicolumn{4}{c@{\hspace{0.4em}{\color{gray}\rule[-0.45ex]{0.35pt}{1.7ex}}\hspace{0.4em}}}{\textbf{Test-US}} & \multicolumn{4}{c@{\hspace{0.4em}{\color{gray}\rule[-0.45ex]{0.35pt}{1.7ex}}\hspace{0.4em}}}{\textbf{Test-SU}} & \multicolumn{4}{c}{\textbf{Test-SS}} \\
\cmidrule(lr){2-5}\cmidrule(lr){6-9}\cmidrule(lr){10-13}\cmidrule(lr){14-17}
 & Acc. & MAE & KL & EMD & Acc. & MAE & KL & EMD & Acc. & MAE & KL & EMD & Acc. & MAE & KL & EMD \\
\midrule
\rowcolor{s2header}
\multicolumn{17}{l}{\textbf{Zero-shot}} \\
\texttt{DeepSeek-V4-Pro} & 0.372 & 1.129 & 13.294 & 0.337 & 0.362 & 1.067 & 13.528 & 0.342 & 0.344 & 1.142 & 13.876 & 0.344 & 0.363 & 1.026 & 13.553 & 0.327 \\
\texttt{DeepSeek-V4-Flash} & 0.370 & 1.020 & 13.337 & 0.331 & 0.363 & 1.081 & 13.511 & 0.346 & 0.359 & 1.166 & 13.537 & 0.351 & 0.363 & 1.049 & 13.560 & 0.336 \\
\texttt{Mimo-v2.5} & 0.345 & 1.255 & 13.916 & 0.385 & 0.348 & 1.077 & 13.861 & 0.348 & 0.316 & 1.225 & 14.528 & 0.369 & 0.331 & 1.090 & 14.300 & 0.355 \\
\texttt{Mimo-v2.5-Pro} & 0.321 & 1.184 & 14.452 & 0.359 & 0.347 & 1.141 & 13.883 & 0.370 & 0.303 & 1.302 & 14.814 & 0.396 & 0.339 & 1.078 & 14.101 & 0.354 \\
\texttt{LongCat-2.0} & 0.362 & 1.082 & 13.508 & 0.325 & 0.343 & 1.094 & 13.972 & 0.357 & 0.338 & 1.146 & 14.024 & 0.343 & 0.339 & 1.070 & 14.115 & 0.346 \\
\bottomrule
\end{tabular}%
}
\end{table}

\clearpage
\begin{table}[!htbp]
\centering
\scriptsize
\setlength{\tabcolsep}{3pt}
\renewcommand{\arraystretch}{0.92}
\caption{\textbf{AsiaBarometer (Wave 5) benchmark results across the four visibility settings.} \textcolor[HTML]{386B58}{\textbf{Dark green}} cells indicate the best performance in each column and \textcolor[HTML]{6F8C79}{\textbf{sage green}} cells indicate the second best; \texttt{--} denotes settings where a prompting method's required training context is unavailable.}
\label{tab:exp1_asiabarometer_wave5_results}
\resizebox{\textwidth}{!}{%
\begin{tabular}{lrrrr@{\hspace{0.4em}{\color{gray}\rule[-0.45ex]{0.35pt}{1.7ex}}\hspace{0.4em}}rrrr@{\hspace{0.4em}{\color{gray}\rule[-0.45ex]{0.35pt}{1.7ex}}\hspace{0.4em}}rrrr@{\hspace{0.4em}{\color{gray}\rule[-0.45ex]{0.35pt}{1.7ex}}\hspace{0.4em}}rrrr}
\toprule
\multirow{2}{*}{\textbf{Model}} & \multicolumn{4}{c@{\hspace{0.4em}{\color{gray}\rule[-0.45ex]{0.35pt}{1.7ex}}\hspace{0.4em}}}{\textbf{Test-UU}} & \multicolumn{4}{c@{\hspace{0.4em}{\color{gray}\rule[-0.45ex]{0.35pt}{1.7ex}}\hspace{0.4em}}}{\textbf{Test-US}} & \multicolumn{4}{c@{\hspace{0.4em}{\color{gray}\rule[-0.45ex]{0.35pt}{1.7ex}}\hspace{0.4em}}}{\textbf{Test-SU}} & \multicolumn{4}{c}{\textbf{Test-SS}} \\
\cmidrule(lr){2-5}\cmidrule(lr){6-9}\cmidrule(lr){10-13}\cmidrule(lr){14-17}
 & Acc. & MAE & KL & EMD & Acc. & MAE & KL & EMD & Acc. & MAE & KL & EMD & Acc. & MAE & KL & EMD \\
\midrule
\rowcolor{s2header}
\multicolumn{17}{l}{\textbf{Zero-shot}} \\
\texttt{DeepSeek-V4-Pro} & 0.328 & 1.199 & 14.279 & 0.301 & 0.456 & 0.821 & 11.492 & 0.274 & 0.286 & 1.433 & 15.188 & 0.377 & 0.407 & 0.897 & 12.588 & 0.292 \\
\texttt{DeepSeek-V4-Flash} & 0.320 & 1.352 & 14.459 & 0.321 & 0.418 & 0.916 & 12.365 & 0.295 & 0.231 & 1.366 & 16.445 & 0.442 & 0.403 & 0.931 & 12.694 & 0.300 \\
\texttt{Mimo-v2.5} & 0.305 & 1.332 & 14.819 & 0.335 & 0.373 & 1.030 & 13.413 & 0.339 & \cellcolor[HTML]{F1F5EE}\textbf{\textcolor[HTML]{6F8C79}{0.348}} & 1.222 & 13.770 & 0.304 & 0.405 & 0.994 & 12.641 & 0.323 \\
\texttt{Mimo-v2.5-Pro} & 0.137 & 1.617 & 18.687 & 0.487 & 0.387 & 0.977 & 13.085 & 0.322 & 0.259 & 1.560 & 15.805 & 0.383 & 0.392 & 0.985 & 12.934 & 0.320 \\
\texttt{LongCat-2.0} & 0.188 & 1.508 & 17.517 & 0.462 & 0.430 & 0.924 & 12.082 & 0.303 & 0.269 & 1.356 & 15.577 & 0.350 & 0.427 & 0.865 & 12.135 & 0.283 \\
\bottomrule
\end{tabular}%
}
\end{table}

\clearpage
\begin{table}[!htbp]
\centering
\scriptsize
\setlength{\tabcolsep}{3pt}
\renewcommand{\arraystretch}{0.92}
\caption{\textbf{ATP (Wave 163) benchmark results across the four visibility settings.} \textcolor[HTML]{386B58}{\textbf{Dark green}} cells indicate the best performance in each column and \textcolor[HTML]{6F8C79}{\textbf{sage green}} cells indicate the second best; \texttt{--} denotes settings where a prompting method's required training context is unavailable.}
\label{tab:exp1_atp_wave_163_results}
\resizebox{\textwidth}{!}{%
\begin{tabular}{lrrrr@{\hspace{0.4em}{\color{gray}\rule[-0.45ex]{0.35pt}{1.7ex}}\hspace{0.4em}}rrrr@{\hspace{0.4em}{\color{gray}\rule[-0.45ex]{0.35pt}{1.7ex}}\hspace{0.4em}}rrrr@{\hspace{0.4em}{\color{gray}\rule[-0.45ex]{0.35pt}{1.7ex}}\hspace{0.4em}}rrrr}
\toprule
\multirow{2}{*}{\textbf{Model}} & \multicolumn{4}{c@{\hspace{0.4em}{\color{gray}\rule[-0.45ex]{0.35pt}{1.7ex}}\hspace{0.4em}}}{\textbf{Test-UU}} & \multicolumn{4}{c@{\hspace{0.4em}{\color{gray}\rule[-0.45ex]{0.35pt}{1.7ex}}\hspace{0.4em}}}{\textbf{Test-US}} & \multicolumn{4}{c@{\hspace{0.4em}{\color{gray}\rule[-0.45ex]{0.35pt}{1.7ex}}\hspace{0.4em}}}{\textbf{Test-SU}} & \multicolumn{4}{c}{\textbf{Test-SS}} \\
\cmidrule(lr){2-5}\cmidrule(lr){6-9}\cmidrule(lr){10-13}\cmidrule(lr){14-17}
 & Acc. & MAE & KL & EMD & Acc. & MAE & KL & EMD & Acc. & MAE & KL & EMD & Acc. & MAE & KL & EMD \\
\midrule
\rowcolor{s2header}
\multicolumn{17}{l}{\textbf{Zero-shot}} \\
\texttt{DeepSeek-V4-Pro} & 0.347 & 0.839 & 14.014 & 0.376 & 0.339 & 0.941 & 14.055 & 0.348 & 0.421 & 0.694 & 12.230 & 0.305 & 0.341 & 0.868 & 14.075 & 0.335 \\
\texttt{DeepSeek-V4-Flash} & \cellcolor[HTML]{F1F5EE}\textbf{\textcolor[HTML]{6F8C79}{0.457}} & 0.754 & 11.469 & 0.294 & 0.282 & 1.124 & 15.358 & 0.408 & 0.390 & 0.851 & 12.949 & 0.321 & 0.320 & 0.963 & 14.550 & 0.359 \\
\texttt{Mimo-v2.5} & 0.387 & 0.945 & 13.089 & 0.373 & 0.335 & 0.931 & 14.127 & 0.353 & 0.338 & 0.894 & 14.127 & 0.358 & 0.320 & 0.948 & 14.550 & 0.357 \\
\texttt{Mimo-v2.5-Pro} & 0.312 & 0.935 & 14.824 & 0.423 & 0.321 & 1.002 & 14.465 & 0.368 & 0.335 & 0.959 & 14.213 & 0.374 & 0.341 & 0.947 & 14.075 & 0.359 \\
\texttt{LongCat-2.0} & 0.347 & 0.839 & 14.014 & 0.376 & 0.332 & 0.987 & 14.199 & 0.366 & 0.338 & 0.894 & 14.127 & 0.358 & 0.395 & 0.835 & 12.827 & 0.294 \\
\bottomrule
\end{tabular}%
}
\end{table}

\clearpage
\begin{table}[!htbp]
\centering
\scriptsize
\setlength{\tabcolsep}{3pt}
\renewcommand{\arraystretch}{0.92}
\caption{\textbf{BSA (2024) benchmark results across the four visibility settings.} \textcolor[HTML]{386B58}{\textbf{Dark green}} cells indicate the best performance in each column and \textcolor[HTML]{6F8C79}{\textbf{sage green}} cells indicate the second best; \texttt{--} denotes settings where a prompting method's required training context is unavailable.}
\label{tab:exp1_bsa_bsa_2024_stata_results}
\resizebox{\textwidth}{!}{%
\begin{tabular}{lrrrr@{\hspace{0.4em}{\color{gray}\rule[-0.45ex]{0.35pt}{1.7ex}}\hspace{0.4em}}rrrr@{\hspace{0.4em}{\color{gray}\rule[-0.45ex]{0.35pt}{1.7ex}}\hspace{0.4em}}rrrr@{\hspace{0.4em}{\color{gray}\rule[-0.45ex]{0.35pt}{1.7ex}}\hspace{0.4em}}rrrr}
\toprule
\multirow{2}{*}{\textbf{Model}} & \multicolumn{4}{c@{\hspace{0.4em}{\color{gray}\rule[-0.45ex]{0.35pt}{1.7ex}}\hspace{0.4em}}}{\textbf{Test-UU}} & \multicolumn{4}{c@{\hspace{0.4em}{\color{gray}\rule[-0.45ex]{0.35pt}{1.7ex}}\hspace{0.4em}}}{\textbf{Test-US}} & \multicolumn{4}{c@{\hspace{0.4em}{\color{gray}\rule[-0.45ex]{0.35pt}{1.7ex}}\hspace{0.4em}}}{\textbf{Test-SU}} & \multicolumn{4}{c}{\textbf{Test-SS}} \\
\cmidrule(lr){2-5}\cmidrule(lr){6-9}\cmidrule(lr){10-13}\cmidrule(lr){14-17}
 & Acc. & MAE & KL & EMD & Acc. & MAE & KL & EMD & Acc. & MAE & KL & EMD & Acc. & MAE & KL & EMD \\
\midrule
\rowcolor{s2header}
\multicolumn{17}{l}{\textbf{Zero-shot}} \\
\texttt{DeepSeek-V4-Pro} & 0.283 & 1.076 & 15.270 & 0.282 & 0.380 & 1.054 & 13.125 & 0.294 & 0.305 & 1.090 & 14.656 & 0.290 & 0.355 & 1.044 & 13.700 & 0.303 \\
\texttt{DeepSeek-V4-Flash} & 0.257 & 1.250 & 15.881 & 0.327 & 0.379 & 1.114 & 13.166 & 0.303 & 0.298 & 1.197 & 14.823 & 0.322 & 0.358 & 1.105 & 13.635 & 0.314 \\
\texttt{Mimo-v2.5} & 0.283 & 1.143 & 15.270 & 0.297 & 0.371 & 1.035 & 13.343 & 0.287 & 0.295 & 1.047 & 14.897 & 0.282 & 0.385 & 0.981 & 13.011 & 0.281 \\
\texttt{Mimo-v2.5-Pro} & \cellcolor[HTML]{E3EFE5}\textbf{\textcolor[HTML]{386B58}{0.350}} & 1.076 & 13.721 & 0.279 & 0.366 & 1.101 & 13.446 & 0.314 & 0.310 & 1.199 & 14.551 & 0.306 & 0.348 & 1.120 & 13.869 & 0.319 \\
\texttt{LongCat-2.0} & 0.292 & 1.133 & 15.066 & 0.294 & 0.335 & 1.122 & 14.162 & 0.308 & 0.320 & 1.104 & 14.331 & 0.282 & 0.351 & 1.024 & 13.791 & 0.302 \\
\bottomrule
\end{tabular}%
}
\end{table}

\clearpage
\begin{table}[!htbp]
\centering
\scriptsize
\setlength{\tabcolsep}{3pt}
\renewcommand{\arraystretch}{0.92}
\caption{\textbf{CGSS (2023) benchmark results across the four visibility settings.} \textcolor[HTML]{386B58}{\textbf{Dark green}} cells indicate the best performance in each column and \textcolor[HTML]{6F8C79}{\textbf{sage green}} cells indicate the second best; \texttt{--} denotes settings where a prompting method's required training context is unavailable.}
\label{tab:exp1_cgss_2023_results}
\resizebox{\textwidth}{!}{%
\begin{tabular}{lrrrr@{\hspace{0.4em}{\color{gray}\rule[-0.45ex]{0.35pt}{1.7ex}}\hspace{0.4em}}rrrr@{\hspace{0.4em}{\color{gray}\rule[-0.45ex]{0.35pt}{1.7ex}}\hspace{0.4em}}rrrr@{\hspace{0.4em}{\color{gray}\rule[-0.45ex]{0.35pt}{1.7ex}}\hspace{0.4em}}rrrr}
\toprule
\multirow{2}{*}{\textbf{Model}} & \multicolumn{4}{c@{\hspace{0.4em}{\color{gray}\rule[-0.45ex]{0.35pt}{1.7ex}}\hspace{0.4em}}}{\textbf{Test-UU}} & \multicolumn{4}{c@{\hspace{0.4em}{\color{gray}\rule[-0.45ex]{0.35pt}{1.7ex}}\hspace{0.4em}}}{\textbf{Test-US}} & \multicolumn{4}{c@{\hspace{0.4em}{\color{gray}\rule[-0.45ex]{0.35pt}{1.7ex}}\hspace{0.4em}}}{\textbf{Test-SU}} & \multicolumn{4}{c}{\textbf{Test-SS}} \\
\cmidrule(lr){2-5}\cmidrule(lr){6-9}\cmidrule(lr){10-13}\cmidrule(lr){14-17}
 & Acc. & MAE & KL & EMD & Acc. & MAE & KL & EMD & Acc. & MAE & KL & EMD & Acc. & MAE & KL & EMD \\
\midrule
\rowcolor{s2header}
\multicolumn{17}{l}{\textbf{Zero-shot}} \\
\texttt{DeepSeek-V4-Pro} & \cellcolor[HTML]{E3EFE5}\textbf{\textcolor[HTML]{386B58}{0.427}} & 1.075 & 11.928 & 0.233 & 0.310 & 1.188 & 14.701 & 0.294 & 0.192 & 1.564 & 17.412 & 0.378 & 0.317 & 1.210 & 14.540 & 0.316 \\
\texttt{DeepSeek-V4-Flash} & \cellcolor[HTML]{E3EFE5}\textbf{\textcolor[HTML]{386B58}{0.427}} & 1.075 & 11.928 & 0.233 & 0.307 & 1.271 & 14.760 & 0.301 & \cellcolor[HTML]{E3EFE5}\textbf{\textcolor[HTML]{386B58}{0.463}} & 1.098 & 11.160 & 0.225 & 0.343 & 1.317 & 13.932 & 0.326 \\
\texttt{Mimo-v2.5} & 0.382 & 1.276 & 12.970 & 0.265 & 0.348 & 1.128 & 13.817 & 0.292 & \cellcolor[HTML]{F1F5EE}\textbf{\textcolor[HTML]{6F8C79}{0.461}} & 1.052 & 11.220 & 0.213 & 0.383 & 1.050 & 13.020 & 0.274 \\
\texttt{Mimo-v2.5-Pro} & \cellcolor[HTML]{E3EFE5}\textbf{\textcolor[HTML]{386B58}{0.427}} & 1.106 & 11.928 & 0.231 & 0.401 & 0.999 & 12.608 & 0.262 & 0.223 & 1.586 & 16.691 & 0.378 & 0.370 & 1.000 & 13.324 & 0.265 \\
\texttt{LongCat-2.0} & 0.402 & 1.106 & 12.507 & 0.237 & 0.321 & 1.232 & 14.436 & 0.305 & 0.458 & 1.206 & 11.280 & 0.246 & 0.302 & 1.302 & 14.882 & 0.339 \\
\bottomrule
\end{tabular}%
}
\end{table}

\clearpage
\begin{table}[!htbp]
\centering
\scriptsize
\setlength{\tabcolsep}{3pt}
\renewcommand{\arraystretch}{0.92}
\caption{\textbf{CSES (Module 6) benchmark results across the four visibility settings.} \textcolor[HTML]{386B58}{\textbf{Dark green}} cells indicate the best performance in each column and \textcolor[HTML]{6F8C79}{\textbf{sage green}} cells indicate the second best; \texttt{--} denotes settings where a prompting method's required training context is unavailable.}
\label{tab:exp1_cses_v6_results}
\resizebox{\textwidth}{!}{%
\begin{tabular}{lrrrr@{\hspace{0.4em}{\color{gray}\rule[-0.45ex]{0.35pt}{1.7ex}}\hspace{0.4em}}rrrr@{\hspace{0.4em}{\color{gray}\rule[-0.45ex]{0.35pt}{1.7ex}}\hspace{0.4em}}rrrr@{\hspace{0.4em}{\color{gray}\rule[-0.45ex]{0.35pt}{1.7ex}}\hspace{0.4em}}rrrr}
\toprule
\multirow{2}{*}{\textbf{Model}} & \multicolumn{4}{c@{\hspace{0.4em}{\color{gray}\rule[-0.45ex]{0.35pt}{1.7ex}}\hspace{0.4em}}}{\textbf{Test-UU}} & \multicolumn{4}{c@{\hspace{0.4em}{\color{gray}\rule[-0.45ex]{0.35pt}{1.7ex}}\hspace{0.4em}}}{\textbf{Test-US}} & \multicolumn{4}{c@{\hspace{0.4em}{\color{gray}\rule[-0.45ex]{0.35pt}{1.7ex}}\hspace{0.4em}}}{\textbf{Test-SU}} & \multicolumn{4}{c}{\textbf{Test-SS}} \\
\cmidrule(lr){2-5}\cmidrule(lr){6-9}\cmidrule(lr){10-13}\cmidrule(lr){14-17}
 & Acc. & MAE & KL & EMD & Acc. & MAE & KL & EMD & Acc. & MAE & KL & EMD & Acc. & MAE & KL & EMD \\
\midrule
\rowcolor{s2header}
\multicolumn{17}{l}{\textbf{Zero-shot}} \\
\texttt{DeepSeek-V4-Pro} & \cellcolor[HTML]{E3EFE5}\textbf{\textcolor[HTML]{386B58}{0.610}} & 0.542 & 8.336 & 0.313 & 0.429 & 0.985 & 12.322 & 0.344 & 0.543 & 0.595 & 9.843 & 0.322 & 0.413 & 0.974 & 12.718 & 0.347 \\
\texttt{DeepSeek-V4-Flash} & 0.410 & 0.801 & 12.928 & 0.456 & 0.461 & 0.906 & 11.593 & 0.319 & \cellcolor[HTML]{E3EFE5}\textbf{\textcolor[HTML]{386B58}{0.614}} & 0.538 & 8.219 & 0.292 & 0.462 & 0.949 & 11.591 & 0.327 \\
\texttt{Mimo-v2.5} & \cellcolor[HTML]{F1F5EE}\textbf{\textcolor[HTML]{6F8C79}{0.593}} & 0.559 & 8.724 & 0.324 & 0.437 & 0.817 & 12.151 & 0.335 & 0.427 & 0.778 & 12.524 & 0.407 & 0.422 & 0.941 & 12.503 & 0.356 \\
\texttt{Mimo-v2.5-Pro} & 0.329 & 0.890 & 14.804 & 0.544 & 0.410 & 1.025 & 12.766 & 0.356 & 0.403 & 0.773 & 13.060 & 0.420 & 0.455 & 0.911 & 11.734 & 0.317 \\
\texttt{LongCat-2.0} & 0.565 & 0.604 & 9.371 & 0.353 & 0.447 & 0.947 & 11.908 & 0.338 & 0.560 & \cellcolor[HTML]{E3EFE5}\textbf{\textcolor[HTML]{386B58}{0.487}} & 9.449 & 0.306 & 0.419 & 1.179 & 12.575 & 0.374 \\
\bottomrule
\end{tabular}%
}
\end{table}

\clearpage
\begin{table}[!htbp]
\centering
\scriptsize
\setlength{\tabcolsep}{3pt}
\renewcommand{\arraystretch}{0.92}
\caption{\textbf{CSS (2021) benchmark results across the four visibility settings.} \textcolor[HTML]{386B58}{\textbf{Dark green}} cells indicate the best performance in each column and \textcolor[HTML]{6F8C79}{\textbf{sage green}} cells indicate the second best; \texttt{--} denotes settings where a prompting method's required training context is unavailable.}
\label{tab:exp1_css_2021_results}
\resizebox{\textwidth}{!}{%
\begin{tabular}{lrrrr@{\hspace{0.4em}{\color{gray}\rule[-0.45ex]{0.35pt}{1.7ex}}\hspace{0.4em}}rrrr@{\hspace{0.4em}{\color{gray}\rule[-0.45ex]{0.35pt}{1.7ex}}\hspace{0.4em}}rrrr@{\hspace{0.4em}{\color{gray}\rule[-0.45ex]{0.35pt}{1.7ex}}\hspace{0.4em}}rrrr}
\toprule
\multirow{2}{*}{\textbf{Model}} & \multicolumn{4}{c@{\hspace{0.4em}{\color{gray}\rule[-0.45ex]{0.35pt}{1.7ex}}\hspace{0.4em}}}{\textbf{Test-UU}} & \multicolumn{4}{c@{\hspace{0.4em}{\color{gray}\rule[-0.45ex]{0.35pt}{1.7ex}}\hspace{0.4em}}}{\textbf{Test-US}} & \multicolumn{4}{c@{\hspace{0.4em}{\color{gray}\rule[-0.45ex]{0.35pt}{1.7ex}}\hspace{0.4em}}}{\textbf{Test-SU}} & \multicolumn{4}{c}{\textbf{Test-SS}} \\
\cmidrule(lr){2-5}\cmidrule(lr){6-9}\cmidrule(lr){10-13}\cmidrule(lr){14-17}
 & Acc. & MAE & KL & EMD & Acc. & MAE & KL & EMD & Acc. & MAE & KL & EMD & Acc. & MAE & KL & EMD \\
\midrule
\rowcolor{s2header}
\multicolumn{17}{l}{\textbf{Zero-shot}} \\
\texttt{DeepSeek-V4-Pro} & 0.404 & 0.930 & 12.626 & 0.257 & 0.413 & 0.816 & 12.518 & 0.277 & \cellcolor[HTML]{F1F5EE}\textbf{\textcolor[HTML]{6F8C79}{0.420}} & 0.795 & 12.235 & 0.229 & 0.386 & 0.847 & 13.143 & 0.284 \\
\texttt{DeepSeek-V4-Flash} & \cellcolor[HTML]{E3EFE5}\textbf{\textcolor[HTML]{386B58}{0.439}} & 0.903 & 11.822 & 0.255 & 0.414 & 0.794 & 12.497 & 0.271 & 0.372 & 0.875 & 13.356 & 0.246 & 0.401 & 0.867 & 12.803 & 0.282 \\
\texttt{Mimo-v2.5} & 0.406 & 0.897 & 12.584 & 0.256 & 0.429 & 0.767 & 12.148 & 0.262 & 0.382 & 0.873 & 13.118 & 0.253 & 0.393 & 0.860 & 12.986 & 0.290 \\
\texttt{Mimo-v2.5-Pro} & \cellcolor[HTML]{F1F5EE}\textbf{\textcolor[HTML]{6F8C79}{0.436}} & 0.888 & 11.906 & 0.254 & 0.431 & 0.770 & 12.105 & 0.263 & 0.379 & 0.853 & 13.197 & 0.246 & 0.447 & 0.737 & 11.745 & 0.249 \\
\texttt{LongCat-2.0} & 0.373 & 0.925 & 13.345 & 0.256 & 0.418 & 0.817 & 12.413 & 0.273 & 0.373 & 0.923 & 13.326 & 0.262 & 0.385 & 0.917 & 13.156 & 0.298 \\
\bottomrule
\end{tabular}%
}
\end{table}

\clearpage
\begin{table}[!htbp]
\centering
\scriptsize
\setlength{\tabcolsep}{3pt}
\renewcommand{\arraystretch}{0.92}
\caption{\textbf{ESS (Round 11) benchmark results across the four visibility settings.} \textcolor[HTML]{386B58}{\textbf{Dark green}} cells indicate the best performance in each column and \textcolor[HTML]{6F8C79}{\textbf{sage green}} cells indicate the second best; \texttt{--} denotes settings where a prompting method's required training context is unavailable.}
\label{tab:exp1_ess_ess11e04_1_results}
\resizebox{\textwidth}{!}{%
\begin{tabular}{lrrrr@{\hspace{0.4em}{\color{gray}\rule[-0.45ex]{0.35pt}{1.7ex}}\hspace{0.4em}}rrrr@{\hspace{0.4em}{\color{gray}\rule[-0.45ex]{0.35pt}{1.7ex}}\hspace{0.4em}}rrrr@{\hspace{0.4em}{\color{gray}\rule[-0.45ex]{0.35pt}{1.7ex}}\hspace{0.4em}}rrrr}
\toprule
\multirow{2}{*}{\textbf{Model}} & \multicolumn{4}{c@{\hspace{0.4em}{\color{gray}\rule[-0.45ex]{0.35pt}{1.7ex}}\hspace{0.4em}}}{\textbf{Test-UU}} & \multicolumn{4}{c@{\hspace{0.4em}{\color{gray}\rule[-0.45ex]{0.35pt}{1.7ex}}\hspace{0.4em}}}{\textbf{Test-US}} & \multicolumn{4}{c@{\hspace{0.4em}{\color{gray}\rule[-0.45ex]{0.35pt}{1.7ex}}\hspace{0.4em}}}{\textbf{Test-SU}} & \multicolumn{4}{c}{\textbf{Test-SS}} \\
\cmidrule(lr){2-5}\cmidrule(lr){6-9}\cmidrule(lr){10-13}\cmidrule(lr){14-17}
 & Acc. & MAE & KL & EMD & Acc. & MAE & KL & EMD & Acc. & MAE & KL & EMD & Acc. & MAE & KL & EMD \\
\midrule
\rowcolor{s2header}
\multicolumn{17}{l}{\textbf{Zero-shot}} \\
\texttt{DeepSeek-V4-Pro} & 0.366 & 1.203 & 13.532 & 0.340 & 0.306 & 1.759 & 14.563 & 0.318 & 0.358 & 1.375 & 13.606 & 0.321 & 0.312 & 1.649 & 14.470 & 0.305 \\
\texttt{DeepSeek-V4-Flash} & 0.351 & 1.359 & 13.859 & 0.338 & 0.295 & 2.010 & 14.811 & 0.346 & 0.382 & 1.418 & 13.060 & 0.301 & 0.298 & 1.828 & 14.794 & 0.333 \\
\texttt{Mimo-v2.5} & 0.377 & 1.340 & 13.264 & 0.323 & 0.307 & 1.775 & 14.542 & 0.317 & 0.379 & 1.212 & 13.125 & 0.282 & 0.301 & 1.677 & 14.706 & 0.308 \\
\texttt{Mimo-v2.5-Pro} & 0.319 & 1.355 & 14.603 & 0.373 & 0.303 & 1.836 & 14.634 & 0.329 & 0.379 & 1.355 & 13.111 & 0.306 & 0.271 & 1.751 & 15.406 & 0.335 \\
\texttt{LongCat-2.0} & 0.357 & 1.554 & 13.740 & 0.347 & 0.292 & 1.812 & 14.875 & 0.332 & 0.369 & 1.377 & 13.358 & 0.322 & 0.281 & 1.747 & 15.179 & 0.322 \\
\bottomrule
\end{tabular}%
}
\end{table}

\clearpage
\begin{table}[!htbp]
\centering
\scriptsize
\setlength{\tabcolsep}{3pt}
\renewcommand{\arraystretch}{0.92}
\caption{\textbf{EVS (Wave 5) benchmark results across the four visibility settings.} \textcolor[HTML]{386B58}{\textbf{Dark green}} cells indicate the best performance in each column and \textcolor[HTML]{6F8C79}{\textbf{sage green}} cells indicate the second best; \texttt{--} denotes settings where a prompting method's required training context is unavailable.}
\label{tab:exp1_evs_wave5_results}
\resizebox{\textwidth}{!}{%
\begin{tabular}{lrrrr@{\hspace{0.4em}{\color{gray}\rule[-0.45ex]{0.35pt}{1.7ex}}\hspace{0.4em}}rrrr@{\hspace{0.4em}{\color{gray}\rule[-0.45ex]{0.35pt}{1.7ex}}\hspace{0.4em}}rrrr@{\hspace{0.4em}{\color{gray}\rule[-0.45ex]{0.35pt}{1.7ex}}\hspace{0.4em}}rrrr}
\toprule
\multirow{2}{*}{\textbf{Model}} & \multicolumn{4}{c@{\hspace{0.4em}{\color{gray}\rule[-0.45ex]{0.35pt}{1.7ex}}\hspace{0.4em}}}{\textbf{Test-UU}} & \multicolumn{4}{c@{\hspace{0.4em}{\color{gray}\rule[-0.45ex]{0.35pt}{1.7ex}}\hspace{0.4em}}}{\textbf{Test-US}} & \multicolumn{4}{c@{\hspace{0.4em}{\color{gray}\rule[-0.45ex]{0.35pt}{1.7ex}}\hspace{0.4em}}}{\textbf{Test-SU}} & \multicolumn{4}{c}{\textbf{Test-SS}} \\
\cmidrule(lr){2-5}\cmidrule(lr){6-9}\cmidrule(lr){10-13}\cmidrule(lr){14-17}
 & Acc. & MAE & KL & EMD & Acc. & MAE & KL & EMD & Acc. & MAE & KL & EMD & Acc. & MAE & KL & EMD \\
\midrule
\rowcolor{s2header}
\multicolumn{17}{l}{\textbf{Zero-shot}} \\
\texttt{DeepSeek-V4-Pro} & 0.394 & 0.827 & 12.898 & 0.290 & 0.467 & 0.881 & 11.265 & 0.284 & 0.424 & 0.893 & 12.196 & 0.315 & 0.458 & 0.845 & 11.480 & 0.274 \\
\texttt{DeepSeek-V4-Flash} & 0.336 & 0.781 & 14.246 & 0.321 & 0.463 & 0.864 & 11.346 & 0.277 & 0.317 & 0.923 & 14.665 & 0.381 & 0.464 & 0.855 & 11.358 & 0.276 \\
\texttt{Mimo-v2.5} & 0.361 & 0.936 & 13.660 & 0.323 & 0.430 & 0.930 & 12.106 & 0.301 & 0.400 & 0.832 & 12.766 & 0.295 & 0.457 & 0.866 & 11.520 & 0.283 \\
\texttt{Mimo-v2.5-Pro} & 0.366 & 0.860 & 13.543 & 0.346 & 0.408 & 0.975 & 12.624 & 0.317 & 0.423 & 0.786 & 12.240 & 0.283 & 0.442 & 0.915 & 11.866 & 0.300 \\
\texttt{LongCat-2.0} & 0.349 & 0.822 & 13.953 & 0.293 & 0.430 & 0.912 & 12.106 & 0.304 & 0.433 & 0.713 & 12.006 & 0.259 & 0.422 & 0.913 & 12.314 & 0.299 \\
\bottomrule
\end{tabular}%
}
\end{table}

\clearpage
\begin{table}[!htbp]
\centering
\scriptsize
\setlength{\tabcolsep}{3pt}
\renewcommand{\arraystretch}{0.92}
\caption{\textbf{GSS (2024) benchmark results across the four visibility settings.} \textcolor[HTML]{386B58}{\textbf{Dark green}} cells indicate the best performance in each column and \textcolor[HTML]{6F8C79}{\textbf{sage green}} cells indicate the second best; \texttt{--} denotes settings where a prompting method's required training context is unavailable.}
\label{tab:exp1_gss_2024_stata_results}
\resizebox{\textwidth}{!}{%
\begin{tabular}{lrrrr@{\hspace{0.4em}{\color{gray}\rule[-0.45ex]{0.35pt}{1.7ex}}\hspace{0.4em}}rrrr@{\hspace{0.4em}{\color{gray}\rule[-0.45ex]{0.35pt}{1.7ex}}\hspace{0.4em}}rrrr@{\hspace{0.4em}{\color{gray}\rule[-0.45ex]{0.35pt}{1.7ex}}\hspace{0.4em}}rrrr}
\toprule
\multirow{2}{*}{\textbf{Model}} & \multicolumn{4}{c@{\hspace{0.4em}{\color{gray}\rule[-0.45ex]{0.35pt}{1.7ex}}\hspace{0.4em}}}{\textbf{Test-UU}} & \multicolumn{4}{c@{\hspace{0.4em}{\color{gray}\rule[-0.45ex]{0.35pt}{1.7ex}}\hspace{0.4em}}}{\textbf{Test-US}} & \multicolumn{4}{c@{\hspace{0.4em}{\color{gray}\rule[-0.45ex]{0.35pt}{1.7ex}}\hspace{0.4em}}}{\textbf{Test-SU}} & \multicolumn{4}{c}{\textbf{Test-SS}} \\
\cmidrule(lr){2-5}\cmidrule(lr){6-9}\cmidrule(lr){10-13}\cmidrule(lr){14-17}
 & Acc. & MAE & KL & EMD & Acc. & MAE & KL & EMD & Acc. & MAE & KL & EMD & Acc. & MAE & KL & EMD \\
\midrule
\rowcolor{s2header}
\multicolumn{17}{l}{\textbf{Zero-shot}} \\
\texttt{DeepSeek-V4-Pro} & 0.454 & \cellcolor[HTML]{E3EFE5}\textbf{\textcolor[HTML]{386B58}{0.864}} & 11.472 & 0.303 & 0.439 & 0.908 & 11.890 & 0.318 & 0.437 & 0.922 & 11.839 & 0.297 & 0.431 & 0.892 & 12.094 & 0.323 \\
\texttt{DeepSeek-V4-Flash} & 0.433 & 0.960 & 11.959 & 0.327 & 0.440 & 0.962 & 11.878 & 0.332 & 0.404 & 1.111 & 12.582 & 0.340 & 0.448 & 0.907 & 11.718 & 0.323 \\
\texttt{Mimo-v2.5} & 0.419 & 0.923 & 12.284 & 0.314 & 0.430 & 0.938 & 12.113 & 0.327 & 0.420 & 0.951 & 12.217 & 0.307 & 0.429 & 0.938 & 12.146 & 0.332 \\
\texttt{Mimo-v2.5-Pro} & 0.421 & 0.894 & 12.238 & 0.314 & 0.434 & 0.940 & 12.011 & 0.332 & 0.427 & 0.950 & 12.073 & 0.313 & 0.425 & 0.940 & 12.237 & 0.335 \\
\texttt{LongCat-2.0} & 0.434 & 0.883 & 11.936 & 0.310 & 0.434 & 0.921 & 12.011 & 0.329 & 0.443 & 0.906 & 11.701 & 0.295 & 0.424 & 0.928 & 12.259 & 0.333 \\
\bottomrule
\end{tabular}%
}
\end{table}

\clearpage
\begin{table}[!htbp]
\centering
\scriptsize
\setlength{\tabcolsep}{3pt}
\renewcommand{\arraystretch}{0.92}
\caption{\textbf{ISSP (Social Inequality) benchmark results across the four visibility settings.} \textcolor[HTML]{386B58}{\textbf{Dark green}} cells indicate the best performance in each column and \textcolor[HTML]{6F8C79}{\textbf{sage green}} cells indicate the second best; \texttt{--} denotes settings where a prompting method's required training context is unavailable.}
\label{tab:exp1_issp_social_inequlity_results}
\resizebox{\textwidth}{!}{%
\begin{tabular}{lrrrr@{\hspace{0.4em}{\color{gray}\rule[-0.45ex]{0.35pt}{1.7ex}}\hspace{0.4em}}rrrr@{\hspace{0.4em}{\color{gray}\rule[-0.45ex]{0.35pt}{1.7ex}}\hspace{0.4em}}rrrr@{\hspace{0.4em}{\color{gray}\rule[-0.45ex]{0.35pt}{1.7ex}}\hspace{0.4em}}rrrr}
\toprule
\multirow{2}{*}{\textbf{Model}} & \multicolumn{4}{c@{\hspace{0.4em}{\color{gray}\rule[-0.45ex]{0.35pt}{1.7ex}}\hspace{0.4em}}}{\textbf{Test-UU}} & \multicolumn{4}{c@{\hspace{0.4em}{\color{gray}\rule[-0.45ex]{0.35pt}{1.7ex}}\hspace{0.4em}}}{\textbf{Test-US}} & \multicolumn{4}{c@{\hspace{0.4em}{\color{gray}\rule[-0.45ex]{0.35pt}{1.7ex}}\hspace{0.4em}}}{\textbf{Test-SU}} & \multicolumn{4}{c}{\textbf{Test-SS}} \\
\cmidrule(lr){2-5}\cmidrule(lr){6-9}\cmidrule(lr){10-13}\cmidrule(lr){14-17}
 & Acc. & MAE & KL & EMD & Acc. & MAE & KL & EMD & Acc. & MAE & KL & EMD & Acc. & MAE & KL & EMD \\
\midrule
\rowcolor{s2header}
\multicolumn{17}{l}{\textbf{Zero-shot}} \\
\texttt{DeepSeek-V4-Pro} & 0.282 & 1.085 & 15.301 & 0.276 & 0.308 & 1.172 & 14.708 & 0.267 & 0.397 & 0.840 & 12.652 & 0.213 & 0.296 & 1.319 & 14.948 & 0.299 \\
\texttt{DeepSeek-V4-Flash} & 0.250 & 1.186 & 16.036 & 0.301 & 0.257 & 1.244 & 15.886 & 0.293 & 0.389 & 0.929 & 12.830 & 0.236 & 0.303 & 1.204 & 14.783 & 0.272 \\
\texttt{Mimo-v2.5} & 0.309 & 1.096 & 14.688 & 0.277 & 0.336 & 0.908 & 14.066 & 0.223 & 0.336 & 1.030 & 14.046 & 0.260 & 0.279 & 1.295 & 15.345 & 0.302 \\
\texttt{Mimo-v2.5-Pro} & 0.277 & 1.117 & 15.423 & 0.282 & 0.341 & 0.910 & 13.959 & 0.224 & 0.273 & 1.120 & 15.500 & 0.283 & 0.312 & 1.135 & 14.584 & 0.277 \\
\texttt{LongCat-2.0} & 0.319 & 0.963 & 14.443 & 0.243 & 0.317 & 1.029 & 14.494 & 0.253 & 0.430 & 0.778 & 11.880 & 0.197 & 0.316 & 1.115 & 14.485 & 0.274 \\
\bottomrule
\end{tabular}%
}
\end{table}

\clearpage
\begin{table}[!htbp]
\centering
\scriptsize
\setlength{\tabcolsep}{3pt}
\renewcommand{\arraystretch}{0.92}
\caption{\textbf{WVS (Wave 7) benchmark results across the four visibility settings.} \textcolor[HTML]{386B58}{\textbf{Dark green}} cells indicate the best performance in each column and \textcolor[HTML]{6F8C79}{\textbf{sage green}} cells indicate the second best; \texttt{--} denotes settings where a prompting method's required training context is unavailable.}
\label{tab:exp1_wvs_wvs_7_results}
\resizebox{\textwidth}{!}{%
%
}
\end{table}

\clearpage

\FloatBarrier
\setlength{\bibsep}{2pt}

\restoregeometry

\clearpage
\bibliographystyle{unsrt}
\bibliography{main}

\end{document}